\documentclass[10pt,a4paper]{article}

\usepackage[T1]{fontenc}
\usepackage{lmodern}
\usepackage[margin=25mm]{geometry}
\usepackage{amsmath,amssymb}
\usepackage{graphicx}
\usepackage{microtype}
\usepackage[section]{placeins}
\usepackage[font=small,labelfont=bf]{caption}
\usepackage{titlesec}
\usepackage[hidelinks]{hyperref}

\titleformat{\section}{\normalfont\Large\bfseries\raggedright}{\thesection}{1em}{}
\titleformat{\subsection}{\normalfont\large\bfseries\raggedright}{\thesubsection}{1em}{}
\hypersetup{
  pdftitle={Antiphase symmetry and information limits of Floquet Majorana conductance sums in quantum-dot chains},
  pdfsubject={Antiphase dynamical symmetry, Floquet zone-edge nodes, and conductance-sum information limits},
  pdfauthor={Ruixin Zhou; Yiyan Wang; Boliang Yu},
  pdfkeywords={Floquet transport, quantum-dot Kitaev chain, Majorana modes, dynamical symmetry, zone-edge nodes, conductance sum rule},
  pdflang={en}
}

\title{Antiphase symmetry and information limits of Floquet Majorana
conductance sums in quantum-dot chains}
\author{Ruixin Zhou\thanks{Author to whom any correspondence should be addressed.
\href{mailto:SJTU-zy-zhouruixin@sjtu.edu.cn}{SJTU-zy-zhouruixin@sjtu.edu.cn}},
Yiyan Wang, and Boliang Yu\\[0.6em]
\small Key Laboratory of Artificial Structures and Quantum Control,\\
\small Ministry of Education, Department of Physics and Astronomy,\\
\small Shanghai Jiao Tong University, Shanghai, China}
\date{}

\begin{document}
\maketitle

\begin{abstract}

We identify a time-glide constraint on the Floquet \(\pi\) gap and two limits
on what a scalar conductance sum can determine in an antiphase-driven
proximitised quantum-dot Kitaev chain. For a two-site periodic extension, the
Bloch Hamiltonian is covariant under sublattice exchange combined with a
half-period time translation. On the equal-amplitude line this covariance
becomes a time-glide symmetry. Together with particle--hole symmetry, it makes
the relevant half-period block determinant real and momentum-even. Zeros of
this determinant close the \(\pi\) gap, so the closing condition is
codimension one in \((A,k)\), and every \(\pi\)-gapped point on this line has
\(\nu_\pi=0\). For
the equal-bond \(r=1\) extension, the nodal curve spans a finite amplitude
interval and terminates at a nondegenerate fold; phase detuning generically
leaves isolated class-D closings. In the weak-contact, zero-temperature
isolated-resonance limit, particle--hole symmetry pins the single-terminal
Floquet-Majorana sum across an amplitude interval supporting an isolated
endpoint mode, so one scalar value
does not determine the drive amplitude. Finite length, contact linewidth, and
temperature round this plateau and can produce isolated,
protocol-dependent crossings.
Under symmetric bias, the same zero-quasienergy conductance-sum level occurs
at two amplitudes on opposite sides of the \(\pi\)-gap opening of the \(r=1\)
extension. The lower point is \(\pi\)-gapless; the upper point is fully gapped
with \((\nu_0,\nu_\pi)=(-1,0)\), although finite chains with the same local
parameters host zero-quasienergy edge modes at both. Thus one scalar
conductance sum need not determine either the drive amplitude or the
\(\pi\)-gap status of the specified extension.
\end{abstract}


\section{Introduction}
\label{sec:introduction}

Artificial Kitaev chains assembled from proximitised quantum dots provide a
tunable route to minimal Majorana physics
\cite{Kitaev2001,LeijnseFlensberg2012,SauDasSarma2012}. Elastic cotunnelling
(ECT) and crossed-Andreev reflection (CAR) can be controlled electrically,
while local and nonlocal conductance offer direct experimental probes
\cite{DvirEtAl2023,BordinEtAl2023,BordinEtAl2024,BordinEtAl2025,BordinEtAl2026}.
The interpretation of a short device nevertheless remains an inverse
problem: trivial Andreev or quasi-Majorana states can reproduce local
near-zero signatures \cite{VuikEtAl2019,PanDasSarma2020,PradaEtAl2020}, and
finite-chain Majorana quality requires simultaneous evidence from splitting,
spectral isolation, spatial separation, and length scaling
\cite{SeoaneSoutoEtAl2023,SvenssonLeijnse2024,LuethiEtAl2024}.
The growing control of minimal dot chains makes it timely to determine what
can be inferred from proposed Floquet transport scalars when periodic gate
modulation is introduced.

Periodic driving introduces a quasienergy Brillouin zone and redistributes
observable weight among photon sidebands, paralleling
broader efforts to engineer symmetry-selective nonequilibrium responses
through optical control \cite{OuyangEtAl2025}. In superconducting systems,
periodic driving can generate distinct zero- and zone-edge topological sectors
\cite{KitagawaEtAl2010,AsbothEtAl2014,NathanRudner2015,RoyHarper2017}.
Dynamical space--time symmetries add constraints that have no static
counterpart. In particular, time-glide symmetry combines a spatial operation
with a half-period translation and is naturally expressed through
half-period evolution; related classifications can depend on the chosen
quasienergy gap \cite{MorimotoEtAl2017,NaEtAl2023}.
Driven wires and dots can consequently host zero- and zone-edge Majorana
resonances
\cite{JiangEtAl2011,LiuEtAl2013,ReynosoFrustaglia2013,ThakurathiEtAl2013}.
Li \emph{et al.}\ predicted tunable Floquet Majorana modes in driven
coupled dots \cite{LiEtAl2014}. Because a Floquet state occupies multiple
replicas, a conductance sum over biases separated by the drive frequency is a
natural diagnostic of endpoint-mode presence in the ideal limit
\cite{KunduSeradjeh2013}. We therefore ask how exact antiphase symmetry
constrains the \(\pi\)-gap closings and what a single conductance sum reveals
about them.

We establish one bulk result and two complementary transport results. For a
two-site periodic extension, sublattice exchange followed by a half-period
translation becomes a time-glide symmetry on the equal-amplitude antiphase
line. Together with particle--hole symmetry, it makes the half-period
determinant controlling the \(\pi\) gap real and momentum-even. The generic
codimension-two closing condition is thereby reduced to one real condition,
allowing an extended nodal curve. For the equal-bond \(r=1\) extension, this
curve projects onto a finite drive-amplitude interval and terminates at a
fold; whenever the \(\pi\) gap is open on the equal-amplitude antiphase line,
\(\nu_\pi=0\). Phase detuning removes the real-even constraint and
generically leaves isolated closings.

The transport results concern what can be inferred from one measured scalar.
In the ideal single-terminal limit, the Floquet-Majorana conductance sum is
amplitude-independent throughout an interval supporting an endpoint mode. In a separate
symmetric-bias comparison, the same zero-quasienergy reference value occurs
on opposite sides of the \(\pi\)-gap opening of the specified periodic
extension. Thus one scalar need not determine either the drive amplitude or
the \(\pi\)-gap status of the specified periodic extension. The latter
comparison is specific to the \(r=1\) periodic extension of the open double
dot.

Here \emph{identifiability} means injectivity of the amplitude-to-response map
once device geometry and length, temperature, contact linewidths, terminal and
bias protocols, and quasienergy sequence are fixed. Numerical values also
depend on converged Floquet and bias truncations. ``Information limit'' denotes
either this non-injectivity or, in the specified \(r=1\) comparison, the
inability of a zero-quasienergy scalar to determine the \(\pi\)-gap status; no
information-theoretic bound is intended. The statement concerns inference
from one scalar. A sweep, its extrema, the sideband vector, or both
quasienergy sums provide additional information.

The ideal sum rule and its finite-device rounding are analysed separately. A
complete sweep can locate plateau edges or extrema for calibration, whereas
non-injectivity concerns one scalar value. We distinguish zero- and
\(\pi\)-quasienergy sideband sequences before comparing the open response with
periodic-bulk gaps and lead-free finite-chain modes at the same local
parameters. Each invariant is reported only where its gap is open.

We combine three calculations: transport in an open driven double dot or an
endpoint-contacted chain, bulk analysis of a specified periodic extension,
and boundary diagnostics in a lead-free finite chain. The two transport
geometries are kept distinct. The next section introduces
their common low-energy Hamiltonian and the Floquet methods. We then derive
the antiphase symmetry constraint, establish the ideal plateau and its
finite-device rounding, compare response crossings with the bulk gaps, and
test the corresponding finite-chain states.

\section{Model and theoretical framework}
\label{sec:methods}

\begin{figure}[tb]
  \centering
  \includegraphics[width=\linewidth]{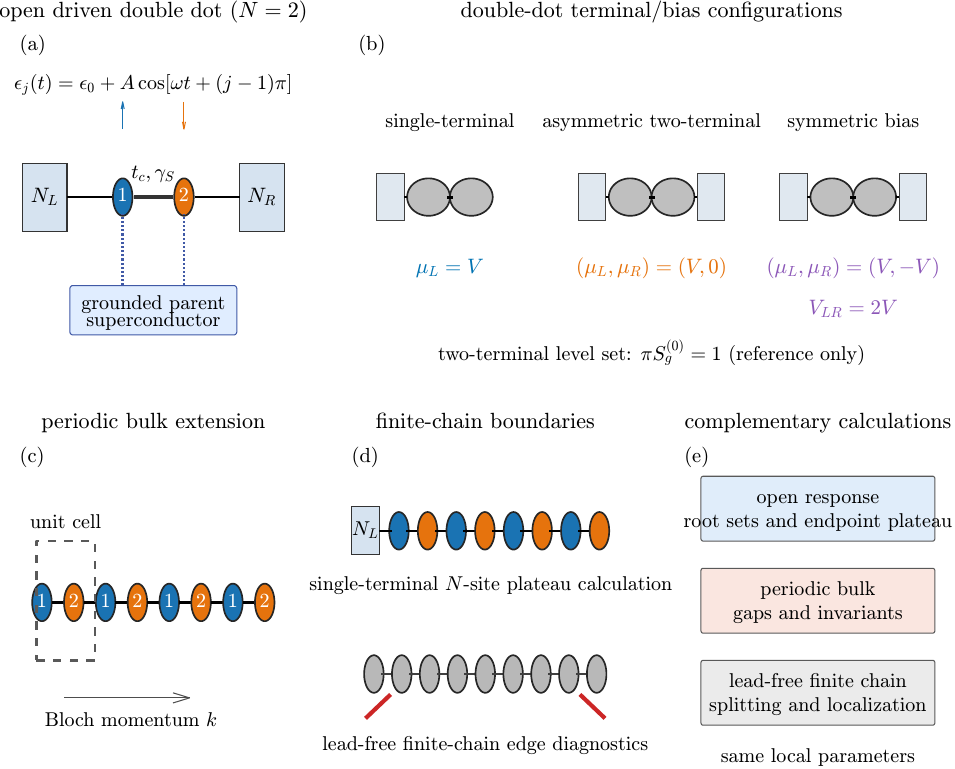}
  \caption{Model and measurement configurations. (a) The antiphase-driven proximitised double dot coupled to normal terminals and a grounded parent superconductor, whose subgap action is encoded in the effective ECT and CAR terms. (b) Single-terminal, asymmetric two-terminal, and symmetric-bias configurations; for the symmetric path, $V_{LR}=2V$, and the reference $\pi S_{\rm sym}^{(0)}=1$ is used only as a common marker, not as a two-terminal quantisation claim. (c) The $r=1$ periodic extension used for bulk gaps and invariants. (d) The endpoint-contacted $N$-site chain used for the ideal-plateau calculation and the separate lead-free finite chain used for boundary diagnostics. (e) Complementary open-response, periodic-bulk, and finite-chain calculations at the same local parameters.}
  \label{fig:diagnostic-layers}
\end{figure}

Starting from a common low-energy chain Hamiltonian, we use three complementary
calculations. For open transport, its BdG Fourier components are supplemented
by the normal-lead self-energies to define the Floquet--Sambe Green function.
For the periodic bulk, the one- and half-period Bloch evolutions give the two
quasienergy gaps and their winding numbers. The lead-free finite Sambe
Hamiltonian gives the boundary spectrum and localisation diagnostics.
These branches share local parameters but impose different boundary
conditions, as summarised in figure~\ref{fig:diagnostic-layers}.

\subsection{Effective Hamiltonian and device geometries}
\label{subsec:2-1}

We use a quadratic low-energy spinless (or spin-polarised) model. The parent
superconductor is integrated out, so that its subgap action appears through
renormalised elastic-cotunnelling (ECT) and crossed-Andreev-reflection (CAR)
couplings. The effective Hamiltonian is separated into the driven dot chain,
normal leads, and lead--dot tunnelling,
\begin{equation}
H_{\rm eff}(t)=H_{\rm chain}(t)+H_{\rm leads}+H_{\rm tun}.
\label{eq:effective-total-hamiltonian}
\end{equation}
For dot annihilation operators \(d_j\), the central part is
\begin{align}
H_{\rm chain}(t)&=H_{\rm dot}(t)+H_{\rm ECT}+H_{\rm CAR},\\
H_{\rm dot}(t)&=\sum_{j=1}^{N}\epsilon_j(t)
\left(d_j^\dagger d_j-\frac12\right),\\
H_{\rm ECT}&=\sum_{j=1}^{N-1}
\left(t_{c,j}d_j^\dagger d_{j+1}+\mathrm{H.c.}\right),\\
H_{\rm CAR}&=\sum_{j=1}^{N-1}
\left(\gamma_{S,j}d_j^\dagger d_{j+1}^\dagger+\mathrm{H.c.}\right).
\label{eq:chain-hamiltonian-components}
\end{align}
The antiphase onsite modulation is
\begin{equation}
\epsilon_j(t)=\epsilon_0+A\cos[\omega t+(j-1)\pi].
\label{eq:antiphase-drive}
\end{equation}
Thus the open double dot is the \(N=2\) case with
\(\epsilon_{1,2}(t)=\epsilon_0\pm A\cos\omega t\), while the periodic and
finite-chain constructions repeat the same local terms.

A normal lead \(\alpha\) with modes \(a_{\alpha q}\) is represented by
\begin{align}
H_{\rm leads}&=\sum_{\alpha q}\xi_{\alpha q}
a_{\alpha q}^\dagger a_{\alpha q},\\
H_{\rm tun}&=\sum_{\alpha q}
\left(v_{\alpha q}a_{\alpha q}^\dagger d_{j_\alpha}
+\mathrm{H.c.}\right),
\label{eq:lead-tunnel-hamiltonian}
\end{align}
where \(j_\alpha\) is the contacted dot. Integrating out these noninteracting
wide-band leads produces the retarded self-energy used below.

For the numerical calculation we introduce
\(\Psi_j=(d_j,d_j^\dagger)^T\) and
\(\Psi=(\Psi_1^T,\ldots,\Psi_N^T)^T\), so that
\begin{equation}
H_{\rm chain}(t)=\frac12\Psi^\dagger
\mathcal H_{\rm BdG}(t)\Psi+\mathrm{const.}
\label{eq:bdg-representation}
\end{equation}
with onsite block \(h_j(t)=\epsilon_j(t)\tau_z\) and bond block
\begin{equation}
\mathsf B_j=
\begin{pmatrix}
t_{c,j} & \gamma_{S,j}\\
-\gamma_{S,j}^{*} & -t_{c,j}
\end{pmatrix}.
\label{eq:bond-bdg-block}
\end{equation}
The displayed bond block uses the real ECT amplitude employed throughout;
the complex conjugation in the CAR entry fixes the pairing convention.
Together with the spinor convention preceding
equation~\eqref{eq:bdg-representation},
equations~\eqref{eq:chain-hamiltonian-components} and
\eqref{eq:bond-bdg-block} fix the pairing signs and Nambu convention used in
all open, periodic, and finite-chain calculations.

Charging and spin-dependent microscopic processes are assumed to have been
absorbed into the effective parameters. Explicit Coulomb interactions, Kondo
correlations, and self-consistent superconducting dynamics are not included.
Unless stated otherwise, \(t_c=0.5\),
\(\gamma_S=0.35\), and we set \(e=\hbar=k_{\rm B}=1\), with a
reference energy \(E_0=1\). All onsite energies, frequencies,
broadenings, temperatures, and drive amplitudes are quoted in units of
\(E_0\). We write the physical temperature as \(T=\beta^{-1}\).

All results are presented in model units because the mapping to gate voltage
and microwave power is device dependent. As an illustrative conversion only,
\(E_0=100\,\mu\mathrm{eV}\) would give \(T=5.8\,\mathrm{mK}\) for
\(T/E_0=5\times10^{-3}\) and \(f=38.7\,\mathrm{GHz}\) for
\(\omega/E_0=1.6\). This conversion is meaningful only when the effective
quadratic description remains below the charging and parent-gap scales;
specifically \(A,T,\Gamma_N,\omega\) must lie within the
device-specific low-energy window.

\subsection{Open transport geometries and measurement protocols}
\label{subsec:2-2}

We use two open transport geometries. The root surveys and the two-terminal
comparison use an \(N=2\) double dot connected by one bond. The
ideal-plateau benchmark instead uses an \(N\)-site chain with a single normal
lead attached to its left endpoint.  This endpoint-contacted chain is
distinct from the lead-free finite chain used only for boundary-mode
diagnostics.  All open geometries use the same local BdG terms and the
standard nonequilibrium Green-function convention for time-dependent
mesoscopic transport and its Nambu extension
\cite{MeirWingreen1992,JauhoEtAl1994,AnantramDatta1996}.  A normal lead
\(\alpha\) attached to a dot contributes the wide-band retarded self-energy

\begin{equation}
\Sigma_\alpha^r=-\frac{i}{2}\Gamma_\alpha\tau_0,
\qquad
\Gamma_\alpha=2\pi\rho_\alpha|v_\alpha|^2.
\end{equation}
Here \(\rho_\alpha\) is the constant wide-band density of states and the
tunnel amplitude is mode independent, \(v_{\alpha q}=v_\alpha\). The energy
\(\xi_{\alpha q}\) is measured relative to the grounded superconducting
condensate; the lead chemical potentials enter through the occupation
functions.

The superconducting proximity terms are part of the Hermitian BdG kernel.
The transport calculation therefore omits the full nonequilibrium physics of
a finite parent gap.

We compare three terminal and bias protocols:

\begin{enumerate}
  \item Single terminal:
   \(\Gamma_L=\Gamma_N\), \(\Gamma_R=0\), and
   \(\mathcal G_{\rm 1t}(V)=\partial I_L/\partial\mu_L\) at
   \(\mu_L=V\).
  \item Asymmetric two-terminal:
   \(\Gamma_L=\Gamma_R=\Gamma_N\), \(\mu_L=V\), \(\mu_R=0\), and
   \(\mathcal G_{\rm asym}(V)=\partial I_L/\partial\mu_L\).
  \item Symmetric bias:
   \(\Gamma_L=\Gamma_R=\Gamma_N\), \(\mu_L=V\), \(\mu_R=-V\), and
\begin{equation}
\mathcal G_{\rm sym}(V;A)
=\frac{dI_L}{dV}
=\frac{\partial I_L}{\partial\mu_L}
-\frac{\partial I_L}{\partial\mu_R}.
\end{equation}
\end{enumerate}

The total lead-to-lead voltage is \(V_{LR}=2V\), so
\(dI_L/dV_{LR}=\mathcal G_{\rm sym}/2\). Every symmetric-bias
sum below uses the path parameter \(V\), not \(V_{LR}\).

\subsection{Floquet Green function, current, and conductance sums}
\label{subsec:2-3}

We use the Floquet--Sambe representation and the corresponding periodically
driven transport construction
\cite{MoskaletsButtiker2002,KohlerEtAl2005,ArracheaMoskalets2006}.  With the
Floquet basis \(u(t)=\sum_n e^{-in\omega t}u_n\), we define

\begin{equation}
\mathcal H_\ell
=\frac{1}{T_{\rm d}}\int_0^{T_{\rm d}}
dt\,e^{+i\ell\omega t}\mathcal H_{\rm BdG}(t),
\qquad
T_{\rm d}=\frac{2\pi}{\omega}.
\end{equation}

With this convention, the Sambe operator, open-system effective operator,
and retarded Green function are

\begin{equation}
\mathcal Q_{nm}=\mathcal H_{n-m}-n\omega\delta_{nm},\qquad
\mathcal Q_{\rm eff}=\mathcal Q+\Sigma^r,\qquad
G^r(\varepsilon)=
\left[\varepsilon\mathbb I-\mathcal Q_{\rm eff}\right]^{-1}.
\end{equation}

The dc current is integrated over one quasienergy zone,

\begin{equation}
I_a=\frac{1}{2\pi}
\int_{-\omega/2}^{\omega/2}d\varepsilon\,
\left[
I_a^{\rm LAR}
+\sum_{b\ne a}
\left(I_{ab}^{\rm CAR}+I_{ab}^{\rm ECT}\right)
+I_a^{\rm REF}
\right].
\end{equation}

The decomposition into local Andreev reflection, crossed Andreev
reflection, elastic cotunnelling, and photon-assisted reflection follows
the superconducting scattering convention of
refs.~\cite{AnantramDatta1996,MaianiEtAl2022}.  The current is positive from
lead \(a\) into the driven central system.
It is evaluated in the particle block of the contacted Nambu site, so no
additional factor \(1/2\) is introduced by Nambu doubling. The explicit Floquet-index transmissions, Fermi kernels,
photon-assisted reflection term, and analytic chemical-potential derivatives
are given in appendix~\ref{app:a}. The channel decomposition agrees with a
separately evaluated Meir--Wingreen current to machine precision in the
asymmetric interface test detailed in supplementary section~S7.
For protocol \(g\), we retain the quasienergy offset explicitly and define
\begin{equation}
S_g^{(\eta)}(A)=
\sum_{m=-m_{\max}}^{m_{\max}}
\mathcal G_g[(m+\eta)\omega;A],
\qquad \eta=0,\frac12.
\label{eq:sector-sums}
\end{equation}
We write \(S_g^{(0)}\) for the zero-quasienergy sum and
\(S_g^{(\pi)}\equiv S_g^{(1/2)}\) for the \(\pi\)-quasienergy sum. Unless a
superscript is printed, the root-count maps use
\(S_g\equiv S_g^{(0)}\); no inference about the \(\pi\) sector is attached
to this shorthand.

For base bias \(V_0\), the two conductance curves are
\begin{equation}
\overline{\mathcal G}_g^{(\eta)}(V_0;A)=
\sum_{m=-m_{\max}}^{m_{\max}}
\mathcal G_g[V_0+(m+\eta)\omega;A].
\label{eq:sector-resolved-curves}
\end{equation}
The corresponding unsummed sideband vector is
\begin{equation}
\boldsymbol G_g^{(\eta)}(A)=
\left(
\mathcal G_g[(m+\eta)\omega;A]
\right)_{m=-m_{\max}}^{m_{\max}}.
\label{eq:sideband-vector}
\end{equation}
At amplitudes \(A_a,A_b\), its normalised distance at \(V_0=0\) is
\begin{equation}
D_{G,g}^{(\eta)}=
\frac{\|\boldsymbol G_g^{(\eta)}(A_a)-\boldsymbol G_g^{(\eta)}(A_b)\|_2}
{\|\boldsymbol G_g^{(\eta)}(A_a)\|_2+
 \|\boldsymbol G_g^{(\eta)}(A_b)\|_2}.
\label{eq:sideband-distance}
\end{equation}
The absolute inverse-slope sensitivity of a scalar root is
\begin{equation}
\kappa_A^{(\eta)}=
\left|
\frac{\partial[\pi S_g^{(\eta)}(A)]}{\partial A}
\right|^{-1}_{A=A_{\rm root}}.
\label{eq:root-conditioning}
\end{equation}
To first order, it maps an absolute scalar-response uncertainty to an
absolute amplitude uncertainty as
\(\delta A\simeq\kappa_A^{(\eta)}\delta[\pi S_g^{(\eta)}]\).

For the symmetric path we define explicitly

\begin{equation}
S_{\rm sym}^{(0)}(A)=
\sum_{m=-m_{\max}}^{m_{\max}}
\mathcal G_{\rm sym}(m\omega;A)
=\overline{\mathcal G}_{\rm sym}^{(0)}(0;A),
\label{eq:symmetric-sum}
\end{equation}

with

\begin{equation}
\mu_L=m\omega,\qquad
\mu_R=-m\omega,\qquad
V_{LR}=2m\omega.
\end{equation}

Each terminal bias is referenced independently to the superconducting
condensate. Since \(2e^2/h=1/\pi\) in our
units, the Floquet-Majorana conductance-sum construction of
ref.~\cite{KunduSeradjeh2013} motivates the standard single-terminal
sum-rule root set

\begin{equation}
\mathcal R_{\rm 1t}^{\rm SR}
=\{A:\pi S_{\rm 1t}^{(0)}(A)=1\}.
\label{eq:single-terminal-root-set}
\end{equation}

The isolated-resonance limit and its interval interpretation are derived in
section~\ref{sec:ideal-plateau}. The root sets counted below instead use the
finite open device at its stated linewidth and temperature, and measure how
nonideal terms lift that ideal interval degeneracy.

Because \(S_{\rm 1t}^{(0)}\) is evaluated at finite temperature, with a finite
Floquet truncation and a stated bias cutoff \(m_{\max}\), membership in
\(\mathcal R_{\rm 1t}^{\rm SR}\) is a numerical level-set condition under
that truncation. It does not by itself establish an isolated-system Floquet
Majorana mode or the opening of both bulk quasienergy gaps.

For the two-terminal protocols we instead define common-reference
crossings,

\begin{equation}
\mathcal C_g^{\rm ref}
=\{A:\pi S_g(A)=1\},
\qquad g\in\{\mathrm{asym},\mathrm{sym}\}.
\end{equation}

Writing \(Y_g(A)=\pi S_g^{(0)}(A)\), we use \(Y_g=1\) as a convenient
baseline level set. For the symmetric-bias comparison, nearby levels
\(Y_{\rm sym}=1+\delta c\) are followed explicitly over a finite interval;
the construction is therefore based on the local shape of the response curve.

All crossing counts are conditional on the predefined amplitude windows. We
use ``crossing'' for a sign-changing root; a touching root satisfies the same
response equation without a sign change.
Sign-changing brackets are accepted only when they survive the baseline and
enlarged discretisations. A separate bounded-minimisation check searches for
tangential solutions, and a conservative endpoint marker identifies possible
roots truncated by the selected window. The complete residual, bracket, endpoint, and Sambe-window
checks are reported in supplementary sections S1--S3.
\subsection{Periodic bulk and Floquet diagnostics}
\label{subsec:2-4}

We construct the bulk model by periodically repeating the two-site unit cell
without changing its local parameters and by setting the intercell bonds equal
to the intracell bonds (\(r=1\)). We refer to it below as the \(r=1\) periodic
extension. In the
site-Nambu basis
\((a_e,a_h,b_e,b_h)\),

\begin{equation}
\mathcal H_{\rm bulk}(k,t)=
\begin{pmatrix}
h_a(t) & \mathcal H_{ab}(k)\\
\mathcal H_{ab}^\dagger(k) & h_b(t)
\end{pmatrix},
\qquad
\mathcal H_{ab}(k)=
\mathsf B_{\rm intra}+e^{-ik}\mathsf B_{\rm inter}^\dagger.
\end{equation}

We parameterise other periodic extensions by
\(\mathsf B_{\rm inter}=r\mathsf B_{\rm intra}\). Unless stated otherwise,
the detailed bulk and finite-chain comparisons use \(r=1\); selected nearby
values assess extension dependence.

The chosen periodic extension defines the bulk invariants used below. The
open double dot supplies the transport response and has no bulk invariant.
We therefore compare the transport response with the bulk gaps of the
specified \(r=1\) periodic extension.

For real ECT and CAR couplings and drive phases equal modulo \(\pi\), the
full matrices in site-major Nambu ordering obey particle--hole and centred effective
time-reversal symmetries generated by

\begin{equation}
\mathcal C=(\mathbb I_{\rm site}\otimes\tau_x)K,
\qquad
\Theta=K,
\qquad
\mathcal S=\Theta\mathcal C
=\mathbb I_{\rm site}\otimes\tau_x.
\end{equation}

In the centred time frame, these operations place the real-coupling protocol
in the Altland--Zirnbauer BDI symmetry class. They obey

\begin{equation}
\mathcal C\mathcal H_{\rm bulk}(k,t)\mathcal C^{-1}
=-\mathcal H_{\rm bulk}(-k,t),
\end{equation}

and, in the frame centred at the chiral-symmetry time \(t_\chi=0\),

\begin{equation}
\Theta
\mathcal H_{\rm bulk}(k,t_\chi+t)
\Theta^{-1}
=
\mathcal H_{\rm bulk}(-k,t_\chi-t).
\end{equation}

We use the half-period block construction for one-dimensional chiral
Floquet systems \cite{AsbothEtAl2014,CardosoEtAl2025} and define

\begin{equation}
F(k)=\mathcal T\exp\left[-i\int_{t_\chi}^{t_\chi+T_{\rm d}/2}
dt\,\mathcal H_{\rm bulk}(k,t)\right].
\label{eq:half-period-evolution}
\end{equation}

The second half cycle is fixed by chiral symmetry, and the one-period
evolution beginning at \(t_\chi\) factorises as

\begin{equation}
U(k)=\mathcal S F^\dagger(k)\mathcal S^{-1}F(k).
\label{eq:half-period-factorization}
\end{equation}

Midpoint propagation first produces \(F_{\rm raw}(k)\). Accumulated
roundoff normal to the unitary manifold is removed through the polar
projection obtained from a singular value decomposition (SVD),

\begin{equation}
F_{\rm raw}=L D R^\dagger,
\qquad
F_{\rm uni}=LR^\dagger
=F_{\rm raw}\left(F_{\rm raw}^\dagger F_{\rm raw}\right)^{-1/2}.
\label{eq:polar-projection}
\end{equation}

The raw unitarity residual and the factorisation residual in
equation~\eqref{eq:half-period-factorization} are retained as independent
convergence diagnostics. Their code-level definitions are
\begin{align}
r_{\rm unitary}
&=\max_k\left\|F_{\rm raw}^\dagger(k)F_{\rm raw}(k)-\mathbb I\right\|_F,
\\
r_{\rm fact}
&=\max_k
\frac{\left\|U_{\rm direct}(k)-
\mathcal S F_{\rm uni}^\dagger(k)\mathcal S^{-1}F_{\rm uni}(k)
\right\|_F}
{\max[\|U_{\rm direct}(k)\|_F,\epsilon_{\rm mach}]}.
\end{align}
Thus the reported entries are maxima over the stated momentum grid; the
raw unitarity norm is intentionally not divided by \(\|\mathbb I\|_F\).
In the canonical basis where
\(\mathcal S=\operatorname{diag}(\mathbb I,-\mathbb I)\), write

\begin{equation}
F_{\rm uni}(k)=
\begin{pmatrix}
a(k)&b(k)\\
c(k)&d(k)
\end{pmatrix}.
\end{equation}

The two BDI gap invariants are

\begin{equation}
\nu_0=\frac{1}{2\pi i}\int_{-\pi}^{\pi}dk\,
\partial_k\log\det b(k),
\qquad
\nu_\pi=\frac{1}{2\pi i}\int_{-\pi}^{\pi}dk\,
\partial_k\log\det d(k).
\label{eq:floquet-invariants}
\end{equation}

This construction does not require a continuous principal-log Floquet
Hamiltonian across the other quasienergy branch cut: \(\nu_0\) remains
well defined when only the \(\pi\) gap is closed, and conversely for
\(\nu_\pi\). Where both gaps are open, we also evaluate the two-time-frame
principal-log effective-Hamiltonian windings and recover the same ordered
pair. We do not use that auxiliary principal-log calculation to label a
point where either branch cut is crossed.

These invariants encode information in the complete
one-period evolution that is absent from a single effective static
Hamiltonian \cite{KitagawaEtAl2010,NathanRudner2015,RoyHarper2017,RudnerEtAl2013}.
Their class-D parities are \(|\nu_0|\bmod2\) and
\(|\nu_\pi|\bmod2\). Unitarity, chiral-symmetry, and integer-rounding
residuals are recorded for every invariant calculation. The static winding
\(w_{\rm st}\) is computed from the off-diagonal block of the chiral static
Bloch Hamiltonian using the same Brillouin-zone winding convention.

If \(\theta_\lambda(k)\) are eigenphases of the one-period unitary, the
quasienergy gaps are

\begin{equation}
\Delta_0=\min_{k,\lambda}\frac{|\theta_\lambda(k)|}{T_{\rm d}},
\qquad
\Delta_\pi=\min_{k,\lambda}
\frac{\pi-|\theta_\lambda(k)|}{T_{\rm d}}.
\label{eq:floquet-gaps}
\end{equation}

We assign each gap invariant only when its own gap exceeds the labelling
threshold \(\delta=2\times10^{-4}\). Thus \(\nu_0\) remains meaningful when
\(\Delta_0>\delta\) even if the zone-edge gap is closed, whereas \(\nu_\pi\) is then
left undefined. A complete \((\nu_0,\nu_\pi)\) label is reported only when
both gaps exceed the same tolerance. Reporting each invariant only when its
gap is open prevents an integer evaluated at a closed gap from being presented
as a topological label. The threshold controls only whether an invariant is displayed; it is
not used to fit the gap boundary \(A_c^{(\pi)}\).

\subsection{Finite-chain observables}
\label{subsec:2-5}

The finite chain uses the same onsite and bond blocks, no normal leads, and
even \(N\) with alternating phases
\(\phi_j=(j-1)\pi\); the leftmost site has phase zero. Swapping the two
terminations by a global phase shift of \(\pi\) is equivalent to a
half-period time translation for this harmonic protocol, so it does not
define an independent spectrum.

Quasienergy distances are measured on the Floquet circle,

\begin{equation}
d_\omega(\varepsilon,0)
=\min_{m\in\mathbb Z}|\varepsilon-m\omega|.
\end{equation}

Extended-zone modes are selected before folding, which avoids counting
different Sambe representatives as independent states. If \(d_1,d_2\) are
the distances of the two selected states and \(d_3\) is that of the next
state, we report

\begin{equation}
\delta E=d_1+d_2,\qquad
E_{\rm next}=d_3,\qquad
\Delta_{\rm iso}=
\max[d_3-\max(d_1,d_2),0].
\end{equation}

Particle-hole self-conjugate combinations of the two selected modes are normalised
and diagonalised with respect to the projected position operator. For
\(x_j=-1+2(j-1)/(N-1)\), their site weights are

\begin{equation}
w_j^{(a)}
=\sum_n\left(
|u_{jna}|^2+|v_{jna}|^2
\right),
\qquad
\sum_jw_j^{(a)}=1.
\end{equation}

The replica-summed pair weight plotted below is the mean of the two
individually normalised self-conjugate profiles,
\begin{equation}
w_j^{\rm pair}=\frac{1}{2}\left[w_j^{(L)}+w_j^{(R)}\right].
\label{eq:pair-weight}
\end{equation}

Writing \(x_a=\sum_jx_jw_j^{(a)}\) and ordering the modes from left to
right, the separation and outermost-site weight are

\begin{equation}
D_{\rm sep}=\frac{|x_R-x_L|}{2},
\qquad
W_{\rm out}=
\frac{w_1^{(L)}+w_N^{(R)}}{2}.
\end{equation}

Thus \(D_{\rm sep}\to1\) for modes centred at opposite ends. Both Nambu
components and all Sambe replicas are included in \(w_j^{(a)}\).  Reporting
splitting together with isolation and spatial localisation follows the
broader lesson that a near-zero eigenvalue alone is not a sufficient
finite-chain quality measure
\cite{SeoaneSoutoEtAl2023,SvenssonLeijnse2024,LuethiEtAl2024,LiuEtAl2024}.

Independent Gaussian onsite disorder is introduced as

\begin{equation}
\epsilon_j\rightarrow\epsilon_j+\delta\epsilon_j,
\qquad
\delta\epsilon_j\sim\mathcal N(0,W_{\rm dis}^2).
\end{equation}

This preserves the BdG particle--hole structure and, for the real model, the
BDI constraints, while a generic realisation breaks the exchange--half-period
symmetry. We report medians and 16--84 percentile intervals over 100
realisations for each nonzero disorder strength.

\FloatBarrier
\subsection{Numerical settings and convergence criteria}
\label{subsec:2-6}

The principal numerical settings are collected in table~\ref{tab:numerics} so that the transport
and bulk calculations can be reproduced without relying on implementation
defaults.

\begin{table}[tb]
  \caption{Numerical settings for the finite-temperature root surveys, bulk calculations, and crossing comparison.}
  \label{tab:numerics}
  \centering
  \small
  \setlength{\tabcolsep}{4pt}
  \footnotesize
  \begin{tabular}{lcc}
    \hline
    quantity & main calculation & convergence calculation \\
    \hline
    sideband-bias cutoff & \(m_{\max}=10\) & \shortstack{survey: \(m_{\max}=8,10\);\\crossing-vector check:\\\(m_{\max}=10,12\)} \\
    Sambe truncation & automatic even \(N_F\) (28 at crossings) & \shortstack{margin 16\\(\(N_F=36\) at crossings)} \\
    coarse transport energy grid & \(M=\max[201,2\lceil\beta\omega/1.6\rceil+1]\) & \(M_{\rm high}=2M-1\) \\
    transport integration grid & \(M_{\rm fine}=4001\) & \(M_{\rm fine}=8001\) \\
    integration interval & \([-\omega/2,\omega/2]\) & same \\
    interpolation and quadrature & cubic spline; trapezoidal & same \\
    initial root-map amplitude spacing & \(\delta A=0.005\) & bracket refinement below \\
    crossing bracket tolerance & \(5\times10^{-5}\) (survey) & \(10^{-5}\) (reported roots) \\
    touching-root minimisation tolerance & \(10^{-5}\) & \(10^{-5}\) \\
    crossing-root existence criterion & sign-changing bracket & present at both resolutions \\
    touching-root residual tolerance & \(10^{-4}\) & required at both resolutions \\
    bulk gap scan & \(N_k^{\rm coarse}=81,\ N_t=360,\ {\rm Tol}_k=10^{-9}\) & \(161,\ 720,\ 10^{-10}\) \\
    half-period winding grid & \(N_k=201,\ N_t=360\) & \(N_k=401,\ N_t=720\) \\
    invariant-labelling gap threshold & \(\delta=2\times10^{-4}\) & boundary fit independent of \(\delta\) \\
    \hline
  \end{tabular}
\end{table}

Here \({\rm Tol}_k\) is the absolute tolerance used in the local momentum
minimisation of the quasienergy gap.

The zero-temperature ideal plateau is evaluated directly from the selected
contact blocks, without energy quadrature, using \(N_F=46\), \(|m|\leq12\),
\(\eta_{\rm R}=10^{-6}\), and \(\Gamma=0.02\). Linewidth, Sambe-window, and
finite-bias-window controls, together with the common 61-point response/bulk grid,
are specified in supplementary section S9.

The automatic even-Sambe cutoff is chosen pointwise, with \(A_{\max}\) set to
the amplitude at the evaluated parameter point. It combines the largest included drive,
onsite, bond, bias, and thermal scales with a stated replica margin, namely the
number of replicas retained beyond the automatic cutoff.
Independent symmetric odd-\(N_F\) Sambe truncations test the representative low- and
high-frequency root pairs and the two symmetric-bias crossings. The cutoff formula,
window dimensions, and root displacements are tabulated in supplementary
sections S2 and S3.
The dense amplitude scan and its local zone-edge boundary refinement use the
baseline and convergence grids in table~\ref{tab:numerics}; the complete
amplitude meshes and key-point settings are reported in supplementary section
S4. Finite-chain calculations at \(A_-\) and \(A_+\) use
\(N=12,16,24,32,48,64\) and Sambe
margins 8, 12, and 16. Their largest margin spread motivates the conservative
\(2\times10^{-12}\) numerical resolution floor: the \(N=48\) and 64 splittings are
reported as unresolved rather than as exact machine-level values.

The distance between two root sets is the symmetric nearest-neighbour
(Hausdorff) distance

\begin{equation}
d_H(X,Y)=
\max\left[
\max_{x\in X}\min_{y\in Y}|x-y|,
\max_{y\in Y}\min_{x\in X}|x-y|
\right].
\end{equation}

Increasing \(m_{\max}\) from 8 to 10 changes the sampled map and symmetric-bias root
sets by at most \(9.83\times10^{-6}\). Representative roots are also
recomputed with the enlarged Floquet and energy grids. The symmetric
odd-\(N_F\) truncations preserve the low- and high-frequency root pairs and the symmetric-bias
crossing pair; their maximum displacement from the corresponding
enlarged-grid even-\(N_F\) roots is \(5.86\times10^{-6}\). A no-root
control retains zero sign changes in both odd-\(N_F\) truncations.

\FloatBarrier
\section{\texorpdfstring{Antiphase symmetry and the \(\pi\)-gap constraint}{Antiphase symmetry and the pi-gap constraint}}
\label{sec:time-glide-constraint}

We now derive the analytical bulk constraint that distinguishes the
equal-amplitude antiphase line. To derive the covariance and identify its
fixed line in parameter space, temporarily generalise the onsite drive to
\begin{equation}
\epsilon_a(t)=\epsilon_0+A_a\cos(\omega t),\qquad
\epsilon_b(t)=\epsilon_0-A_b\cos(\omega t).
\label{eq:unequal-amplitude-family}
\end{equation}
Let \(p=(A_a,A_b)\), \(\bar p=(A_b,A_a)\), and denote the corresponding
half-period evolution by \(F_p(k)\). For equal onsite offsets, real ECT and
CAR couplings, and antiphase onsite modulation, direct substitution into the
Bloch Hamiltonian gives the exact exchange--half-period covariance
\begin{equation}
\mathsf G_{\rm tg}\mathcal H_p(k,t)\mathsf G_{\rm tg}^{-1}
=\mathcal H_{\bar p}(-k,t+T_{\rm d}/2),\qquad
\mathsf G_{\rm tg}=\sigma_x\otimes\tau_z.
\label{eq:time-glide-identity}
\end{equation}
On the fixed line \(p=\bar p\), equation~\eqref{eq:time-glide-identity}
is an order-two time-glide symmetry. Combining it with the centred chiral
factorisation yields
\begin{equation}
F_{\bar p}(-k)^\dagger=P F_p(k)P,
\qquad P=i\mathcal S\mathsf G_{\rm tg}=\sigma_x\otimes\tau_y.
\label{eq:half-period-exchange-conjugation}
\end{equation}
In the canonical chiral basis of section~\ref{subsec:2-4}, define
\(f_p(k)=\det d_p(k)\) and \(g_p(k)=\det b_p(k)\). The blocks
\(a_p\) and \(d_p\) are both \(2\times2\). Moreover,
\(\operatorname{Tr}\mathcal H_p=0\) gives \(\det F_p=1\), and Jacobi's
complementary-minor identity for the unitary block matrix gives
\(\det a_p=\det d_p^*\). Because \(P\) is off-diagonal in the chiral
grading, equation~\eqref{eq:half-period-exchange-conjugation} implies
\begin{equation}
f_{\bar p}(-k)=f_p(k),\qquad
f_{\bar p}(k)=f_p(-k).
\label{eq:master-determinant-relations}
\end{equation}
Particle--hole symmetry separately gives \(f_p(-k)=f_p(k)^*\). On the
time-glide-symmetric line, the two relations therefore reduce to
\begin{equation}
f(-k)=f(k)\in\mathbb R.
\label{eq:real-even-detd}
\end{equation}
Within the canonical half-period construction, \(f(k)=0\) is equivalent to
an eigenvalue \(-1\) of the one-period evolution
\cite{AsbothEtAl2014}, and hence to a \(\pi\)-gap closing. The closing is
therefore one real condition in \((A,k)\), rather than two conditions on a
generic complex determinant. A continuous, real, nonzero \(f(k)\) has
constant sign and zero winding, so
\begin{equation}
\Delta_\pi>0\quad\Longrightarrow\quad\nu_\pi=0
\label{eq:pi-gap-obstruction}
\end{equation}
on the equal-amplitude antiphase line; \(\nu_\pi\) is undefined wherever
\(\Delta_\pi=0\). No corresponding real-even restriction is imposed on
\(g_p(k)=\det b_p(k)\), so \(\nu_0\) may remain nonzero. A relative phase
detuning removes equation~\eqref{eq:time-glide-identity}; the complex
closing condition is then restored and generically leaves isolated
class-D closings rather than an extended nodal interval.

\FloatBarrier
\section{Ideal plateau and finite-length recovery}
\label{sec:ideal-plateau}

The established Floquet conductance sum rule can be written in terms of the
contact-site Sambe amplitudes of an isolated resonance. Let
\(u_\alpha^{c,(m)}\) and \(v_\alpha^{c,(m)}\) be its electron and hole
components at the contacted site and define
\(\|z_\alpha^c\|^2=\sum_m|z_\alpha^{c,(m)}|^2\). In the weak-contact,
zero-temperature limit, ref.~\cite{KunduSeradjeh2013} gives
\begin{equation}
\widetilde{\mathcal G}_\alpha
=G_M\left[
\frac{2\|u_\alpha^c\|\|v_\alpha^c\|}
{\|u_\alpha^c\|^2+\|v_\alpha^c\|^2}
\right]^2.
\label{eq:ideal-contact-norm}
\end{equation}
Particle--hole symmetry enforces
\(\|u_M^c\|=\|v_M^c\|\) for a Floquet Majorana, yielding
\begin{equation}
\widetilde{\mathcal G}_M=G_M=\frac{1}{\pi}
\label{eq:ideal-plateau-principle}
\end{equation}
in our units. In the single-terminal convention this response is
\(S_{\rm 1t}^{(0)}=\widetilde{\mathcal G}_\alpha\). Hence, if
\(\mathcal I_M\) is a connected amplitude interval supporting the contacted
endpoint mode,
\begin{equation}
A\in\mathcal I_M\quad\Longrightarrow\quad
\pi S_{\rm 1t}^{(0)}(A)=1,
\qquad
\mathcal I_M\subseteq\{A:\pi S_{\rm 1t}^{(0)}(A)=1\}.
\label{eq:ideal-forward-interval}
\end{equation}
The forward map is therefore non-injective on \(\mathcal I_M\): individual
sideband contributions may vary with \(A\), but their sum is pinned and
\(\partial_A S_{\rm 1t}^{(0)}=0\). A complete sweep may still locate an
edge or extremum; equation~\eqref{eq:ideal-forward-interval} concerns
inversion of one scalar value.

We next test the ideal-limit sum-rule relation in the geometry for which it
applies. A
finite open chain is contacted only at its left endpoint and is evaluated
at zero temperature.  To represent the long-chain-first order of limits numerically
we use a positive retarded regulator \(\eta_{\rm R}\).  Let
\(\lvert L\rangle\) and \(\lvert R\rangle\) be the two position-resolved,
particle--hole-self-conjugate modes. In this basis the projected Hamiltonian
is
\begin{equation}
H_M=\begin{pmatrix}0&-i\varepsilon_M\\
i\varepsilon_M&0\end{pmatrix},
\qquad \delta E=d_1+d_2=2\varepsilon_M,
\label{eq:two-majorana-hamiltonian}
\end{equation}
so its poles are \(\pm\varepsilon_M\), whereas \(\delta E\) is the full
pair separation reported in the finite-chain diagnostics. If \(P_c\)
projects onto both Nambu components and all Sambe replicas of the contacted
endpoint, define
\begin{equation}
w_L=\langle L\rvert P_c\lvert L\rangle,
\qquad \Gamma_M=\frac{\Gamma w_L}{2}.
\label{eq:projected-majorana-width}
\end{equation}
The factor one half follows from the implemented retarded self-energy
\(-i\Gamma P_c/2\). Neglecting the exponentially small projection onto
\(\lvert R\rangle\), direct inversion of the projected Green function gives
\begin{equation}
\pi S_{\rm 2M}^{(0)}\simeq
\left[
\frac{\eta_{\rm R}\Gamma_M}
{\varepsilon_M^2+\eta_{\rm R}^2+\eta_{\rm R}\Gamma_M}
\right]^2.
\label{eq:two-majorana-crossover}
\end{equation}
The corresponding isolated-resonance hierarchy is
\begin{equation}
\frac{\varepsilon_M^2(N)}{\Gamma_M}\ll\eta_{\rm R}\ll\Gamma_M,
\qquad
\max(\eta_{\rm R},\Gamma_M)\ll
\Delta_0,\Delta_{\rm iso}^{(0)}.
\label{eq:ordered-majorana-limit}
\end{equation}
Here \(\Delta_{\rm iso}^{(0)}\) is the separation from other excitations
relevant to the zero-quasienergy resonance. No independent \(\pi\)-gap
condition enters this zero-quasienergy sum-rule limit. The long-chain limit is taken
before \(\eta_{\rm R}\to0^+\); reversing these limits at finite \(N\)
resolves the split pair at exactly zero bias and suppresses the plateau.

\subsection{Sweet-point ideal-limit benchmark}
\label{subsec:ideal-positive-control}

The cleanest benchmark uses
\begin{equation}
\epsilon_0=0,\qquad t_c=\gamma_S=0.5,\qquad \omega=1.6,
\label{eq:sweet-control-parameters}
\end{equation}
with the undriven parameters fixed at the static Kitaev sweet point and the
same antiphase onsite modulation as in the rest of the paper.
For the response and bulk checks, define the common grid
\begin{equation}
\mathcal A_{\rm grid}=\{0,0.02,\ldots,1.20\}.
\end{equation}
For \(N=64\), \(\eta_{\rm R}=10^{-6}\), and
\(\Gamma=0.01,0.02,0.04\), all sampled responses lie on the plateau shown
in figure~\ref{fig:ideal-plateau}(a):
\begin{equation}
\max_{\substack{A\in\mathcal A_{\rm grid}\\
\Gamma\in\{0.01,0.02,0.04\}}}
|\pi S^{(0)}(A)-1|=7.14\times10^{-4}.
\label{eq:sweet-plateau-error}
\end{equation}
The largest pointwise spread among the three linewidths is
\(6.44\times10^{-4}\). On the same 61-point grid, the minimum sampled
gaps are \(\Delta_0=0.1463\) and \(\Delta_\pi=0.2000\), and every sampled point
has \((\nu_0,\nu_\pi)=(-1,0)\). A finite grid does not establish gap
continuity between sampled amplitudes. The drive
redistributes individual sideband contributions while their sum remains
pinned, numerically realising the forward implication in
equation~\eqref{eq:ideal-forward-interval}.

\subsection{Finite-length recovery along the main parameter path}
\label{subsec:length-regularization}

\begin{figure}[tb]
  \centering
  \includegraphics[width=\linewidth]{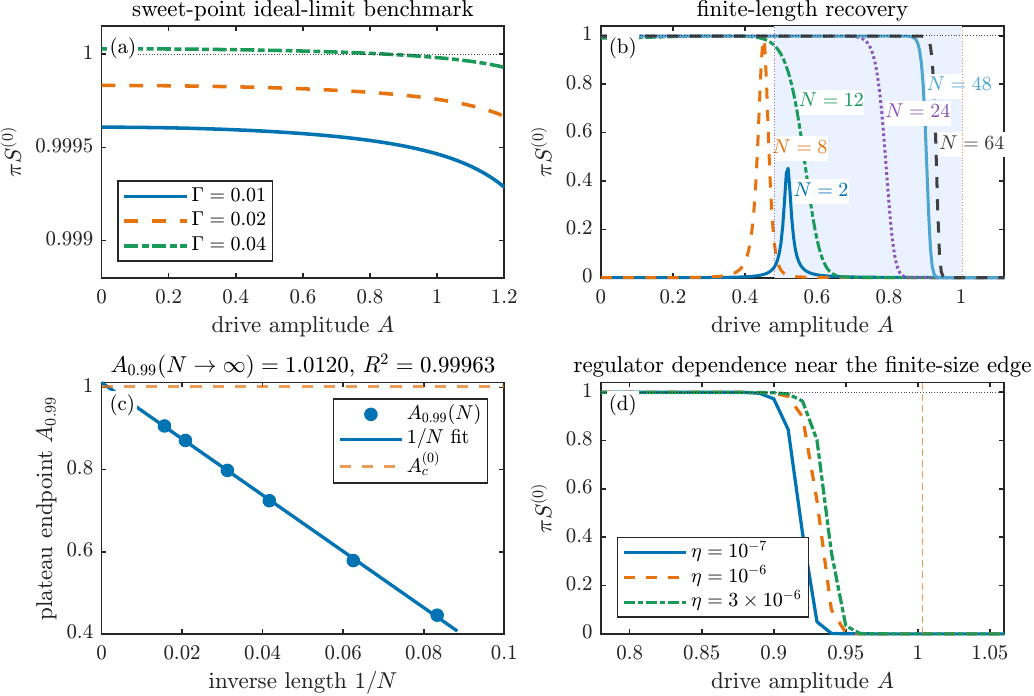}
  \caption{Ideal plateau and finite-length recovery. (a) With the
  undriven parameters set to the Kitaev sweet point, the \(N=64\) zero-quasienergy sum remains within
  \(7.14\times10^{-4}\) of the ideal value for three weak endpoint-contact
  linewidths; note the expanded vertical scale. (b) Selected lengths on the
  main parameter path show finite-size recovery towards a
  broad response plateau. The pale interval marks the fully gapped region with
  \((\nu_0,\nu_\pi)=(-1,0)\); the zero-quasienergy plateau also extends into the
  unshaded \(\pi\)-gapless interval. (c) The threshold-defined plateau endpoint
  \(A_{0.99}\) is well described by a linear fit in \(1/N\)
  over the tested lengths; its threshold-dependent extrapolation provides
  a finite-size consistency check against the bulk zero-gap transition.
  (d) Retarded-regulator check at \(N=64\).  The regulator
  resolves the finite-splitting crossover in
  equation~\eqref{eq:two-majorana-crossover} and is not a
  physical temperature.}
  \label{fig:ideal-plateau}
\end{figure}

We next restore the parameters used for the open-double-dot calculation,
\begin{equation}
(\epsilon_0,t_c,\gamma_S,\omega)=(0.24,0.5,0.35,1.6),
\end{equation}
and scan \(N=2,4,6,8,12,16,24,32,48,64\) with one endpoint contact.
The short systems do not display a quantised interval.  A plateau appears
at \(N=12\) and expands monotonically with length
(figure~\ref{fig:ideal-plateau}(b)).  For a threshold \(q\), we define the
endpoint of the connected near-plateau interval containing \(A=0\) by
\begin{equation}
A_q(N)=\sup\left\{A:[0,A]\subseteq
\left\{A':\pi S^{(0)}(A')\geq q\right\}\right\}.
\label{eq:connected-plateau-endpoint}
\end{equation}
For \(q=0.99\), we obtain
\begin{equation}
\begin{split}
A_{0.99}(N=12,16,24)&=(0.446,0.579,0.724),\\
A_{0.99}(N=32,48,64)&=(0.798,0.871,0.906).
\end{split}
\label{eq:plateau-endpoints}
\end{equation}
A linear scaling diagnostic in \(1/N\) gives
\begin{equation}
A_{0.99}(N\to\infty)=1.0120,\qquad R^2=0.99963.
\label{eq:plateau-edge-fit}
\end{equation}
The extrapolation lies within \(8.7\times10^{-3}\) of the bulk zero-gap
transition
\(A_c^{(0)}\simeq1.00325\).  Because the endpoint depends on the chosen
0.99 threshold, the amplitude grid, and higher-order finite-size
corrections, equation~\eqref{eq:plateau-edge-fit} is a scaling check rather
than a new estimator of \(A_c^{(0)}\). Threshold-sensitivity checks are
reported in supplementary section S9.

The same order-of-limits behaviour is also visible at fixed amplitude. At the
topological reference point \(A=0.875\), \(\pi S^{(0)}\) evolves from 0.00050 at \(N=24\)
to 0.03077, 0.98376, and 0.99960 at \(N=32,48,64\), respectively.  The
slow recovery agrees with the extracted localisation length
and finite-size splitting.  At \(A=1.10\), beyond the zero-gap
transition, the \(N=64\) value is only
\(2.44\times10^{-4}\).  The plateau therefore tracks the endpoint mode,
not a generic long-chain background.

Figure~\ref{fig:ideal-plateau}(d) shows that
\(\eta_{\rm R}=10^{-7},10^{-6},3\times10^{-6}\) agree on the
interior plateau and separate near the finite-size edge.  At \(N=64\) and \(A=0.875\), the projected low-energy quantities are
\[
\varepsilon_M=2.6440\times10^{-7},\qquad
w_L=0.512529,\qquad
\Gamma_M=5.1253\times10^{-3}.
\]
The remote-to-left contact-weight ratio is \(5.22\times10^{-13}\), so the
single-contact projection is well controlled. The crossover scale is
\begin{equation}
\frac{\varepsilon_M^2}{\Gamma_M}
=\frac{\delta E^2}{2\Gamma w_L}
=1.3640\times10^{-11}.
\end{equation}
Because \(w_L\) is close to one half, the simpler quantity
\(\delta E^2/\Gamma=1.3982\times10^{-11}\) is numerically close; the defining
convention is given above. Equation~\eqref{eq:two-majorana-crossover}
reproduces the extended small-\(\eta_{\rm R}\) check in supplementary
section S9 with a maximum absolute error \(6.37\times10^{-5}\); the
remaining difference is the nonresonant
background omitted by the two-mode projection. Full Sambe-window,
finite-bias-window, solver-residual, and order-of-limits checks are given in
supplementary section S9.

\section{Finite-device roots and protocol dependence}
\label{sec:crossings}

\subsection{Single-terminal roots at finite length, linewidth, and temperature}
\label{subsec:3-1}

For \(\epsilon_0=0\), \(\omega=1.1\), \(\beta=100\), and
\(\Gamma_N=0.10\), the single-terminal function
\(f_{\rm 1t}^{(0)}(A)=\pi S_{\rm 1t}^{(0)}(A)-1\) is nonmonotonic. The
baseline even-\(N_F\) calculation gives two high-resolution sign-changing
roots,

\begin{equation}
A_1=0.35993,\qquad A_2=0.44476.
\end{equation}

The same structure persists at higher frequency. At
\(\omega=2.4\) and \(\Gamma_N=0.20\), the roots are
\(A_1=1.21258\) and \(A_2=1.35969\). The two symmetric odd-\(N_F\) Sambe
truncations reproduce the low- and high-frequency pairs within the numerical
resolution quoted above. Representative convergence data, including
bracket widths, residuals, and cutoff drift, are reported in supplementary
table S2. The complete machine-readable root tables accompany the
reproducibility data.

The root-pair statement concerns inversion of a fixed response value. An
independent direct-propagator
calculation for the closed \(N=2\) BdG problem places the minimum splitting
of the particle--hole-related quasienergy pair nearest zero at
\(A_{\rm split}=0.3987055\) for \(\omega=1.1\) and at 1.2808330 for
\(\omega=2.4\). The open single-terminal response maxima lie between the
corresponding root pairs: at the representative linewidths used above they
occur at \(A_{\rm peak}=0.401656\) and 1.284819, respectively. At
\(\Gamma_N=0.05\), the offsets \(A_{\rm peak}-A_{\rm split}\) decrease to
\(1.16\times10^{-3}\) and \(1.03\times10^{-4}\). Thus an amplitude sweep can
track the location of the closed-system splitting minimum in the weak-contact
limit, while finite contact broadening produces a systematic shift. A full
sweep can locate the maximum, although one response value occurs on both
sides of it. The propagation,
peak-location, and linewidth tables are given in supplementary section S11.

An independent bulk calculation at these four representative roots finds both
quasienergy gaps open and \((\nu_0,\nu_\pi)=(-1,0)\) in every case. The
root-pair examples therefore give multiple isolated, fully gapped
solutions carrying the same \((-1,0)\) label. The endpoint labels do not
determine whether a gap closes between each root pair; no claim about the
intervening paths is made here.

The repeated numerical values of the zone-edge gaps follow analytically. For
equal intra- and intercell bonds (\(r=1\)), the bond block at \(k=\pi\) is
\begin{equation}
\mathcal H_{ab}(\pi)=\mathsf B-\mathsf B^T
=2\gamma_S i\tau_y.
\label{eq:kpi-bond-pinning}
\end{equation}
The alternating drive contribution commutes with the residual \(k=\pi\)
Hamiltonian and integrates to zero over one period. The point quasienergies
are consequently generated by the amplitude-independent scale
\begin{equation}
E_\pi=\sqrt{\epsilon_0^2+(2\gamma_S)^2},\qquad
\delta_\pi(k=\pi)=
\min_{n\in\mathbb Z}\left|E_\pi-(n+\tfrac12)\omega\right|.
\label{eq:kpi-gap-pinning}
\end{equation}
For \(\epsilon_0=0\), this gives \(\Delta_\pi=0.15\) at \(\omega=1.1\)
and \(0.50\) at \(\omega=2.4\), because \(k=\pi\) is the global minimiser at
the four listed roots. Direct time-evolution evaluations at
\(N_t=360,720,1440\) reproduce these values to \(1.44\times10^{-15}\).
Away from these conditions the global minimum can move away from the pinned
point; supplementary section S2 checks this distinction.

\begin{figure}[tb]
  \centering
  \includegraphics[width=\linewidth]{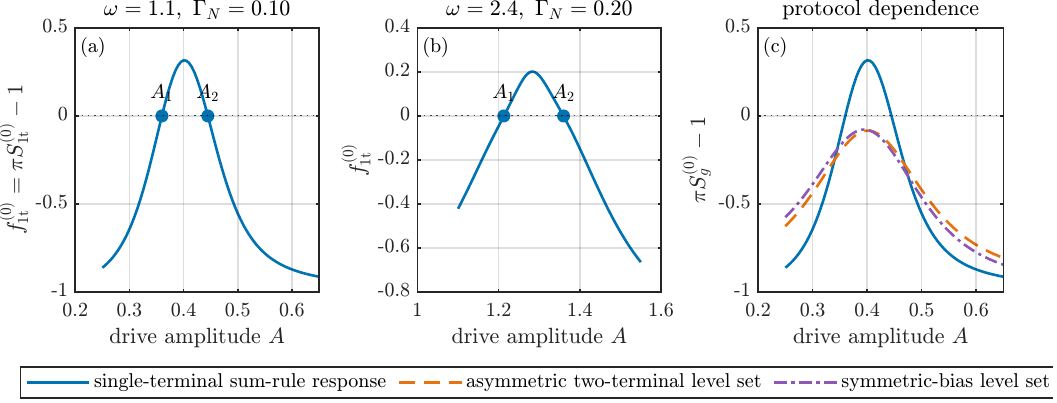}
  \caption{Finite-device root pairs and protocol dependence. (a) At
  $\omega=1.1$ and $\Gamma_N=0.10$,
  $f_{\rm 1t}^{(0)}(A)=\pi S_{\rm 1t}^{(0)}(A)-1$ has two converged
  single-terminal sum-rule roots. (b) The two-root structure persists at
  $\omega=2.4$ and $\Gamma_N=0.20$. All four marked roots are fully gapped
  with $(\nu_0,\nu_\pi)=(-1,0)$ in the specified periodic extension.
  (c) At the parameters of panel (a), the scalar response changes with the
  terminal configuration and bias protocol; the dotted horizontal line is
  the zero of the displayed residual. Numerical root-finding and truncation checks are
  collected in supplementary section S2.}
\label{fig:single-terminal-roots}\end{figure}

The representative root pairs and their convergence checks are summarised in figure~\ref{fig:single-terminal-roots}.

\FloatBarrier
The frequency--broadening scan uses
\[
\omega=\{1.1,1.3,1.6,2.0,2.4\},\qquad
\Gamma_N=\{0.05,0.10,0.15,0.20,0.25,0.30\}.
\]
The frequency-dependent amplitude windows are stated in every panel of
figure~\ref{fig:protocol-map} and tabulated in supplementary section~S1.
The windows were chosen during the exploratory stage to cover the first
nonmonotonic response lobe and were frozen before the convergence analysis.
All counts below are consequently conditional on those predefined windows.

At \(\Gamma_N=0.05\), the standard single-terminal response has no crossing
within these windows. For every sampled frequency, the response has
two crossings at each \(\Gamma_N=0.10,\ldots,0.30\). The tangency search finds
no hidden even-multiplicity root in the no-crossing cells. These results
demonstrate finite-device rounding of the ideal plateau into multiple roots
within the frozen windows above the onset of the two-crossing regime.

A targeted linewidth refinement at \(\omega=1.1\) resolves the onset between
the two sampled linewidths. On the enlarged grid, the response maximum is
tangent to the reference level at
\((\Gamma_N^\star,A^\star)=(0.05194,0.39993)\); the baseline-grid estimate is
\((0.05135,0.39958)\). The local derivative is consistent with zero and the
curvature is negative, so the crossing count changes from zero to two through
a level-set tangency. The finite-device response therefore undergoes a
bifurcation while the bulk classification remains unchanged; the calculation
and convergence drift are given in supplementary section~S10.

In the calculated examples, finite size, contact broadening, and finite
temperature round the ideal plateau and make the map
\(A\mapsto S_{\rm 1t}^{(0)}(A)\) nonmonotonic. The resulting multiple roots are
cutoff-stable, but their positions depend on the measurement protocol; we do
not attribute the root count to any one correction in isolation.

\begin{figure}[tb]
  \centering
  \includegraphics[width=\linewidth]{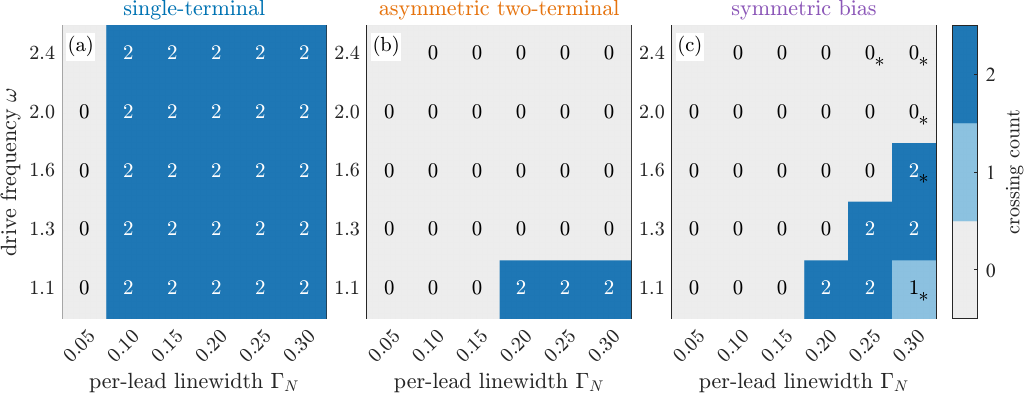}
  \caption{Crossing counts within the first nonmonotonic response lobe and its
  predefined amplitude windows.
  Panels (a)--(c) show the number of sign-changing solutions for the
  single-terminal, asymmetric two-terminal, and symmetric-bias protocols.
  The first-lobe windows are
  $A\in[0.25,0.65]$, $[0.35,0.85]$, $[0.60,1.00]$,
  $[0.80,1.35]$, and $[1.10,1.55]$ for
  $\omega=1.1$, $1.3$, $1.6$, $2.0$, and $2.4$, respectively;
  $\Gamma_N$ denotes the linewidth of each attached normal lead.
  An asterisk marks an endpoint with $|f_g(A_{\rm end})|<0.05$, indicating a
  possible root beyond the selected window; it is not included in the count.
  Branch trajectories and the representative
  root-convergence scales are shown in supplementary section S3.}
\label{fig:protocol-map}\end{figure}
\FloatBarrier

\subsection{Terminal and bias dependence}
\label{subsec:3-2}

Changing the protocol separates two effects. Decoupling the right lead
changes the retarded open-system kernel. Changing from asymmetric to
symmetric bias leaves the couplings fixed but changes the direction in
\((\mu_L,\mu_R)\) space along which the current is differentiated.

The two-terminal crossing maps are much more restricted than the
single-terminal map. The asymmetric response has two crossings only for
\(\omega=1.1\) and \(\Gamma_N=0.20,0.25,0.30\) in the displayed windows.
The symmetric-bias response has two crossings at
\((\omega,\Gamma_N)=(1.1,0.20)\), \((1.1,0.25)\),
\((1.3,0.25)\), \((1.3,0.30)\), and \((1.6,0.30)\).
At \((1.1,0.30)\), only one symmetric-bias crossing lies inside the chosen
window; its lower endpoint is marked by the conservative near-target
boundary flag. No symmetric-bias crossing is found in the displayed
windows at \(\omega=2.0\) or 2.4.

Five cells in the complete map carry endpoint flags. Only the
\((\omega,\Gamma_N)=(1.1,0.30)\) symmetric-bias cell contains one interior
crossing; the remaining flags mark possible boundary proximity and
do not alter the displayed crossing counts.

These integers count finite-window solutions to protocol-specific response
equations; bulk phases are classified separately. The tangency search confirms
that the zero-count cells contain no additional touching roots within the
stated tolerance. The endpoint flags indicate only that the
displayed window may truncate additional structure; they do not establish a
root outside that window.

The protocol-dependent crossing counts and branches are collected in figure~\ref{fig:protocol-map}.

\FloatBarrier
\section{Static folded resonance and Floquet topology}
\label{sec:bulk}

We now consider the \(r=1\) periodic extension at
\(\epsilon_0=0.24\) and \(\omega=1.6\). At \(A=0\), the
ordinary static BdG gap is
\(\Delta_{\rm BdG}^{\rm st}=0.65929\), and the static BDI winding is
\(w_{\rm st}=-1\). The undriven Hamiltonian is therefore a statically gapped
topological reference with odd class-D parity.

Let \(E_+(k)\) denote the upper of the two positive eigenvalues of the static
four-band Bloch Hamiltonian. Two symmetry-related momenta,
\(k_\star\simeq\pm2.81222\), satisfy
\(E_+(k_\star)=\omega/2\) to machine precision. Floquet folding consequently
gives

\begin{equation}
\Delta_0(A=0)=0.36,\qquad \Delta_\pi(A=0)=0.
\end{equation}

Thus the statically gapped topological reference carries a Floquet-zone-edge
resonance at \(A=0\), where only the zero quasienergy gap is open.

The real-even determinant reveals two nodal regimes within the gapless
interval. Introduce its values at the particle--hole-invariant momenta,
\begin{equation}
\mathcal D_0(A)=f(A,0),\qquad \mathcal D_\pi(A)=f(A,\pi).
\label{eq:endpoint-determinants}
\end{equation}
For the \(r=1\) periodic extension, \(\mathcal D_\pi\) is pinned exactly:
\begin{equation}
\mathcal D_\pi(A)=
\cos^2\!\left[\frac{T_{\rm d}}{2}
\sqrt{\epsilon_0^2+4\gamma_S^2}\right]
=1.38150398\times10^{-2}.
\label{eq:exact-dpi-pinning}
\end{equation}

\begin{figure}[tb]
  \centering
  \includegraphics[width=\linewidth]{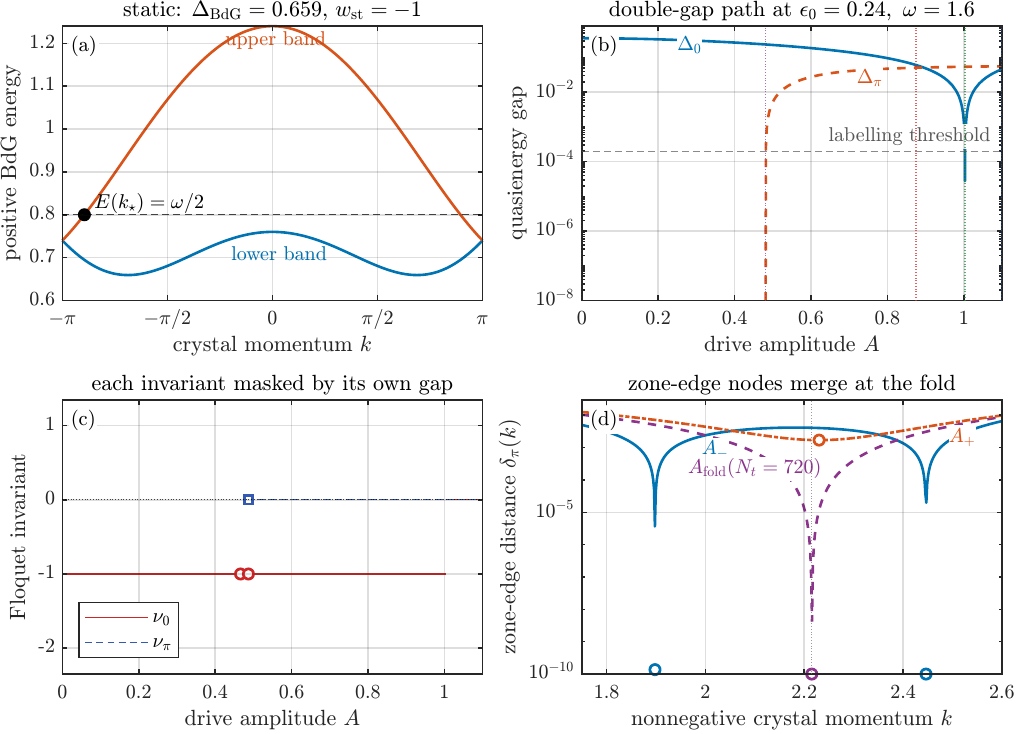}
  \caption{Floquet topology constrained by time-glide symmetry at $\epsilon_0=0.24$ and
  $\omega=1.6$ for the $r=1$ periodic extension. (a) Positive static BdG bands at
  $A=0$. The marked momenta satisfy $E_+(k_\star)=\omega/2$ and generate the
  folded zone-edge resonance. (b) Zero- and zone-edge gaps; the horizontal
  line is the $2\times10^{-4}$ labelling threshold. The shaded regions
  distinguish the one-node, two-node, and fully gapped regimes in
  $0\leq k\leq\pi$. (c) Floquet invariants, shown only where the associated
  quasienergy gap is open. The open markers highlight the invariant values at
  the two zero-quasienergy response-crossing amplitudes $A_-$ and $A_+$; they
  do not represent additional data sets. At both crossings, the zero gap is
  open and $\nu_0=-1$ (red circles). At $A_+$, the $\pi$ gap is also open and
  $\nu_\pi=0$ (blue square). No blue marker is shown at $A_-$ because the
  $\pi$ gap is closed and $\nu_\pi$ is therefore undefined.
  (d) Momentum-resolved zone-edge distance at
  $A_-$, $A_{\rm fold}$, and $A_+$. The two zeros present at $A_-$ merge at
  $A_{\rm fold}$ and disappear on the gapped side.}
  \label{fig:bulk-certification}
\end{figure}
\FloatBarrier

Its drift over \(0\leq A\leq1.2\) is below
\(2.6\times10^{-16}\). At small amplitude,
\(\mathcal D_0\mathcal D_\pi<0\), so continuity forces an interior node in
the nonnegative half Brillouin zone. At its endpoint \(k=0\),
\begin{equation}
A_{\rm ep}=0.251870,
\qquad \mathcal D_0(A_{\rm ep})=0,
\label{eq:endpoint-event}
\end{equation}
the endpoint determinant vanishes and a second node appears while the
inherited finite-momentum node remains. For \(0\leq A<A_{\rm ep}\), the
nonnegative half Brillouin zone contains one interior node; for
\(A_{\rm ep}<A<A_c^{(\pi)}\), both nodes lie in the interior.
The quoted endpoint is the \(N_t=720\) value; its shift from \(N_t=360\) is
\(2.40\times10^{-6}\), as documented in the supplementary material.

The two interior nodes finally annihilate at a nondegenerate fold. A
continuous local scan and gapped-side fit give
\begin{equation}
A_c^{(\pi)}\simeq0.481022,\qquad
\Delta_\pi(A)\simeq0.27962[A-A_c^{(\pi)}],
\quad 0<A-A_c^{(\pi)}\lesssim2.8\times10^{-4}.
\label{eq:pi-gap-boundary}
\end{equation}
Time-grid convergence is consistent with second-order midpoint evolution,
and Richardson extrapolation gives the boundary quoted in
equation~\eqref{eq:pi-gap-boundary}; the full sequence is reported in
supplementary table S7. The zero gap stays near 0.24 throughout the local
opening. On the \(N_t=720\) grid the fold is at
\((A_{\rm fold},k_{\rm fold})=(0.481023563,2.21523454)\), with
\(|f|=7.10\times10^{-13}\), \(\partial_Af=0.2605\), and
\(\partial_k^2f=0.1019\). The nonzero transverse derivative and curvature
confirm a nondegenerate fold within the numerical derivative accuracy.

A representative point well inside the fully gapped
\((\nu_0,\nu_\pi)=(-1,0)\) phase is
\(A_\star=0.875\), where
\(\Delta_0=0.06069\), \(\Delta_\pi=0.05071\), and
\((\nu_0,\nu_\pi)=(-1,0)\). At larger amplitude, the zero gap closes and
reopens near the numerical estimate \(A_c^{(0)}\simeq1.00325\), across which
\(\nu_0\) changes from \(-1\) to 0. This estimate comes from the dedicated 161-point window
\(A\in[0.985,1.025]\) reported in the supplementary path calculation. On the same
parameter path, \(A_{\rm triv}=1.10\) is fully
gapped with \(\Delta_0=0.04608\), \(\Delta_\pi=0.05585\), and
\((\nu_0,\nu_\pi)=(0,0)\).

The static resonance, quasienergy gaps, invariants, and
representative node-merger profiles are summarised in
figure~\ref{fig:bulk-certification}.

\FloatBarrier
\section{\texorpdfstring{Zero- and \(\pi\)-quasienergy responses compared with the bulk gaps}{Zero- and pi-quasienergy responses compared with the bulk gaps}}
\label{sec:bridge}

\subsection{\texorpdfstring{Zero- and \(\pi\)-quasienergy sums}{Zero- and pi-quasienergy sums}}
\label{subsec:5-1}

The comparison uses \(\epsilon_0=0.24\), \(\omega=1.6\), \(\beta=200\), and
\(\Gamma_L=\Gamma_R=0.20\). The symmetric-bias zero-quasienergy equation
\(\pi S_{\rm sym}^{(0)}(A)=1\) has two crossing amplitudes
\begin{equation}
A_-\simeq0.46642,\qquad A_+\simeq0.48714.
\label{eq:bridge-roots}
\end{equation}
Here \(1/\pi\) is used only as a common reference level for the
symmetric-bias derivative; no two-terminal quantisation statement is
assumed.
At both amplitudes,
\(\overline{\mathcal G}_{\rm sym}^{(0)}(V_0;A)\) has a local maximum at
\(V_0=0\). The full base-bias scan and the unrounded crossing residuals are
reported in supplementary section S4; neither equality is attained on a
finite-bias shoulder.

To test whether the result depends on the single reference level \(1/\pi\), we
shift the target to \(\pi S_{\rm sym}^{(0)}=1+\delta c\). Direct evaluation
at the bulk opening gives
\begin{equation}
\delta c_\star
=\pi S_{\rm sym}^{(0)}(A_c^{(\pi)})-1
=5.0509051\times10^{-4}.
\label{eq:reference-endpoint}
\end{equation}
The response has one sampled maximum, increases on its lower branch, and
decreases from that maximum through \(A_c^{(\pi)}\) to \(A_+\). The sampled
response, directly recomputed shifted levels, and derivative checks reported
in supplementary section S4 support this ordering over the tested interval,
\begin{equation}
0\leq\delta c<\delta c_\star
\quad\Longrightarrow\quad
A_-(\delta c)<A_c^{(\pi)}<A_+(\delta c).
\end{equation}
The ordering and the derivative signs on both branches are unchanged under
the combined enlarged transport settings.

At the same amplitudes, the zone-edge residuals are
\(\pi S_{\rm sym}^{(\pi)}(A_-)-1=-0.1784\) and
\(\pi S_{\rm sym}^{(\pi)}(A_+)-1=-0.1508\). Thus both crossings in
equation~\eqref{eq:bridge-roots} occur in the zero-quasienergy sum
\(S_{\rm sym}^{(0)}\), and no \(\pi\)-quasienergy sum-rule claim is made.

The two zero-quasienergy sideband vectors over
\(|m|\leq m_{\max}\) are close:
\begin{equation}
D_{G,{\rm sym}}^{(0)}(A_-,A_+)=6.51\times10^{-3}.
\end{equation}
The individual discretisation controls are reported in supplementary section
S4.
Their channel sums at \(V_0=0\) are
\begin{align}
A_-:\quad&S_{\rm LAR}=0.1903184,\quad S_{\rm ECT}=0.1279915,\\
A_+:\quad&S_{\rm LAR}=0.1935792,\quad S_{\rm ECT}=0.1247306.
\end{align}
Changes in the CAR and reflection contributions are negligible on the
displayed scale.
The opposing LAR and ECT changes make the totals at \(A_-\) and \(A_+\)
identical, although the total varies weakly between the two crossings and
across the zone-edge boundary.

The two symmetric-bias crossings have much smaller slopes than the representative
low-frequency single-terminal pair. Their slopes, \(+0.11397\) and
\(-0.11838\), give \(\kappa_A=8.77\) and 8.45, compared with
\(\kappa_A=0.08\text{--}0.09\) for the single-terminal roots. For illustration,
a response uncertainty \(\delta(\pi S)=10^{-3}\) would propagate to
\(\delta A\simeq8.5\times10^{-3}\). This exceeds
\(A_+-A_c^{(\pi)}\simeq6.12\times10^{-3}\). A measurement of this scalar
alone may therefore fail to resolve whether the inferred amplitude lies on
the gapped side of the zone-edge opening.

The crossings also depend on terminal geometry and on the reference-level
convention paired with the measured derivative. No crossing appears in the
tested amplitude window for \((\Gamma_L,\Gamma_R)=(0.20,0)\) or
\((0.10,0.10)\), both with total linewidth 0.20. The single-terminal control
\((0.40,0)\) likewise has no standard sum-rule crossing over
\(A\in[0.30,0.70]\), whereas the symmetric device \((0.20,0.20)\) has the
same total linewidth 0.40 and retains the crossing pair. Expressing the same
symmetric-bias path in terms of \(V_{LR}=2V\) rescales both the derivative and
its corresponding reference by \(1/2\), leaving the crossing amplitudes
unchanged. These statements are restricted to the tested amplitude windows.

\subsection{\texorpdfstring{Opening of the \(\pi\) gap along the \(r=1\) periodic extension}{Opening of the pi gap along the r=1 periodic extension}}
\label{subsec:5-2}

A 181-point bulk scan and a 34-point zone-edge-response scan over
\(A\in[0.455,0.500]\) align the response and bulk-gap calculations on a
common amplitude axis. The scan keeps \(\Delta_\pi\) at the numerical floor up to
\(A_c^{(\pi)}\), with
\begin{equation}
A_-<A_c^{(\pi)}<A_+.
\label{eq:bridge-ordering}
\end{equation}
For the \(r=1\) periodic extension, in which the intra- and
intercell ECT and CAR bonds are equal, the lower crossing lies inside a
continuous \(\pi\)-gapless interval. At
\(A=A_c^{(\pi)}+10^{-3}\), the gaps are
\(\Delta_0=0.23713\) and \(\Delta_\pi=2.793\times10^{-4}\), and the
half-period block calculation already gives
\((\nu_0,\nu_\pi)=(-1,0)\).

The analytic determinant relations in
equations~\eqref{eq:master-determinant-relations} and
\eqref{eq:real-even-detd} supply the symmetry mechanism behind this extended
closing. At \(A=0.47\), the direct numerical check gives
\begin{equation}
\max_k|\operatorname{Im}\det d(k)|=8.99\times10^{-16},\qquad
\max_k|\det d(k)-\det d(-k)|=1.23\times10^{-15}.
\label{eq:real-detd-audit}
\end{equation}
Random unequal-amplitude tests verify the exchange--conjugation relation to
\(2.4\times10^{-15}\), showing that the real-even constraint on the
equal-amplitude line follows from a covariance of the Hamiltonian rather
than from the sampled path alone. At every point on this line with an open
\(\pi\) gap, \(\det d(k)\) is nonzero and has constant sign, forcing
\(\nu_\pi=0\).
Evaluations at five representative \(\pi\)-gapped amplitudes---\(A=0.482022\),
\(A_+\), 0.875, 1.10, and 1.50---give \(\nu_\pi=0\) on both tested
half-period grids. The invariant \(\nu_0\) changes at the separate zero-gap
transition.

The momentum-resolved calculation tracks the nodal curve
directly. At \(A_-\), the two positive-\(k\) zeros occur at \(k=1.89803\) and
2.44639. They approach and merge at \(k_c=2.21523\) at the finite-grid boundary
\(A_{\rm fold}(N_t=720)=0.481023563\). There,
\(\partial_kf=-2.19\times10^{-5}\) and
\(\partial_k^2f=0.1019\), consistent with tangential annihilation.
Direct
evaluation of the symmetry-related
negative-\(k\) partners agrees to \(4.5\times10^{-16}\). At \(A_+\), the
minimum is at \(k=2.23009\) and the gap is
\(1.700\times10^{-3}\). We distinguish the finite-grid value used in the
momentum profile from the Richardson estimate in
equation~\eqref{eq:pi-gap-boundary}. The crossing and one-sided control
values, including the full-precision amplitudes and invariants reported only
where the corresponding gap is open, are
reported in supplementary table S8.

The independent node-tracking calculation finds two positive-\(k\) zeros through
\(A=0.48100\), at \(k=2.20440\) and 2.22635, and none at \(A=0.48103\),
consistent with \(A_c^{(\pi)}=0.481022\) and with the merger in
figure~\ref{fig:bulk-certification}(d). A phase detuning
\(\delta\phi=0.005\) preserves particle--hole conjugation but removes the
time-glide constraint, giving
\(\max_k|\operatorname{Im}\det d|=6.45\times10^{-4}\) and a momentum-evenness
error \(1.29\times10^{-3}\), while the particle--hole residual remains
\(1.74\times10^{-15}\). For the detuned protocol studied here, the extended
interval is replaced by isolated class-D closings. No BDI winding is assigned
to the detuned protocol; direct gaps are shown in supplementary section S4.

The direct eigenphase gap and the independently minimised residual
\(\sigma_{\min}[U(k)+\mathbb I]/T_{\rm d}\) give the same gap
classification over \(N_t=180\)--2880 and \(N_k=81\)--321. Both quantities
remain at \(O(10^{-10})\) or below at \(A_-\), whereas at \(A_+\) they converge
to \(1.7000\times10^{-3}\). The complete convergence sequence and numerical
residuals are reported in supplementary section S4; the high-resolution
key-point values are summarised in supplementary table S8.

Figure~\ref{fig:sector-bridge} shows that the same zero-quasienergy sum occurs
at \(A_-\) and \(A_+\), which lie on opposite sides of the \(\pi\)-gap opening
of the \(r=1\) periodic extension.

\begin{figure}[tb]
\centering
  \includegraphics[width=\linewidth]{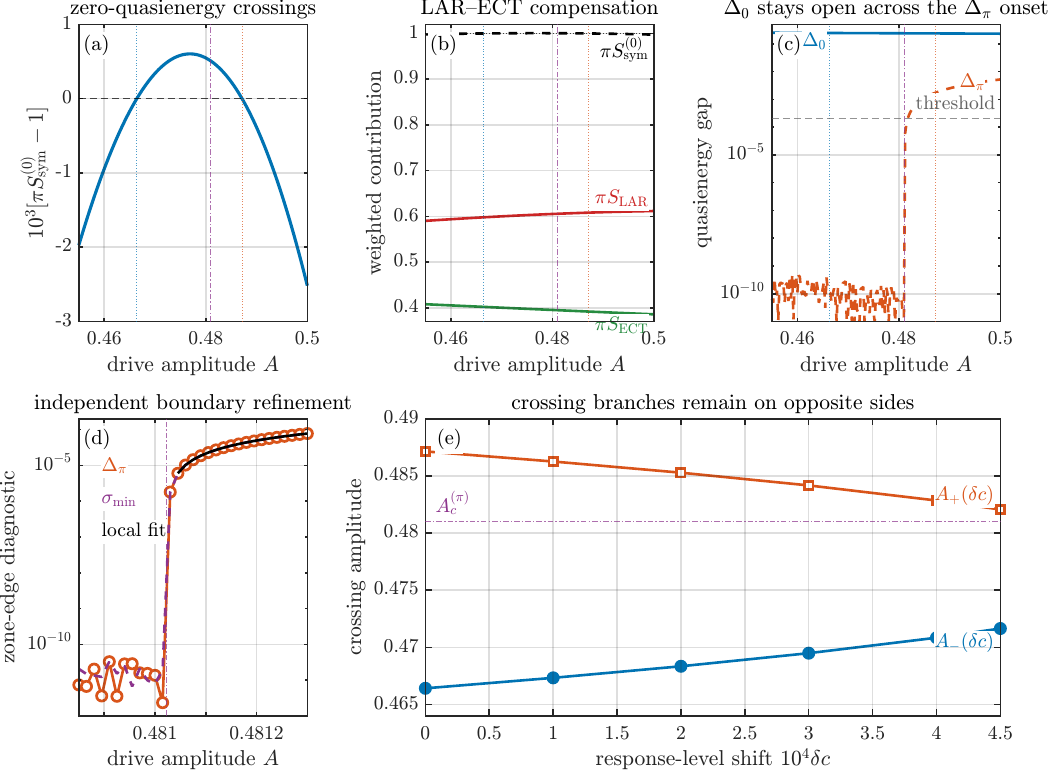}
  \caption{Response crossings and the $\pi$-gap opening for the $r=1$
  periodic extension. In panels (a)--(c), the blue dotted, purple
  dash-dotted, and orange dotted vertical lines mark $A_-$,
  $A_c^{(\pi)}$, and $A_+$, respectively. (a) The zero-quasienergy sum crosses the baseline
  level at \(A_-\) and \(A_+\); the ordinate shows
  \(10^3[\pi S_{\rm sym}^{(0)}-1]\). (b) LAR increases while ECT decreases between
  the crossings, so that the scalar totals coincide at the two crossings;
  the total varies weakly in between, and changes in the CAR and reflection
  contributions are negligible on this scale. (c) The zero gap stays open
  while the \(\pi\) gap changes from numerical
  zero to a finite value between the crossings. (d) Local boundary
  refinement compares \(\Delta_\pi\) with the independent residual
  \(\sigma_{\min}[U(k)+\mathbb I]/T_{\rm d}\). (e) The two local crossing
  branches of \(\pi S_{\rm sym}^{(0)}=1+\delta c\) straddle
  \(A_c^{(\pi)}\) throughout
  \(0\leq\delta c<\delta c_\star\).}
\label{fig:sector-bridge}
\end{figure}

\FloatBarrier

\section{Finite-chain spectra and disorder response}
\label{sec:bulk-edge}

\subsection{Finite-chain spectra at the two response crossings}
\label{subsec:6-0}

Finite chains were evaluated at both response crossings for
\(N=12,16,24,32,48,64\). At \(A_-\), the zero-pair splitting falls from
\(1.97\times10^{-5}\) at \(N=12\) to \(5.21\times10^{-12}\) at \(N=32\);
at \(A_+\), it falls from \(2.91\times10^{-5}\) to
\(1.21\times10^{-11}\). By \(N=48\) and 64 both sequences lie below the
conservative \(2\times10^{-12}\) numerical floor and are reported only as
upper bounds. At \(N=64\), the lower-crossing isolation, outermost-site
weight, and projected-position separation are 0.244, 0.869, and 0.996. The
corresponding upper-crossing values are 0.236, 0.863, and 0.995. The finite
chains at both amplitudes therefore host well-isolated, strongly
edge-localised zero-quasienergy boundary modes.
This is consistent with the zero-quasienergy result: the half-period invariant gives
\(\nu_0=-1\) at both \(A_-\) and \(A_+\), so its class-D parity is odd on
both sides and the modes continue the static topological reference. Because
\(\Delta_\pi\) is closed at \(A_-\), the complete two-gap label is undefined
there. The distinction
appears near the Floquet-zone edge. At \(A_-\), levels near \(\omega/2\) have
irregular \(10^{-4}\)--\(10^{-3}\) spacings consistent with the
finite-size discretisation of the gapless bulk \(\pi\) continuum and are not
identified as isolated \(\pi\) edge modes.
At \(A_+\), the periodic \(\pi\) gap is open, but \(\nu_\pi=0\), so no
protected \(\pi\)-Majorana is claimed. At \(N=64\), the closest zone-edge
level lies \(1.37\times10^{-3}\) from \(\omega/2\). Extending this pair to
\(N=256\) shows a finite-quasienergy, boundary-localised state whose distance
approaches \(1.45\times10^{-3}\), inside the periodic
\(\Delta_\pi=1.70\times10^{-3}\), while the outermost-site weight and inverse participation ratio
saturate near 0.055 and 0.022. These properties identify an unprotected
finite-quasienergy boundary pair without bulk quantisation or
\(\pi\)-Majorana character.

\begin{figure}[tb]
  \centering
  \includegraphics[width=\linewidth]{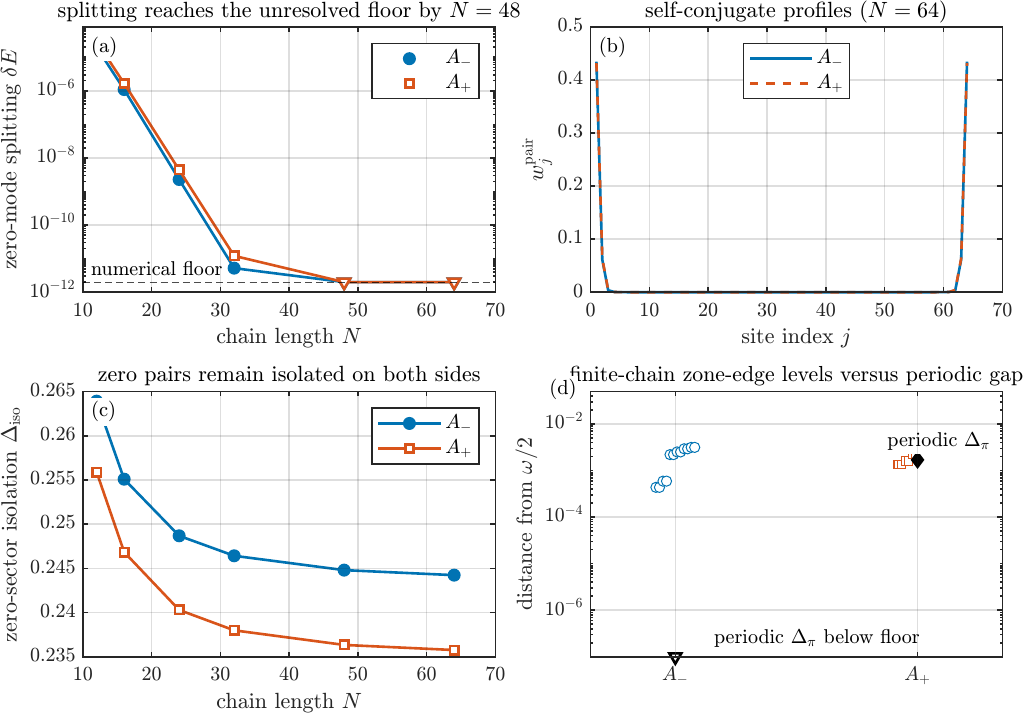}
  \caption{Finite-chain results at the two common-reference crossings.
(a) Zero-quasienergy pair splitting versus chain length. Points above the
numerical floor are shown directly; downward open triangles at \(N=48,64\) indicate values
below the conservative \(2\times10^{-12}\) numerical floor. (b) Replica-summed
pair profiles \(w_j^{\rm pair}\) at \(N=64\); both crossings show strongly
separated edge-localised profiles. (c) Isolation of the zero pair from the next
finite-chain level. The complementary outer-site weights and projected
separations are listed in the text and supplementary table S12. (d) Distances
from \(\omega/2\) of the 12 closest \(N=64\) finite-chain quasienergies at
\(A_-\) (open blue circles) and \(A_+\) (open orange squares); the horizontal
offsets are visual only. Black markers denote the periodic-bulk \(\pi\) gap:
the open downward triangle indicates a value below the plotting floor at
\(A_-\), whereas the filled diamond gives the finite gap at \(A_+\). The
\(A_-\) levels discretise a gapless bulk continuum. At \(A_+\), the closest
finite-chain pair lies inside the reopened but topologically trivial \(\pi\)
gap (\(\nu_\pi=0\)) and is therefore not identified as a protected
\(\pi\)-Majorana pair.}
\label{fig:root-chain}
\end{figure}
\FloatBarrier

The Sambe margins 8, 12, and 16 change the raw zero splitting by at most
\(1.35\times10^{-12}\), which motivates the stated floor; complete margin
spreads and backward errors are reported in the supplementary material.
Figure~\ref{fig:root-chain}
summarises these calculations and completes the pointwise
transport--bulk--finite-chain comparison at \(A_\pm\). Extended-length and
localisation checks are reported in supplementary section S11.

\FloatBarrier

\subsection{Topological, trivial, and disorder controls}
\label{subsec:6-1}

Additional finite-chain controls use the same parameter path. At the
fully gapped topological reference point \(A_\star=0.875\), the six-length zero-pair splitting
follows \(\delta E(N)=C e^{-N/\xi_{\rm eff}}\) with
\(\xi_{\rm eff}=5.01\) and \(R^2_{\log}=0.999997\). At \(N=64\), the pair
has outermost-site weight 0.513, projected-position separation 0.955, and
isolation \(\Delta_{\rm iso}=0.06282\). The \(A_{\rm triv}=1.10\) control
instead retains a finite closest-level separation \(\delta E=0.09524\),
with outermost-site weight 0.0058 and separation 0.101 at \(N=64\).

For independent real Gaussian onsite disorder that preserves the BDI
constraints, 100 realisations are evaluated at each nonzero \(W_{\rm dis}\).
At \(N=32\) and
\(W_{\rm dis}=0.15\), the median splitting, isolation, outermost-site
weight, and projected-position separation are \(4.05\times10^{-4}\),
0.0351, 0.403, and 0.824, respectively; no sampled realisation has
\(\Delta_{\rm iso}<10^{-4}\). The complete length fits, closest-mode
control, disorder distributions, and Sambe-boundary weights are reported in
supplementary sections S4--S6, with the margin-resolved weights in table S12.
This fixed-seed ensemble tests the interior gapped point; the response
crossings themselves are evaluated in the clean system.

\FloatBarrier
\section{Discussion}
\label{sec:discussion}

On the equal-amplitude line, antiphase time-glide and particle--hole
symmetries make the half-period determinant real and even, giving a
codimension-one \(\pi\)-gap-closing condition. A node entering at \(k=0\) and
a nondegenerate fold bound the two-node interval in \(0\leq k\leq\pi\), while
every \(\pi\)-gapped point has \(\nu_\pi=0\). Phase detuning removes this constraint and generically
leaves isolated class-D closings. Separately, particle--hole symmetry fixes
the ideal single-terminal Majorana sum; finite size, linewidth, and
temperature produce protocol-dependent roots.

In the ideal limit, \(\partial_A S^{(0)}=0\) throughout the endpoint-mode
interval; finite splitting and imperfect localisation restore amplitude
dependence. Root positions therefore depend on linewidth and protocol and
cannot calibrate amplitude device-independently. Amplitude sweeps or multiple
response channels provide the missing information.

Symmetric bias reveals a second ambiguity. The two local branches of
\(Y(A)=\pi S_{\rm sym}^{(0)}(A)\) straddle the bulk opening over
\(1\leq Y<1+\delta c_\star\), where
\(\delta c_\star=5.05\times10^{-4}\). LAR--ECT compensation gives the same
sum at both crossings, although their sideband vectors differ. Lead-free
finite chains with the same local parameters carry
well-localised zero-quasienergy boundary modes at both crossings. For the
\(r=1\) periodic extension, however, the lower crossing is \(\pi\)-gapless and
the upper crossing is fully gapped with \((\nu_0,\nu_\pi)=(-1,0)\). The
zero-quasienergy sum therefore does not identify the \(\pi\)-gap status. The
upper-crossing chain also contains an in-gap boundary pair away from
\(\omega/2\); its nonzero asymptotic quasienergy and \(\nu_\pi=0\) identify it
as unprotected.

This comparison depends on the periodic extension. The opening lies between
the fixed crossings at \(r=0.95\) and 1.00, but not at \(r=0.90\) or 1.05;
the \(r=0.8\) and 1.2 controls also do not straddle them. Changing \(r\) leaves
the open-double-dot response unchanged. At the upper crossing,
\(\Delta_\pi=1.70\times10^{-3}\) is smaller than the thermal scale
\(T=5\times10^{-3}\) and per-lead broadening \(\Gamma_N=0.20\).

Two further limitations apply. The BDI integers require real couplings and
centred chiral symmetry, and the gap-opening position depends on the periodic
extension. The quadratic model absorbs charging and spin physics into
effective ECT, CAR, and onsite parameters. The finite-parent-gap calculation
tests large-gap recovery of the Hermitian anomalous kernel; a full
nonequilibrium treatment also requires diagonal retarded renormalisation and
a consistent lesser self-energy.
\section{Conclusion}
\label{sec:conclusion}

On the equal-amplitude line, antiphase time-glide and particle--hole
symmetries make the half-period zone-edge determinant real and momentum-even.
For the \(r=1\) extension, node entry at \(k=0\) and a nondegenerate fold bound
the two-node interval in \(0\leq k\leq\pi\); whenever the \(\pi\) gap is open,
\(\nu_\pi=0\). Phase
detuning removes the real-even constraint and generically leaves isolated
closings.

In the isolated-resonance limit, particle--hole symmetry pins the
single-terminal Majorana sum across an amplitude interval supporting an
endpoint mode, so one scalar
value cannot recover the drive amplitude. Finite-device crossings are
linewidth- and protocol-dependent, whereas the weak-contact maximum of a
calibrated sweep approaches the closed-system splitting minimum.

The zero-quasienergy sum also does not determine whether the zone-edge gap is
open. For the \(r=1\) periodic extension, the symmetric-bias crossings satisfy
\[
A_-\simeq0.46642<A_c^{(\pi)}\simeq0.481022<A_+\simeq0.48714.
\]
Lead-free finite chains with the same local parameters support
zero-quasienergy edge modes at both amplitudes, yet the extension is
\(\pi\)-gapless at the lower crossing and fully gapped with
\((\nu_0,\nu_\pi)=(-1,0)\) at the upper one. This comparison is specific to
the stated clean extension, whose upper-crossing \(\pi\) gap is smaller than
the transport temperature and linewidth.

Interpreting a measured conductance sum requires the quasienergy sequence,
device length, temperature, contact geometry, linewidth, and bias convention
to be specified. In the non-injective regimes identified here, amplitude
inference needs a calibrated sweep, branch information, or an additional
response channel. Determining the zone-edge-gap status of the specified
extension requires independent \(\pi\)-sector information. Accordingly,
reliable inference uses a calibrated amplitude sweep or an independent
Floquet zone-edge probe.
\section*{Acknowledgments}
This research received no specific grant from any funding agency in the
public, commercial, or not-for-profit sectors. The authors declare no
competing interests. During the preparation of this work the authors used
Kimi K3 (Moonshot AI) and GPT-5.6-sol for language polishing and
code-assisted generation. The authors reviewed and edited all AI-assisted
outputs and results, and take full responsibility for the content of this
publication.

\section*{Data availability}
The numerical data and MATLAB scripts underlying the six central
numerical claims of this work---the ideal zero-temperature plateau, the
finite-device multiple roots, the two-terminal response bridge, the
time-glide nodal mechanism, the gap-qualified topological labels, and the
crossing-point bulk-edge correspondence---are organised in a self-contained
reproduction package~\cite{ZhouWangYu2026reproduction} with explicit
numerical acceptance tests, publicly archived at
\url{https://doi.org/10.5281/zenodo.22284061}. The remaining
production-level data underlying the figures and the disorder, convergence,
and finite-parent-gap checks are available from the authors upon reasonable
request.

\appendix
\section{Floquet current and analytic conductance kernels}
\label{app:a}

This appendix specifies the transport convention. Let \(p_a\) and \(h_a\)
denote the particle and hole Nambu sectors of the dot contacted by lead \(a\).
In Sambe space, the linewidth matrices are

\begin{equation}
\Gamma_a^e=
\Gamma_a P_{p_a}\otimes\mathbb I_F,
\qquad
\Gamma_a^h=
\Gamma_a P_{h_a}\otimes\mathbb I_F,
\end{equation}

where \(P_{p_a}\) and \(P_{h_a}\) project onto the corresponding physical
Nambu sector and \(\mathbb I_F\) is the replica-space identity. For
\(x_n=\varepsilon+n\omega\), define

\begin{equation}
f_a(x_n)=
\frac{1}{e^{\beta_a(x_n-\mu_a)}+1},
\end{equation}

and the hole distribution used in the calculation,

\begin{equation}
\bar f_a(x_n)=
1-\frac{1}{e^{\beta_a(-x_n-\mu_a)}+1}.
\end{equation}

The superscripts \(u\) and \(v\) distinguish matrix orientations: the external
thermal Floquet index \(n\) occupies the first and second matrix position,
respectively, while \(m\) is summed. The corresponding Andreev weights are

\begin{equation}
\mathcal A^{u}_{ab,n}
=
\Gamma_a\Gamma_b
\sum_m
\left|G^r_{p_a n,h_b m}\right|^2,
\end{equation}

\begin{equation}
\mathcal A^{v}_{ab,n}
=
\Gamma_a\Gamma_b
\sum_m
\left|G^r_{p_a m,h_b n}\right|^2.
\end{equation}

For \(a\ne b\), the ECT weights are

\begin{equation}
\mathcal E^{u}_{ab,n}
=
\Gamma_a\Gamma_b
\sum_m
\left|G^r_{p_a n,p_b m}\right|^2,
\end{equation}

\begin{equation}
\mathcal E^{v}_{ab,n}
=
\Gamma_a\Gamma_b
\sum_m
\left|G^r_{p_a m,p_b n}\right|^2.
\end{equation}

Finally, the two orientations of the same-contact particle block give

\begin{equation}
\mathcal R^{u}_{a,n}
=
\Gamma_a^2
\sum_m
\left|G^r_{p_a n,p_a m}\right|^2,
\qquad
\mathcal R^{v}_{a,n}
=
\Gamma_a^2
\sum_m
\left|G^r_{p_a m,p_a n}\right|^2.
\end{equation}

The quasienergy-resolved channel currents are

\begin{equation}
I^{\rm LAR}_a(\varepsilon)
=
\sum_n
\left[
f_a(x_n)\mathcal A^{u}_{aa,n}
-\bar f_a(x_n)\mathcal A^{v}_{aa,n}
\right],
\end{equation}

\begin{equation}
I^{\rm CAR}_{ab}(\varepsilon)
=
\sum_n
\left[
f_a(x_n)\mathcal A^{u}_{ab,n}
-\bar f_b(x_n)\mathcal A^{v}_{ab,n}
\right],
\qquad a\ne b,
\end{equation}

\begin{equation}
I^{\rm ECT}_{ab}(\varepsilon)
=
\sum_n
\left[
f_a(x_n)\mathcal E^{u}_{ab,n}
-f_b(x_n)\mathcal E^{v}_{ab,n}
\right],
\qquad a\ne b,
\end{equation}

and

\begin{equation}
I^{\rm REF}_a(\varepsilon)
=
\sum_n f_a(x_n)
\left[
\mathcal R^{u}_{a,n}
-\mathcal R^{v}_{a,n}
\right].
\end{equation}

The reflection term vanishes in the static control. At the representative
symmetric antiphase double-dot point,
\(\max_a|I_a^{\rm REF}|/\max_a|I_a|=6.17\times10^{-16}\). Across a
216-point equal-coupling antiphase check, its maximum absolute
current-density magnitude is \(2.49\times10^{-16}\). Supplementary
section~S7 reports the complete validation. No such cancellation is assumed for a generic
driven geometry, where its full-zone integral can remain finite and the
separation into reflection and transmission channels is convention
dependent. We retain this term explicitly in every calculation. Only the
total Meir--Wingreen current is decomposition-independent. The total dc current is

\begin{equation}
I_a=
\frac{1}{2\pi}
\int_{-\omega/2}^{\omega/2}
d\varepsilon\,
\left[
I_a^{\rm LAR}(\varepsilon)
+\sum_{b\ne a}
\left(
I_{ab}^{\rm CAR}(\varepsilon)
+I_{ab}^{\rm ECT}(\varepsilon)
\right)
+I_a^{\rm REF}(\varepsilon)
\right].
\end{equation}

For analytic differentiation, define

\begin{equation}
K_{\beta_a}(y)
=
\frac{\beta_a}{4\cosh^2(\beta_a y/2)}.
\end{equation}

The distribution derivatives are

\begin{equation}
\frac{\partial f_a(x_n)}{\partial\mu_a}
=K_{\beta_a}(x_n-\mu_a),
\qquad
\frac{\partial\bar f_a(x_n)}{\partial\mu_a}
=-K_{\beta_a}(x_n+\mu_a).
\end{equation}

Consequently, the conductance-matrix element
\(\mathcal G_{ak}=\partial I_a/\partial\mu_k\) is

\begin{equation}
\begin{aligned}
\mathcal G_{ak}
=\frac{1}{2\pi}
\int_{-\omega/2}^{\omega/2}d\varepsilon
\sum_n
\Bigg\{&
\delta_{ak}K_{\beta_k}(x_n-\mu_k)
\left[
\sum_b\mathcal A^u_{ab,n}
+\sum_{b\ne a}\mathcal E^u_{ab,n}
+\mathcal R^u_{a,n}
-\mathcal R^v_{a,n}
\right]
\\
&+
K_{\beta_k}(x_n+\mu_k)\mathcal A^v_{ak,n}
\\
&-
(1-\delta_{ak})
K_{\beta_k}(x_n-\mu_k)\mathcal E^v_{ak,n}
\Bigg\}.
\end{aligned}
\label{eq:analytic-conductance}
\end{equation}

Here \(n\) labels the thermal occupation energy
\(x_n=\varepsilon+n\omega\), while \(m\) in the weight definitions is the
summed internal/output Sambe index. The sideband label in
\(\mathcal G_g(m\omega)\) instead labels the externally sampled probe
chemical potential. The symmetric-bias path derivative follows from

\begin{equation}
\mathcal G_{\rm sym}
=
\mathcal G_{LL}-\mathcal G_{LR}.
\end{equation}

\bibliographystyle{iopart-num}
\bibliography{references}

@article{Kitaev2001, title={Unpaired {Majorana} fermions in quantum wires}, volume={44}, url={https://doi.org/10.1070/1063-7869/44/10S/S29}, DOI={10.1070/1063-7869/44/10s/s29}, number={10S}, journal={Physics-Uspekhi}, author={Kitaev, A. Yu.}, year={2001}, month=Oct, pages={131--136} }

@article{LeijnseFlensberg2012, title={Parity qubits and poor man's {Majorana} bound states in double quantum dots}, volume={86}, url={https://doi.org/10.1103/PhysRevB.86.134528}, DOI={10.1103/physrevb.86.134528}, number={13}, journal={Physical Review B}, author={Leijnse, Martin and Flensberg, Karsten}, pages={134528}, year={2012}, month=Oct }

@article{SauDasSarma2012, title={Realizing a robust practical {Majorana} chain in a quantum-dot-superconductor linear array}, volume={3}, url={https://doi.org/10.1038/ncomms1966}, DOI={10.1038/ncomms1966}, number={1}, journal={Nature Communications}, author={Sau, Jay D. and {Das Sarma}, S.}, pages={964}, year={2012}, month=jul }

@article{LiEtAl2014, title={Tunable {Floquet} {Majorana} fermions in driven coupled quantum dots}, volume={90}, url={https://doi.org/10.1103/PhysRevB.90.121401}, DOI={10.1103/physrevb.90.121401}, number={12}, journal={Physical Review B}, author={Li, Yantao and Kundu, Arijit and Zhong, Fan and Seradjeh, Babak}, pages={121401}, year={2014}, month=sep }

@article{OuyangEtAl2025,
  title = {Photomagnetic-Chiral Anisotropy Mediated by Chirality-Driven Asymmetric Spin Splitting},
  author = {Ouyang, Tianwei and Su, Hang and Zhang, Wanning and Duan, Yingying and Fang, Yuxi and Che, Shunai and Liu, Yizhou},
  journal = {Physical Review Letters},
  volume = {135},
  number = {16},
  pages = {166903},
  year = {2025},
  month = oct,
  doi = {10.1103/llys-8b4p},
  url = {https://doi.org/10.1103/llys-8b4p}
}

@article{DvirEtAl2023, title={Realization of a minimal {Kitaev} chain in coupled quantum dots}, volume={614}, url={https://doi.org/10.1038/s41586-022-05585-1}, DOI={10.1038/s41586-022-05585-1}, number={7948}, journal={Nature}, author={Dvir, Tom and Wang, Guanzhong and van Loo, Nick and Liu, Chun-Xiao and Mazur, Grzegorz P. and Bordin, Alberto and ten Haaf, Sebastiaan L. D. and Wang, Ji-Yin and van Driel, David and Zatelli, Francesco and Li, Xiang and Malinowski, Filip K. and Gazibegovic, Sasa and Badawy, Ghada and Bakkers, Erik P. A. M. and Wimmer, Michael and Kouwenhoven, Leo P.}, year={2023}, month=Feb, pages={445--450} }

@article{BordinEtAl2023, title={Tunable Crossed {Andreev} Reflection and Elastic Cotunneling in Hybrid Nanowires}, volume={13}, url={https://doi.org/10.1103/PhysRevX.13.031031}, DOI={10.1103/physrevx.13.031031}, number={3}, journal={Physical Review X}, author={Bordin, Alberto and Wang, Guanzhong and Liu, Chun-Xiao and ten Haaf, Sebastiaan L. D. and van Loo, Nick and Mazur, Grzegorz P. and Xu, Di and van Driel, David and Zatelli, Francesco and Gazibegovic, Sasa and Badawy, Ghada and Bakkers, Erik P. A. M. and Wimmer, Michael and Kouwenhoven, Leo P. and Dvir, Tom}, pages={031031}, year={2023}, month=sep }

@article{SeoaneSoutoEtAl2023, title={Probing {Majorana} localization in minimal {Kitaev} chains through a quantum dot}, volume={5}, url={https://doi.org/10.1103/PhysRevResearch.5.043182}, DOI={10.1103/physrevresearch.5.043182}, number={4}, journal={Physical Review Research}, author={{Seoane Souto}, Rub{\'e}n and Tsintzis, Athanasios and Leijnse, Martin and Danon, Jeroen}, pages={043182}, year={2023}, month=Nov }

@article{BordinEtAl2024, title={Crossed {Andreev} Reflection and Elastic Cotunneling in Three Quantum Dots Coupled by Superconductors}, volume={132}, url={https://doi.org/10.1103/PhysRevLett.132.056602}, DOI={10.1103/physrevlett.132.056602}, number={5}, journal={Physical Review Letters}, author={Bordin, Alberto and Li, Xiang and van Driel, David and Wolff, Jan Cornelis and Wang, Qingzhen and ten Haaf, Sebastiaan L. D. and Wang, Guanzhong and van Loo, Nick and Kouwenhoven, Leo P. and Dvir, Tom}, pages={056602}, year={2024}, month=Feb }

@article{LiuEtAl2024, title={Enhancing the excitation gap of a quantum-dot-based {Kitaev} chain}, volume={7}, url={https://doi.org/10.1038/s42005-024-01715-5}, DOI={10.1038/s42005-024-01715-5}, number={1}, journal={Communications Physics}, author={Liu, Chun-Xiao and Bozkurt, A. Mert and Zatelli, Francesco and ten Haaf, Sebastiaan L. D. and Dvir, Tom and Wimmer, Michael}, pages={235}, year={2024}, month=jul }

@article{SvenssonLeijnse2024, title={Quantum dot based {Kitaev} chains: {Majorana} quality measures and scaling with increasing chain length}, volume={110}, url={https://doi.org/10.1103/PhysRevB.110.155436}, DOI={10.1103/physrevb.110.155436}, number={15}, journal={Physical Review B}, author={Svensson, Viktor and Leijnse, Martin}, pages={155436}, year={2024}, month=Oct }

@article{LuethiEtAl2024, title={From perfect to imperfect poor man's {Majorana}s in minimal {Kitaev} chains}, volume={110}, url={https://doi.org/10.1103/PhysRevB.110.245412}, DOI={10.1103/physrevb.110.245412}, number={24}, journal={Physical Review B}, author={Luethi, Melina and Legg, Henry F. and Loss, Daniel and Klinovaja, Jelena}, pages={245412}, year={2024}, month=Dec }

@article{BordinEtAl2025, title={Enhanced {Majorana} stability in a three-site {Kitaev} chain}, volume={20}, url={https://doi.org/10.1038/s41565-025-01894-4}, DOI={10.1038/s41565-025-01894-4}, number={6}, journal={Nature Nanotechnology}, author={Bordin, Alberto and Liu, Chun-Xiao and Dvir, Tom and Zatelli, Francesco and ten Haaf, Sebastiaan L. D. and van Driel, David and Wang, Guanzhong and van Loo, Nick and Zhang, Yining and Wolff, Jan Cornelis and Van Caekenberghe, Thomas and Badawy, Ghada and Gazibegovic, Sasa and Bakkers, Erik P. A. M. and Wimmer, Michael and Kouwenhoven, Leo P. and Mazur, Grzegorz P.}, year={2025}, month=Mar, pages={726--731} }

@article{KitagawaEtAl2010, title={Topological characterization of periodically driven quantum systems}, volume={82}, url={https://doi.org/10.1103/PhysRevB.82.235114}, DOI={10.1103/physrevb.82.235114}, number={23}, journal={Physical Review B}, author={Kitagawa, Takuya and Berg, Erez and Rudner, Mark and Demler, Eugene}, pages={235114}, year={2010}, month=Dec }

@article{JiangEtAl2011, title={{Majorana} Fermions in Equilibrium and in Driven Cold-Atom Quantum Wires}, volume={106}, url={https://doi.org/10.1103/PhysRevLett.106.220402}, DOI={10.1103/physrevlett.106.220402}, number={22}, journal={Physical Review Letters}, author={Jiang, Liang and Kitagawa, Takuya and Alicea, Jason and Akhmerov, A. R. and Pekker, David and Refael, Gil and Cirac, J. Ignacio and Demler, Eugene and Lukin, Mikhail D. and Zoller, Peter}, pages={220402}, year={2011}, month=jun }

@article{LiuEtAl2013, title={{Floquet} {Majorana} Fermions for Topological Qubits in Superconducting Devices and Cold-Atom Systems}, volume={111}, url={https://doi.org/10.1103/PhysRevLett.111.047002}, DOI={10.1103/physrevlett.111.047002}, number={4}, journal={Physical Review Letters}, author={Liu, Dong E. and Levchenko, Alex and Baranger, Harold U.}, pages={047002}, year={2013}, month=jul }

@article{KunduSeradjeh2013, title={Transport Signatures of {Floquet} {Majorana} Fermions in Driven Topological Superconductors}, volume={111}, url={https://doi.org/10.1103/PhysRevLett.111.136402}, DOI={10.1103/physrevlett.111.136402}, number={13}, journal={Physical Review Letters}, author={Kundu, Arijit and Seradjeh, Babak}, pages={136402}, year={2013}, month=sep }

@article{ReynosoFrustaglia2013, title={Unpaired {Floquet} {Majorana} fermions without magnetic fields}, volume={87}, url={https://doi.org/10.1103/PhysRevB.87.115420}, DOI={10.1103/physrevb.87.115420}, number={11}, journal={Physical Review B}, author={Reynoso, Andres A. and Frustaglia, Diego}, pages={115420}, year={2013}, month=Mar }

@article{ThakurathiEtAl2013, title={{Floquet} generation of {Majorana} end modes and topological invariants}, volume={88}, url={https://doi.org/10.1103/PhysRevB.88.155133}, DOI={10.1103/physrevb.88.155133}, number={15}, journal={Physical Review B}, author={Thakurathi, Manisha and Patel, Aavishkar A. and Sen, Diptiman and Dutta, Amit}, pages={155133}, year={2013}, month=Oct }

@article{RudnerEtAl2013, title={Anomalous Edge States and the Bulk-Edge Correspondence for Periodically Driven Two-Dimensional Systems}, volume={3}, url={https://doi.org/10.1103/PhysRevX.3.031005}, DOI={10.1103/physrevx.3.031005}, number={3}, journal={Physical Review X}, author={Rudner, Mark S. and Lindner, Netanel H. and Berg, Erez and Levin, Michael}, pages={031005}, year={2013}, month=jul }

@article{AsbothEtAl2014, title={Chiral symmetry and bulk-boundary correspondence in periodically driven one-dimensional systems}, volume={90}, url={https://doi.org/10.1103/PhysRevB.90.125143}, DOI={10.1103/physrevb.90.125143}, number={12}, journal={Physical Review B}, author={Asb{\'o}th, J. K. and Tarasinski, B. and Delplace, P.}, pages={125143}, year={2014}, month=sep }

@article{CardosoEtAl2025, title={Gapless Floquet topology}, volume={111}, url={https://doi.org/10.1103/PhysRevB.111.125162}, DOI={10.1103/PhysRevB.111.125162}, number={12}, journal={Physical Review B}, author={Cardoso, Gabriel and Yeh, Hsiu-Chung and Korneev, Leonid and Abanov, Alexander G. and Mitra, Aditi}, pages={125162}, year={2025}, month=mar }

@article{NathanRudner2015, title={Topological singularities and the general classification of {Floquet}--{Bloch} systems}, volume={17}, url={https://doi.org/10.1088/1367-2630/17/12/125014}, DOI={10.1088/1367-2630/17/12/125014}, number={12}, journal={New Journal of Physics}, author={Nathan, Frederik and Rudner, Mark S.}, year={2015}, month=Dec, pages={125014} }

@article{RoyHarper2017, title={Periodic table for {Floquet} topological insulators}, volume={96}, url={https://doi.org/10.1103/PhysRevB.96.155118}, DOI={10.1103/physrevb.96.155118}, number={15}, journal={Physical Review B}, author={Roy, Rahul and Harper, Fenner}, pages={155118}, year={2017}, month=Oct }

@article{MorimotoEtAl2017,
  title = {{Floquet} topological phases protected by time glide symmetry},
  author = {Morimoto, Takahiro and Po, Hoi Chun and Vishwanath, Ashvin},
  journal = {Physical Review B},
  volume = {95},
  number = {19},
  pages = {195155},
  year = {2017},
  month = may,
  doi = {10.1103/PhysRevB.95.195155},
  url = {https://doi.org/10.1103/PhysRevB.95.195155}
}

@article{NaEtAl2023,
  title = {{Floquet} gap-dependent topological classifications from color-decorated frequency lattices with space-time symmetries},
  author = {Na, Ilyoun and Kemp, Jack and Griffin, Sin{\'e}ad M. and Slager, Robert-Jan and Peng, Yang},
  journal = {Physical Review B},
  volume = {108},
  number = {18},
  pages = {L180302},
  year = {2023},
  month = nov,
  doi = {10.1103/PhysRevB.108.L180302},
  url = {https://doi.org/10.1103/PhysRevB.108.L180302}
}

@article{MeirWingreen1992, title={Landauer formula for the current through an interacting electron region}, volume={68}, url={https://doi.org/10.1103/PhysRevLett.68.2512}, DOI={10.1103/physrevlett.68.2512}, number={16}, journal={Physical Review Letters}, author={Meir, Yigal and Wingreen, Ned S.}, year={1992}, month=Apr, pages={2512--2515} }

@article{JauhoEtAl1994, title={Time-dependent transport in interacting and noninteracting resonant-tunneling systems}, volume={50}, url={https://doi.org/10.1103/PhysRevB.50.5528}, DOI={10.1103/physrevb.50.5528}, number={8}, journal={Physical Review B}, author={Jauho, Antti-Pekka and Wingreen, Ned S. and Meir, Yigal}, year={1994}, month=Aug, pages={5528--5544} }

@article{AnantramDatta1996, title={Current fluctuations in mesoscopic systems with {Andreev} scattering}, volume={53}, url={https://doi.org/10.1103/PhysRevB.53.16390}, DOI={10.1103/physrevb.53.16390}, number={24}, journal={Physical Review B}, author={Anantram, M. P. and Datta, S.}, year={1996}, month=jun, pages={16390--16402} }

@article{MoskaletsButtiker2002, title={{Floquet} scattering theory of quantum pumps}, volume={66}, url={https://doi.org/10.1103/PhysRevB.66.205320}, DOI={10.1103/physrevb.66.205320}, number={20}, journal={Physical Review B}, author={Moskalets, M. and B{\"u}ttiker, M.}, pages={205320}, year={2002}, month=Nov }

@article{KohlerEtAl2005, title={Driven quantum transport on the nanoscale}, volume={406}, url={https://doi.org/10.1016/j.physrep.2004.11.002}, DOI={10.1016/j.physrep.2004.11.002}, number={6}, journal={Physics Reports}, author={Kohler, Sigmund and Lehmann, J{\"o}rg and H{\"a}nggi, Peter}, year={2005}, month=Feb, pages={379--443} }

@article{ArracheaMoskalets2006, title={Relation between scattering-matrix and {Keldysh} formalisms for quantum transport driven by time-periodic fields}, volume={74}, url={https://doi.org/10.1103/PhysRevB.74.245322}, DOI={10.1103/physrevb.74.245322}, number={24}, journal={Physical Review B}, author={Arrachea, Liliana and Moskalets, Michael}, pages={245322}, year={2006}, month=Dec }

@article{MaianiEtAl2022, title={Conductance matrix symmetries of multiterminal semiconductor-superconductor devices}, volume={106}, url={https://doi.org/10.1103/PhysRevB.106.104516}, DOI={10.1103/physrevb.106.104516}, number={10}, journal={Physical Review B}, author={Maiani, Andrea and Geier, Max and Flensberg, Karsten}, pages={104516}, year={2022}, month=sep }

@article{VuikEtAl2019, title={Reproducing topological properties with quasi-{Majorana} states}, volume={7}, url={https://doi.org/10.21468/SciPostPhys.7.5.061}, DOI={10.21468/scipostphys.7.5.061}, number={5}, journal={SciPost Physics}, author={Vuik, Adriaan and Nijholt, Bas and Akhmerov, Anton and Wimmer, Michael}, pages={061}, year={2019}, month=Nov }

@article{PanDasSarma2020, title={Physical mechanisms for zero-bias conductance peaks in {Majorana} nanowires}, volume={2}, url={https://doi.org/10.1103/PhysRevResearch.2.013377}, DOI={10.1103/physrevresearch.2.013377}, number={1}, journal={Physical Review Research}, author={Pan, Haining and Das Sarma, S.}, pages={013377}, year={2020}, month=Mar }

@article{PradaEtAl2020, title={From {Andreev} to {Majorana} bound states in hybrid superconductor--semiconductor nanowires}, volume={2}, url={https://doi.org/10.1038/s42254-020-0228-y}, DOI={10.1038/s42254-020-0228-y}, number={10}, journal={Nature Reviews Physics}, author={Prada, Elsa and San-Jose, Pablo and de Moor, Michiel W. A. and Geresdi, Attila and Lee, Eduardo J. H. and Klinovaja, Jelena and Loss, Daniel and Nyg{\aa}rd, Jesper and Aguado, Ram{\'o}n and Kouwenhoven, Leo P.}, year={2020}, month=sep, pages={575--594} }

@article{BordinEtAl2026, title={Probing {Majorana} localization of a phase-controlled three-site {Kitaev} chain with an additional quantum dot}, volume={17}, url={https://doi.org/10.1038/s41467-026-68897-0}, DOI={10.1038/s41467-026-68897-0}, number={1}, journal={Nature Communications}, author={Bordin, Alberto and {Bennebroek Evertsz'}, Florian J. and Roovers, Bart and Torres Luna, Juan D. and Huisman, Wietze D. and Zatelli, Francesco and Mazur, Grzegorz P. and ten Haaf, Sebastiaan L. D. and Badawy, Ghada and Bakkers, Erik P. A. M. and Liu, Chun-Xiao and {Seoane Souto}, Rub{\'e}n and van Loo, Nick and Kouwenhoven, Leo P.}, pages={2313}, year={2026}, month=Feb }

@misc{ZhouWangYu2026reproduction, title={Reproduction package for: {Antiphase} symmetry and information limits of {Floquet Majorana} conductance sums in quantum-dot chains}, url={https://doi.org/10.5281/zenodo.22284061}, DOI={10.5281/zenodo.22284061}, howpublished={Zenodo}, author={Zhou, Ruixin and Wang, Yiyan and Yu, Boliang}, year={2026}, month=Sep, note={Version 1.0.0} }

\clearpage
\setcounter{section}{0}
\setcounter{subsection}{0}
\setcounter{equation}{0}
\setcounter{figure}{0}
\setcounter{table}{0}
\renewcommand{\thesection}{S\arabic{section}}
\renewcommand{\thesubsection}{\thesection.\arabic{subsection}}
\renewcommand{\theequation}{S\arabic{equation}}
\renewcommand{\thefigure}{S\arabic{figure}}
\renewcommand{\thetable}{S\arabic{table}}

\renewcommand{\theHsection}{supp.\arabic{section}}
\renewcommand{\theHsubsection}{\theHsection.\arabic{subsection}}
\renewcommand{\theHequation}{supp.\arabic{equation}}
\renewcommand{\theHfigure}{supp.\arabic{figure}}
\renewcommand{\theHtable}{supp.\arabic{table}}

\section*{Supplementary Material}
\addcontentsline{toc}{section}{Supplementary Material}
\begin{center}
\textbf{Antiphase symmetry and information limits of Floquet Majorana
conductance sums in quantum-dot chains}\\[0.5em]
Ruixin Zhou, Yiyan Wang, and Boliang Yu
\end{center}

We use the main-text convention \(e=\hbar=k_{\rm B}=1\) and the reference
energy \(E_0=1\).  Unless explicitly dimensionless, every energy-like
quantity in this Supplementary Material is reported as a ratio to \(E_0\);
this includes onsite energies, frequencies, linewidths, drive amplitudes,
quasienergy gaps, splittings, and disorder strengths.

\section{Amplitude windows and response protocols}
\label{sec:s1}

All root counts are conditional on finite, predefined amplitude windows.  For
each protocol \(g\), a crossing is a sign change of
\[
f_g^{(0)}(A)=\pi S_g^{(0)}(A)-1
\]
that survives the baseline and convergence calculations.  A near-target
endpoint is marked as a possible boundary root and is not extrapolated
outside the interval.  Table~\ref{tab:s-windows} gives the windows used for
the frequency--broadening maps.

The windows were selected during exploratory calculations to contain the
first nonmonotonic response lobe at each frequency, then frozen before the
root-convergence and tangential-root analyses. They were not subsequently
shifted or enlarged to obtain a preferred root count. Accordingly, every
count and every no-root statement in the map is explicitly conditional on
the listed window. The initial frequency--broadening maps use a uniform
amplitude spacing \(\delta A=0.005\); sign-changing intervals are then
refined using the tolerances stated in the main text.

\begin{table}[htbp]
  \caption{Amplitude windows used for the frequency-dependent root-count
  maps. The map uses \(\epsilon_0=0\), \(\beta=100\), and
  \(\Gamma_N=0.05,0.10,\ldots,0.30\).}
  \label{tab:s-windows}
  \centering
  \footnotesize
  \begin{tabular}{cc}
    \hline
    \(\omega\) & amplitude interval \\
    \hline
    1.1 & \([0.25,0.65]\) \\
    1.3 & \([0.35,0.85]\) \\
    1.6 & \([0.60,1.00]\) \\
    2.0 & \([0.80,1.35]\) \\
    2.4 & \([1.10,1.55]\) \\
    \hline
  \end{tabular}
\end{table}

The global search for the two symmetric-bias crossings uses
\(\epsilon_0=0.24\), \(\omega=1.6\), \(\Gamma_N=0.20\),
\(\beta=200\), and \(A\in[0.30,1.00]\). The local
window used to resolve \(A_\pm\) and \(A_c^{(\pi)}\) is
\(A\in[0.455,0.500]\). The
standard single-terminal protocol biases only the measured lead, whereas the
asymmetric and symmetric two-terminal protocols use the terminal and bias
conventions defined in the main text. These protocols are not interchanged
when comparing their root counts.

\section{Representative roots and truncation convergence}
\label{sec:s2}

The automatic even-\(N_F\) Sambe truncation used by the transport calculations is the
implemented rule
\begin{align}
E_{\rm span}
&=2\left(\max_j|\epsilon_j|+\max_b|t_{c,b}|+
\max_b|\gamma_{S,b}|\right)+A_{\max},\\
W_{\rm auto}
&=\mu_{\mathrm{base},\max}+E_{\rm span}+\frac{8}{\beta_{\min}},\\
N_F
&=2\left\lceil\frac{A_{\max}}{\omega}
+\frac{W_{\rm auto}}{\omega}+m_F\right\rceil.
\label{eq:s-auto-sambe}
\end{align}
Here \(A_{\max}\) is evaluated pointwise: it is the drive amplitude of the
parameter point for which the retarded kernel is constructed, not an
amplitude inferred from a subsequently located response root. Further,
\(\mu_{\mathrm{base},\max}=\max_a|\mu_a|\) is the largest static
lead chemical potential stored when the retarded Sambe kernel is built;
it is zero in all reported sideband-sum calculations.
The external probes \(V_0+m\omega\) enter only the analytic thermal kernels
after the Sambe weights have been constructed and are not inserted into
equation~\eqref{eq:s-auto-sambe}. Their retained range is covered separately
by the replica margin \(m_F\): \(m_F=12\) for \(|m|\leq10\), and
\(m_F=16\) for the enlarged \(|m|\leq12\) control. Finally,
\(\beta_{\min}=\min_a\beta_a\). The rule always returns an even \(N_F\).
Independent symmetric odd-\(N_F\) Sambe truncations are used only as convergence controls and
are listed below.

The representative roots were recomputed with the enlarged energy grid,
\(M_{\rm fine}=8001\), the retained sideband sum \(m_{\max}=10\), and
symmetric odd-\(N_F\) Sambe truncations. Table~\ref{tab:s-root-cert} reports both
odd-\(N_F\) dimensions for each case; the two truncations return the same roots
to the displayed precision. Bracket width is the final sign-changing
interval width, and the residual is
\(\lvert\pi S_g(A)-1\rvert\) at the reported root.

\begin{table}[htbp]
  \caption{Representative enlarged-grid root results. Root locations
  are numerical estimates rounded to eight decimal places; the no-root
  minimum is rounded to six. For root rows, the fourth column is the largest root residual; for
  the no-root control it is \(\min_A|\pi S_g(A)-1|\). The final column is the
  maximum displacement from the corresponding stored baseline even-\(N_F\)
  root set. The
  displacement is evaluated from the unrounded roots. Additional digits retained
  in the reproducibility files serve only as numerical identifiers and do not
  imply accuracy beyond the measured even--odd-\(N_F\) drift. The listed odd-\(N_F\) roots are independently
  recomputed values, not rounded versions of the frozen even-\(N_F\) roots.}
  \label{tab:s-root-cert}
  \centering
  \footnotesize
  \begin{tabular}{lcccc}
    \hline
    case & odd-\(N_F\) values & roots or minimum & residual scale &
    \shortstack{bracket width /\\even--odd-\(N_F\) drift} \\
    \hline
    low-frequency pair & 37, 39 & 0.35993652,\ 0.44476074 &
    \(3.10\times10^{-5}\) & \(9.77\times10^{-6}\ /\ 4.27\times10^{-6}\) \\
    high-frequency pair & 35, 37 & 1.21258240,\ 1.35968872 &
    \(1.03\times10^{-5}\) & \(7.32\times10^{-6}\ /\ 6.21\times10^{-7}\) \\
    symmetric-bias pair & 37, 39 & 0.46642090,\ 0.48714160 &
    \(4.18\times10^{-7}\) & \(9.77\times10^{-6}\ /\ 5.86\times10^{-6}\) \\
    no-root control & 37, 39 & \(A_{\min}=0.400000\) &
    \(1.874\times10^{-2}\) & no sign change \\
    \hline
  \end{tabular}
\end{table}

Increasing the sideband-bias cutoff from \(m_{\max}=8\) to 10 changes the
sampled map and symmetric-bias root sets by at most \(9.83\times10^{-6}\) in the
symmetric Hausdorff distance.  The odd-\(N_F\) drift between the two tested
odd-\(N_F\) dimensions is zero at the reported precision for every root-pair case.
The no-root control uses
\(\epsilon_0=0\), \(\omega=1.1\), \(\beta=100\),
\(\Gamma_L=0.05\), \(\Gamma_R=0\), \(t_c=0.5\), and
\(\gamma_S=0.35\), with antiphase driving and the standard
single-terminal protocol over \(A\in[0.25,0.65]\). It remains free of sign
changes for \(N_F=37\) and 39.

Table~\ref{tab:s-root-cert} reports independent symmetric odd-\(N_F\)
controls. The pointwise bulk evaluations in section~S4 use the
baseline even-\(N_F\) crossing amplitudes. The two symmetric-bias crossings shift
by \(5.86\times10^{-6}\) between these implementations, within the reported
drift between even- and odd-\(N_F\) truncations.

The standard single-terminal examples were also evaluated in the same
periodic bulk model at their reported high-resolution amplitudes. As shown
in table~\ref{tab:s-standard-root-bulk}, all four are fully gapped and have
the same two-gap invariant. Thus the finite-device multiple roots in the
standard protocol occur among points with a common two-gap topological
label; the endpoint labels do not resolve the inverse multiplicity.

\begin{table}[htbp]
\caption{Bulk gaps and invariants at the four representative standard
single-terminal roots.}
\label{tab:s-standard-root-bulk}
\centering
\footnotesize
  \begin{tabular}{ccccc}
\hline
\(\omega\) & \(A\) & \(\Delta_0\) & \(\Delta_\pi\) & \((\nu_0,\nu_\pi)\)\\
\hline
1.1 & 0.35993225 & 0.0558900 & 0.150000 & \((-1,0)\)\\
1.1 & 0.44476135 & 0.0342834 & 0.150000 & \((-1,0)\)\\
2.4 & 1.21258240 & 0.5937390 & 0.500000 & \((-1,0)\)\\
2.4 & 1.35968810 & 0.5294856 & 0.500000 & \((-1,0)\)\\
\hline
\end{tabular}
\end{table}

\subsection{\texorpdfstring{Amplitude-independent \(k=\pi\) quasienergy for equal bonds}{Amplitude-independent k=pi quasienergy for equal bonds}}

The repeated six-decimal values in table~\ref{tab:s-standard-root-bulk} are
not numerical floors. For the equal-bond periodic extension \(r=1\), the Bloch
bond block at \(k=\pi\) reduces to
\[
\mathcal H_{ab}(\pi)=\mathsf B-\mathsf B^T=2\gamma_S i\tau_y.
\]
The alternating harmonic drive commutes with the remaining \(k=\pi\)
Hamiltonian and has zero period integral. Hence the point spectrum is
amplitude independent, with
\[
E_\pi=\sqrt{\epsilon_0^2+(2\gamma_S)^2},\qquad
\delta_\pi(\pi)=\min_{n\in\mathbb Z}
\left|E_\pi-(n+\tfrac12)\omega\right|.
\]
At \(\epsilon_0=0\), the three tested families therefore give the exact point
distances 0.15 for \((\omega,\gamma_S)=(1.1,0.35)\), 0.50 for
\((2.4,0.35)\), and 0.20 for \((1.6,0.50)\). Direct time-evolution
calculations over five amplitudes and \(N_t=360,720,1440\) reproduce these
values with a maximum error \(1.44\times10^{-15}\); the maximum raw unitarity
residual is \(2.69\times10^{-13}\). At the four roots in
table~\ref{tab:s-standard-root-bulk}, \(k=\pi\) is also the global minimiser,
so the displayed \(\Delta_\pi\) values inherit the exact point pinning.

Point pinning and global-gap pinning are distinct. With
\(\epsilon_0=0.05\), the \(k=\pi\) value remains amplitude independent to
\(6.11\times10^{-16}\), but the global minimising momentum moves away from
\(\pi\) and the global gap varies by \(2.68\times10^{-3}\) over
\(A=0,0.3,0.6\). Scaling both intercell bonds to \(r=0.8\) or 1.2 instead
changes the \(k=\pi\) point value itself by \(1.38\times10^{-2}\) over the
same amplitudes. These controls delimit the statement used in the main text.

\subsection{Finite-difference check of the analytic conductance}

The analytic thermal-kernel conductance was compared with a centred finite
difference of the independently integrated dc current in the symmetric-bias
geometry. We tested \(A_-\), \(A_c^{(\pi)}\), and \(A_+\), with lead
chemical potentials \((+\mu,-\mu)\) for
\(\mu=-\omega,0,+\omega\). The following summary reports the largest
matrix and symmetric-response discrepancies over the three biases at each
amplitude. The matrix error is normalised by the largest absolute
finite-difference matrix element and uses \(\delta\mu=10^{-4}\).

\begin{center}
\small
\footnotesize
  \begin{tabular}{lccc}
\hline
point & \(A\) & maximum relative matrix error &
maximum symmetric-response error\\
\hline
lower crossing & 0.466420094 & \(2.24\times10^{-7}\) & \(6.46\times10^{-8}\)\\
zone-edge boundary & 0.481022132 & \(2.28\times10^{-7}\) & \(6.45\times10^{-8}\)\\
upper crossing & 0.487144554 & \(2.29\times10^{-7}\) & \(6.43\times10^{-8}\)\\
\hline
\end{tabular}
\end{center}

At \(A_-\), reducing the finite-difference step from
\(3\times10^{-4}\) to \(10^{-4}\) and \(3\times10^{-5}\) changes the maximum
matrix discrepancy from \(5.75\times10^{-7}\) to
\(5.12\times10^{-8}\) and \(8.39\times10^{-9}\), respectively. The
corresponding values at \(A_+\) are \(5.99\times10^{-7}\),
\(5.21\times10^{-8}\), and \(1.01\times10^{-8}\). This quadratic decrease
with step size confirms the analytic derivative used to locate
the two crossings.

\section{Search for tangential roots and window-boundary effects}
\label{sec:s3}

Every interior local minimum of \(\lvert f_g(A)\rvert\) outside a
sign-changing bracket was refined without a residual prescreen.  The
main and high-resolution calculations both used a bounded
amplitude-minimisation tolerance of \(10^{-5}\).  A touching root would have
required a residual below \(10^{-4}\) at both resolutions, an interior
stationary point, and equal signs on the two sides.  None met these
conditions.

\begin{table}[htbp]
  \caption{Tangential-root search by dataset.}
  \label{tab:s-tangent}
  \centering
  \footnotesize
  \begin{tabular}{lrrrr}
    \hline
    dataset & curves & crossing brackets & interior minima &
    flagged endpoints \\
    \hline
    frequency--broadening map & 90 & 67 & 56 & 5 \\
    symmetric-bias comparison & 12 & 2 & 13 & 1 \\
    \hline
    total & 102 & 69 & 69 & 6 \\
    \hline
  \end{tabular}
\end{table}

Table~\ref{tab:s-tangent} summarises the complete search. All 69 refined
non-crossing minima remain nonzero. The smallest
high-resolution residual is \(6.992405926\times10^{-3}\), above the
touching-root threshold. The six endpoints satisfy the intentionally
permissive plotting condition
\(\lvert f_g(A_{\rm end})\rvert<0.05\). These endpoints are excluded from the
root count and marked only to flag possible proximity to a window boundary.
The permissive plotting criterion does not define a physical threshold.

\begin{figure}[!htbp]
  \centering
  \includegraphics[width=\linewidth]{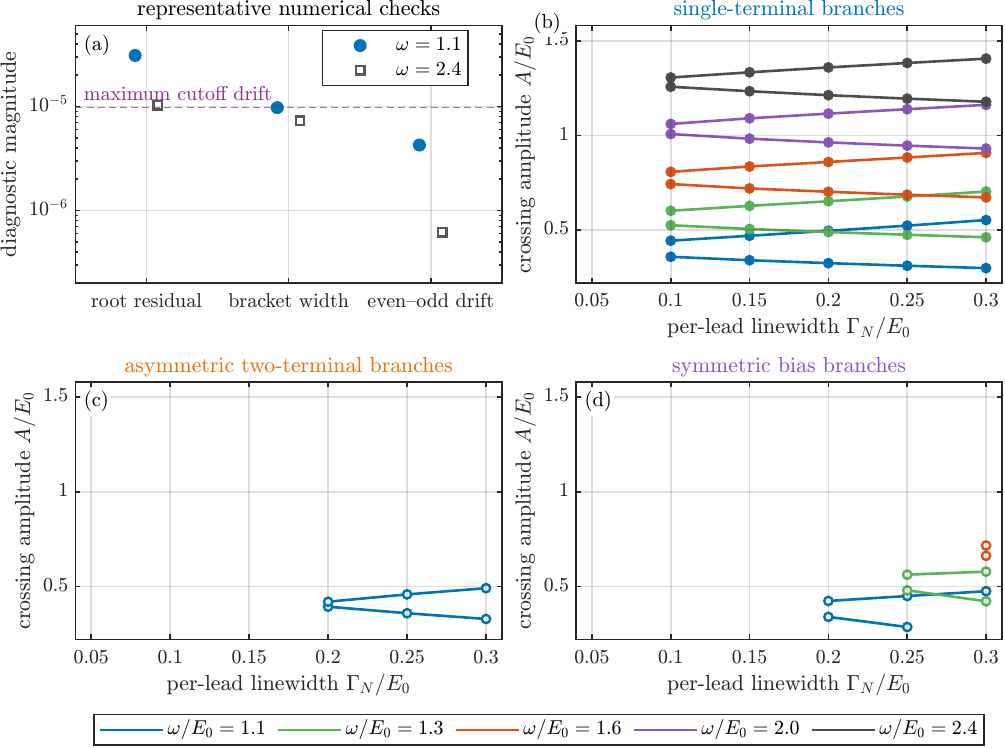}
  \caption{Root and branch convergence underlying the main figures.
  (a) Representative residuals, final sign-changing bracket widths, and
  even--odd Sambe-window drifts for the low- and high-frequency
  single-terminal root pairs.  The response residual is dimensionless,
  while bracket widths and root drifts are displayed as \(\Delta A/E_0\),
  so all three plotted magnitudes are dimensionless. (b)--(d) Crossing branches within the
  predefined windows covering the first nonmonotonic response lobe for the single-terminal, asymmetric
  two-terminal, and symmetric-bias protocols. The shared colour legend gives
  \(\omega/E_0\); the lower and upper curves of each colour are the two
  crossing branches, and symbols mark the located roots. Here \(\Gamma_N\)
  is the linewidth of each attached normal lead.}
\label{fig:s-root-details}
\end{figure}
Figure~\ref{fig:s-root-details} collects the residual, truncation, and branch
details used in the main-text root maps.
\section{\texorpdfstring{Zero- and \(\pi\)-quasienergy responses, bulk gaps, and finite-chain checks}{Zero- and pi-quasienergy responses, bulk gaps, and finite-chain checks}}
\label{sec:s4}

The main parameter path uses \(\epsilon_0=0.24\), \(\omega=1.6\),
\(t_c=0.5\), \(\gamma_S=0.35\), \(\Gamma_L=\Gamma_R=0.20\),
\(\beta=200\), and antiphase driving. Zero- and \(\pi\)-quasienergy
sums are evaluated separately:
\[
S_g^{(0)}=\sum_m\mathcal G_g(m\omega),\qquad
S_g^{(\pi)}=\sum_m\mathcal G_g[(m+\tfrac12)\omega].
\]
The two invariants are reported separately using the common
\(2\times10^{-4}\) labelling threshold: \(\nu_0\) is reported when
\(\Delta_0\) is open and \(\nu_\pi\) when \(\Delta_\pi\) is open; the
ordered pair is reported only when both conditions hold. This threshold
controls invariant display only and is not used in the fit of
\(A_c^{(\pi)}\). The lower-crossing gap is of order \(10^{-10}\), whereas
the upper-crossing gap is \(1.70\times10^{-3}\), so their classifications
are unchanged by reasonable variations of the display threshold.

\subsection{Bias peaks, sideband vectors, and inverse-slope sensitivity}

At both symmetric-bias zero-quasienergy crossings, \(V_0=0\) is a local
maximum and the maximum over the tested fundamental base-bias grid
\(V_0\in[-\omega/2,\omega/2]\), sampled at 81 points with spacing 0.02.
The reported zero-quasienergy curvature is the centred finite-difference
estimate of
\[
\left.\partial_{V_0}^2
\overline{\mathcal G}_{\rm sym}^{(0)}(V_0;A)
\right|_{V_0=0}.
\]
Table~\ref{tab:s-sector-peak} also shows that the half-integer sequence does
not reach the same reference.

\begin{table}[htbp]
\caption{Zero- and \(\pi\)-quasienergy responses at the two common-reference crossings.}
\label{tab:s-sector-peak}
\centering
\footnotesize
  \begin{tabular}{lcccc}
\hline
point & \(A\) & \(\pi S^{(0)}-1\) & zero-quasienergy curvature &
\(\pi S^{(\pi)}-1\)\\
\hline
lower crossing & 0.466420093966 & \(2.86\times10^{-14}\) & \(-54.88\) & \(-0.178383\)\\
upper crossing & 0.487144554124 & \(1.27\times10^{-14}\) & \(-56.41\) & \(-0.150761\)\\
\hline
\end{tabular}
\end{table}

For display, the continuous \(\pi\)-quasienergy response was sampled at
34 amplitudes with \(M_{\rm fine}=1001\), explicitly including \(A_-\),
\(A_c^{(\pi)}\), and \(A_+\). Its residual stays strictly negative over
the plotted interval, ranging from \(-0.193485\) to \(-0.133669\). The
high-resolution \(M_{\rm fine}=4001\) crossing-point values in
table~\ref{tab:s-sector-peak} are used for the quoted crossing-point values.

For symmetric bias, sideband-vector distances between the roots are
\(D_{G,{\rm sym}}^{(0)}=0.0065137\) and
\(D_{G,{\rm sym}}^{(\pi)}=0.0161740\). The zero-quasienergy
channel sums at \(V_0=0\) are
\[
\begin{array}{c|ccccc}
 &S_{\rm total}&S_{\rm LAR}&S_{\rm CAR}&S_{\rm ECT}&S_{\rm REF}\\
\hline
A_-&0.318309886184&0.190318373744&6.8\times10^{-21}&0.127991512440&3.4\times10^{-20}\\
A_+&0.318309886184&0.193579243914&-4.2\times10^{-19}&0.124730642270&-9.8\times10^{-20}
\end{array}
\]
so equal totals arise from compensating LAR and ECT changes. CAR and
reflection redistribution are negligible on the displayed scale. Each row
was recomputed at its unrounded baseline crossing amplitude in the same
evaluation that produced the residual; the channel-closure error is below
\(2.3\times10^{-16}\).

The full-vector distance was then recomputed after relocating both crossings
for every enlarged discretisation. Increasing \(M_{\rm fine}\) from 4001
to 8001 changes \(D_{G,{\rm sym}}^{(0)}\) by
\(3.48\times10^{-11}\), and increasing the automatic Sambe window from
\(N_F=28\) to 36 changes it by less than \(5\times10^{-16}\). Extending
the retained bias sum from \(m_{\max}=10\) to 12 gives
\(D_{G,{\rm sym}}^{(0)}=0.0065156727\), a drift of
\(1.94\times10^{-6}\), with a maximum crossing displacement of
\(3.15\times10^{-6}\). The combined \((N_F,m_{\max},M_{\rm fine})
=(36,12,8001)\) calculation gives 0.0065156726.

The zero-quasienergy slopes at \(A_-\) and \(A_+\) are 0.113968 and \(-0.118377\),
giving absolute inverse-slope sensitivities 8.774 and 8.448. By comparison,
the low-frequency single-terminal roots give \(\kappa_A=0.0798\) and 0.0854.

Linewidth and bias-derivative controls separately demonstrate sensitivity
to response convention. Over \(A\in[0.30,0.70]\), neither
\((\Gamma_L,\Gamma_R)=(0.20,0)\) nor \((0.10,0.10)\) has a zero-quasienergy
reference root. The two roots occur for \((0.20,0.20)\), whose total
linewidth is 0.40. A same-total-linewidth standard single-terminal control,
\((\Gamma_L,\Gamma_R)=(0.40,0)\), has response range
\([-0.82335,-0.48421]\) for \(\pi S_{\rm 1t}^{(0)}-1\) and no root over the
same tested interval. The derivative with respect to \(V_{LR}=2V\), namely
\((\mathcal G_{LL}-\mathcal G_{LR})/2\), has no root against the unchanged
numerical benchmark \(1/\pi\) in the same window. If both the derivative and
benchmark are rescaled by the factor of two implied by \(V_{LR}=2V\), the
reference becomes \(1/(2\pi)\) and the root amplitudes are algebraically
unchanged. The \((0.40,0)\) control isolates terminal-geometry dependence at
fixed total linewidth. These are finite-window negative controls, not
global no-root claims.

\subsection{Dependence on the reference value and sideband contributions}

We test whether the ordering of the two crossings relative to the \(\pi\)-gap
opening depends on choosing precisely the
reference \(1/\pi\) by solving
\[
\pi S_{\rm sym}^{(0)}(A)=1+\delta c.
\]
At the independently determined zone-edge opening,
\[
\delta c_\star
=\pi S_{\rm sym}^{(0)}(A_c^{(\pi)})-1
=5.05090506\times10^{-4},
\qquad A_c^{(\pi)}=0.48102203640.
\]
The 181-point \(M_{\rm fine}=4001\) response curve has one sampled maximum
at \(A=0.477\), increases on its lower branch, and decreases from that
maximum through \(A_c^{(\pi)}\) to the upper crossing. Continuity and this
branch monotonicity therefore imply
\[
0\leq\delta c<\delta c_\star
\quad\Longrightarrow\quad
A_-(\delta c)<A_c^{(\pi)}<A_+(\delta c).
\]
The six shifts in table~\ref{tab:s-reference-interval} provide direct
numerical checks; their root residuals are below \(8.5\times10^{-10}\).
To resolve the monotonicity inference directly, we use centred differences
with \(h=10^{-5}\) at 13 anchors on each branch containing a root. The lower
interval runs from \(A_-(0)\) to
\(A_-(\delta c_\star)=0.4727083233\), and the upper interval runs from
\(A_c^{(\pi)}\) to \(A_+(0)\). The baseline calculation gives
\[
\min_{\rm lower}\partial_A[\pi S_{\rm sym}^{(0)}-1]=0.0465119,\qquad
\max_{\rm upper}\partial_A[\pi S_{\rm sym}^{(0)}-1]=-0.0472355.
\]
The combined \((N_F,m_{\max},M_{\rm fine})=(36,12,8001)\) calculation
retains both signs and quoted margins, gives
\(\delta c_\star=5.05448818\times10^{-4}\), and shifts the endpoint by
\(3.58\times10^{-7}\). The continuous statement is local to these two
tested branches and is not a claim about arbitrary reference
levels.

\begin{table}[htbp]
\caption{Two-root branches under a shifted common reference. Residuals are
\(\pi S_{\rm sym}^{(0)}(A_\pm)-1-\delta c\).}
\label{tab:s-reference-interval}
\centering
\footnotesize
  \begin{tabular}{rrrrr}
\hline
\(\delta c\) & \(A_-(\delta c)\) & \(A_+(\delta c)\) & lower residual & upper residual\\
\hline
0 & 0.466420091 & 0.487144553 & \(-3.22\times10^{-10}\) & \(1.58\times10^{-10}\)\\
\(1.0\times10^{-4}\) & 0.467336916 & 0.486260570 & \(2.91\times10^{-10}\) & \(-1.81\times10^{-10}\)\\
\(2.0\times10^{-4}\) & 0.468348604 & 0.485281706 & \(2.32\times10^{-10}\) & \(-4.52\times10^{-10}\)\\
\(3.0\times10^{-4}\) & 0.469493663 & 0.484169442 & \(-1.35\times10^{-10}\) & \(4.63\times10^{-10}\)\\
\(4.0\times10^{-4}\) & 0.470846897 & 0.482849022 & \(3.43\times10^{-10}\) & \(-4.10\times10^{-10}\)\\
\(4.5\times10^{-4}\) & 0.471650473 & 0.482061835 & \(-4.45\times10^{-10}\) & \(-8.43\times10^{-10}\)\\
\hline
\end{tabular}
\end{table}

\begin{figure}[!htbp]
  \centering
  \includegraphics[width=\linewidth]{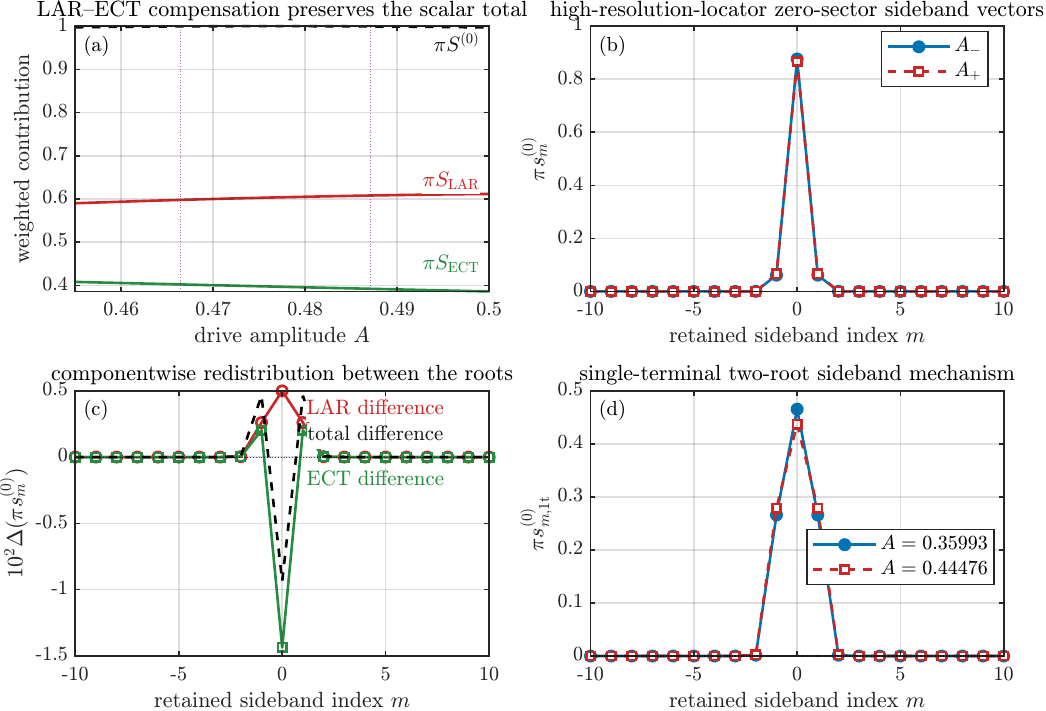}
  \caption{Sideband contributions. (a) LAR and ECT compensate as the
  zero-quasienergy total crosses the same reference twice;
  vertical lines mark \(A_-\) and \(A_+\).
  (b) Full zero-quasienergy sideband vectors at the two unrounded
  high-resolution crossing amplitudes. (c) Upper-minus-lower-crossing changes
  decomposed into LAR, ECT, and
  total contributions; the displayed values are scaled by \(10^2\).
  (d) Retained sideband vectors at the representative low-frequency
  single-terminal root pair.}
  \label{fig:s-reference-sidebands}
\end{figure}

At the unrounded \(\delta c=0\) roots, the normalised distance between the
full symmetric-bias zero-quasienergy vectors over \(|m|\leq m_{\max}\) is 0.0065137. The
sideband-level decomposition in figure~\ref{fig:s-reference-sidebands}
shows how LAR and ECT contributions redistribute while their sum remains at
the reference. For comparison, the two standard single-terminal roots at
\(\omega=1.1\) also have distinct sideband distributions despite the same
summed value.

\subsection{\texorpdfstring{\(\pi\)-gap-opening amplitude}{pi-gap-opening amplitude}}

The coarse path contains 181 amplitudes with
\(\delta A=2.5\times10^{-4}\). A 31-point refinement over
\(A\in[0.48085,0.48130]\) uses spacing \(1.5\times10^{-5}\),
\(N_k^{\rm coarse}=161\), and \(N_t=720\). On the gapped side,
\(\Delta_\pi\) is linear to residuals below \(2\times10^{-9}\).

\begin{table}[htbp]
\caption{Time-grid convergence of the fitted end \(A_c^{(\pi)}\) of the
zone-edge-gapless interval.}
\label{tab:s-ac-convergence}
\centering
\footnotesize
  \begin{tabular}{rrrr}
\hline
\(N_t\) & \(A_c^{(\pi)}\) & opening slope & fit RMS\\
\hline
720  & 0.48102356314 & 0.279619562 & \(1.079\times10^{-9}\)\\
1440 & 0.48102241808 & 0.279619484 & \(1.079\times10^{-9}\)\\
2880 & 0.48102213182 & 0.279619465 & \(1.079\times10^{-9}\)\\
\hline
\end{tabular}
\end{table}

Table~\ref{tab:s-ac-convergence} gives the time-grid sequence. The displayed
values give a ratio of successive shifts of approximately
4.00007, consistent with second-order midpoint propagation. Richardson
extrapolation gives
\(A_c^{(\pi)}(\infty)=0.48102203640\); the main text quotes
\(A_c^{(\pi)}\simeq0.481022\).

The momentum-resolved minimised distance
\(\delta_\pi(k)=\min_\lambda[\pi-|\theta_\lambda(k)|]/T_{\rm d}\)
provides a direct mechanism check. At the lower crossing the two positive-\(k\)
zeros occur at \(k=1.89803040\) and 2.44639149. At the \(N_t=720\)
boundary they merge at \(k_c=2.21523454\). A local quadratic fit to the
minimised zone-edge distance gives derivative
\(-2.285\times10^{-5}\) and curvature 0.109431. Direct evaluation of the
symmetry-related negative-\(k\) points agrees with the positive-\(k\)
distance to \(4.523\times10^{-16}\). At the upper crossing the minimum is at
\(k=2.23009110\) with \(\Delta_\pi=1.700\times10^{-3}\). Thus the
observed opening is consistent with tangential annihilation of two
zone-edge crossings, not an isolated threshold artefact; no explicit
eigenphase-branch tracking is assumed in the quadratic fit.
\begin{table}[htbp]
\caption{High-resolution gaps and invariants at representative amplitudes. The independent residual
is \(\sigma_{\min}[U(k)+\mathbb I]/T_{\rm d}\), minimised in momentum.
Complete labels require both gaps to exceed \(2\times10^{-4}\).}
\label{tab:s-continuous-bridge}
\centering
\setlength{\tabcolsep}{4pt}
\footnotesize
  \begin{tabular}{lccccc}
\hline
point & \(A\) & \(\Delta_0\) & \(\Delta_\pi\) & residual & \((\nu_0,\nu_\pi)\)\\
\hline
lower crossing & 0.466420094 & 0.24350144 & \(2.67\times10^{-10}\) &
\(O(10^{-10})\) & \(\nu_0=-1;\ \nu_\pi\) undefined\\
gapless-side control & 0.480992132 & 0.23755302 & \(2.05\times10^{-11}\) &
\(O(10^{-11})\) & \(\nu_0=-1;\ \nu_\pi\) undefined\\
gapped side & 0.482022036 & 0.23713003 & \(2.7926\times10^{-4}\) &
\(2.7926\times10^{-4}\) & \((-1,0)\)\\
upper crossing & 0.487144554 & 0.23502127 & \(1.7000\times10^{-3}\) &
\(1.7000\times10^{-3}\) & \((-1,0)\)\\
gapped control & 0.495000000 & 0.23177189 & \(3.8441\times10^{-3}\) &
\(3.8441\times10^{-3}\) & \((-1,0)\)\\
\hline
\end{tabular}
\end{table}

\subsection{Convergence of the half-period invariants}

The invariant labels in table~\ref{tab:s-continuous-bridge} are obtained
from the half-period blocks defined in the main text, not by continuing a
principal-log effective Hamiltonian across a closed branch cut.
Table~\ref{tab:s-half-period-gate} gives an independent
six-point convergence check. The listed block singular values are minimised
over the winding grid before phase unwrapping. A raw integer may be recorded
for convergence diagnostics, but it is promoted to a topological label only
when the corresponding independently minimised quasienergy gap exceeds the
common labelling threshold.

\begin{table}[htbp]
\caption{Half-period block invariants at six representative amplitudes for
\(N_k=201\) and \(N_t=360\). ``--'' denotes the invariant associated with a
closed quasienergy gap. The last column is the maximum one-period
factorisation residual over momentum. At the static reference, the nonzero
sampled \(\min\sigma(d)\) is grid limited because the exact resonant momentum
is not a point of the \(N_k=201\) mesh; it is not evidence for an open
\(\pi\) gap.}
\label{tab:s-half-period-gate}
\centering
\setlength{\tabcolsep}{3.2pt}
\footnotesize
  \begin{tabular}{lrrrrrr}
\hline
point & \(A\) & \(\nu_0\) & \(\nu_\pi\) &
\(\min\sigma(b)\) & \(\min\sigma(d)\) & residual\\
\hline
static reference & 0 & -1 & -- & 0.6495 & \(5.69\times10^{-3}\) & \(2.36\times10^{-15}\)\\
lower crossing & 0.466420094 & -1 & -- & 0.4601 & \(3.75\times10^{-4}\) & \(2.82\times10^{-15}\)\\
gapless-side control & 0.480992132 & -1 & -- & 0.4497 & \(5.46\times10^{-6}\) & \(3.08\times10^{-15}\)\\
upper crossing & 0.487144554 & -1 & 0 & 0.4453 & \(3.34\times10^{-3}\) & \(2.87\times10^{-15}\)\\
topological reference & 0.875 & -1 & 0 & 0.1190 & 0.0995 & \(2.78\times10^{-15}\)\\
trivial control & 1.10 & 0 & 0 & 0.0905 & 0.1094 & \(2.83\times10^{-15}\)\\
\hline
\end{tabular}
\end{table}

On every doubly gapped point, the half-period result agrees with the
principal-log two-time-frame calculation. The half-period construction also
resolves the one-gap-open cases: \(\nu_0=-1\) remains
well defined at the static reference, the lower response root, and the
gapless-side control, while \(\nu_\pi\) is left undefined. The larger path,
periodic-extension, and doubled-grid checks use the same implementation.
The stored path is the union of 111 evenly spaced amplitudes on
\([0,1.1]\), 81 on \([0.44,0.52]\), 161 on \([0.985,1.025]\), and the point
\(A=0.875\). Nominally duplicate amplitudes arising from floating-point
construction were identified before analysing the pointwise results. A separate large-amplitude control at
\(A=1.50\), not included in those stored-path counts, was evaluated on both
\((N_k,N_t)=(201,360)\) and \((401,720)\). The fine-grid result is
\(\Delta_0=0.2345492\), \(\Delta_\pi=0.05915085\), and
\((\nu_0,\nu_\pi)=(0,0)\); both integers are grid stable. The dedicated 161-point interval
\(A\in[0.985,1.025]\) locates the zero-gap transition at
\(A_c^{(0)}\simeq1.00325\); doubled grids preserve the invariant labels
on either side. Across the stored path, the half-period and principal-log methods agree
where both gaps are open. All reported key-point integers are unchanged
between \((N_k,N_t)=(201,360)\) and \((401,720)\), the maximum path integer
error is \(6.66\times10^{-16}\), and the largest fine-grid factorisation
residual is \(4.50\times10^{-15}\). At both frozen response crossings,
\(\nu_0=-1\) also for \(r=0.8,1.0,1.2\); any raw \(\nu_\pi\) variation at a
closed \(\pi\) gap is discarded rather than interpreted.

\subsection{Exchange--conjugation relation and node merger}

To state the covariance away from the equal-amplitude line, use
\[
\epsilon_a(t)=\epsilon_0+A_a\cos(\omega t),\qquad
\epsilon_b(t)=\epsilon_0-A_b\cos(\omega t),
\]
and let \(p=(A_a,A_b)\), \(\bar p=(A_b,A_a)\),
\(\mathcal S=\sigma_0\otimes\tau_x\), and
\(\mathsf G_{\rm tg}=\sigma_x\otimes\tau_z\). Direct substitution into the
implemented Bloch Hamiltonian gives
\begin{equation}
\mathsf G_{\rm tg}\mathcal H_p(k,t)\mathsf G_{\rm tg}^{-1}
=\mathcal H_{\bar p}(-k,t+T_{\rm d}/2).
\label{eq:s-exchange-covariance}
\end{equation}
The maximum normalised residual over randomised unequal amplitudes, momenta,
times, and intercell scales is \(9.85\times10^{-16}\). Combining
equation~\eqref{eq:s-exchange-covariance} with the centred chiral relation
for the second half cycle gives
\begin{equation}
F_{\bar p}(-k)^\dagger=P F_p(k)P,
\qquad P=i\mathcal S\mathsf G_{\rm tg}=\sigma_x\otimes\tau_y.
\label{eq:s-half-period-exchange}
\end{equation}
In the chiral grading, \(P\) is block off-diagonal. The four-band BdG
Hamiltonian is traceless, so \(\det F_p=1\), and \(a_p\) and \(d_p\) are
equal-size \(2\times2\) blocks. With \(f_p=\det d_p\), Jacobi's
complementary-minor identity applied to the unitary block matrix gives
\(\det a_p=\det d_p^*\), and the block equations imply
\begin{equation}
f_{\bar p}(-k)=f_p(k),\qquad f_{\bar p}(k)=f_p(-k).
\label{eq:s-master-determinants}
\end{equation}
Particle--hole symmetry separately gives
\(f_p(-k)=f_p(k)^*\). Three unequal-amplitude tests of the resulting
exchange--conjugation identities give maximum errors below
\(2.4\times10^{-15}\). Hence on the equal-amplitude line \(p=\bar p\),
\begin{equation}
f(-k)=f(k)\in\mathbb R.
\end{equation}
The direct calculation at \(A=0.47\) yields
\(\max_k|\operatorname{Im}f|=8.99\times10^{-16}\) and an evenness residual
\(1.23\times10^{-15}\). The condition \(f(A,k)=0\) is therefore one real
equation, permitting a one-dimensional zone-edge nodal curve. If the
\(\pi\) gap is open, continuous nonzero \(f\) has constant sign and
\(\nu_\pi=0\); any raw winding evaluated at a gapless point is discarded.
No corresponding real-even condition is imposed on \(\det b_p(k)\), so the
zero-gap winding may be nonzero.

The particle--hole-invariant momenta reveal the entry of a node at \(k=0\).
Define \(\mathcal D_0=f(A,0)\) and
\(\mathcal D_\pi=f(A,\pi)\). At \(r=1\), the latter is amplitude independent,
\begin{equation}
\mathcal D_\pi(A)=\cos^2\!\left[\frac{T_{\rm d}}{2}
\sqrt{\epsilon_0^2+4\gamma_S^2}\right]
=1.381503980116\times10^{-2},
\end{equation}
with numerical drift \(2.52\times10^{-16}\) over
\(A=0,0.1,\ldots,1.2\). The root of \(\mathcal D_0\) is
\(A_{\rm ep}=0.251869934322\) at \(N_t=720\); the \(N_t=360\) value differs
by \(2.40\times10^{-6}\). Table~\ref{tab:s-node-taxonomy} shows the resulting
number and positions of the nodes. The displayed integer is the number of nodes in
\(0\leq k\leq\pi\), including endpoints.

\begin{table}[htbp]
\caption{Zone-edge nodes for the \(r=1\) periodic extension at
\(N_t=720\). ``Gapped'' means no root of \(f(A,k)\) in the Brillouin zone.}
\label{tab:s-node-taxonomy}
\centering
\setlength{\tabcolsep}{4pt}
\footnotesize
  \begin{tabular}{cccl}
\hline
\(A\) & \(\mathcal D_0\) & node momenta in \([0,\pi]\) & classification\\
\hline
0 & -0.0596608 & 2.812220 & one interior node\\
0.20 & -0.0216947 & 2.785697 & one interior node\\
\(A_{\rm ep}\) & \(5.33\times10^{-17}\) & 0, 2.767170 & node enters at \(k=0\)\\
0.30 & 0.0241000 & 0.637928, 2.742530 & two interior nodes\\
0.47 & 0.1355667 & 1.944706, 2.420705 & two interior nodes\\
\(A_{\rm fold}\) & 0.1439840 & 2.215235 (double) & fold\\
0.49 & 0.1509262 & -- & gapped\\
\hline
\end{tabular}
\end{table}

At the \(N_t=720\) fold,
\((A_{\rm fold},k_{\rm fold})=(0.48102356314,2.215234543)\), the direct
values are \(|f|=7.10\times10^{-13}\),
\(\partial_kf=-2.19\times10^{-5}\), \(\partial_Af=0.2605\), and
\(\partial_k^2f=0.1019\). The nonzero transverse derivative and curvature
confirm a nondegenerate fold within the finite-difference accuracy; the
independent direct zone-edge residual is \(7.62\times10^{-13}\). Root
tracking gives \(k=2.204402\) and 2.226355 at \(A=0.48100\), and no root at
\(A=0.48103\), consistent with the independently fitted boundary.

The mechanism is not confined to the single value \(r=1\). The following
coarse local periodic-extension control uses \(N_k=81\), \(N_t=360\), the
same gap minimisation, and gapped-side fits. The determinant remains real and even to below
\(1.3\times10^{-15}\) throughout the displayed neighbourhood, while the
opening location depends on the periodic extension. This table tests persistence of
the extended closing mechanism; it does not assert that the two fixed
transport roots straddle every listed boundary.

Fit RMS values refer to the first gapped-side points above numerical resolution. The
\(r=1\) entry is a coarse local fit; the dedicated Richardson result remains
\(A_c^{(\pi)}=0.48102203640\).
\begin{center}
\small
\footnotesize
  \begin{tabular}{cccc}
\hline
\(r\) & fitted \(A_c^{(\pi)}\) & fit RMS &
\(\max_k|\operatorname{Im}\det d|\)\\
\hline
0.90 & 0.497483 & \(2.31\times10^{-6}\) & \(6.38\times10^{-16}\)\\
0.95 & 0.486177 & \(2.22\times10^{-6}\) & \(8.81\times10^{-16}\)\\
1.00 & 0.481013 & \(2.39\times10^{-6}\) & \(6.90\times10^{-16}\)\\
1.05 & 0.490598 & \(3.47\times10^{-6}\) & \(7.04\times10^{-16}\)\\
\hline
\end{tabular}
\end{center}

\subsection{Phase-detuning control}

The finite \(\pi\)-gapless interval relies on the centred chiral symmetry of
the exact-antiphase protocol. To test this dependence directly, we set
\[
\phi_1=0,\qquad \phi_2=\pi+\delta\phi,
\]
and scan 181 amplitudes over \(A\in[0.455,0.500]\) for
\(\delta\phi=0,\pm0.005,\pm0.01,\pm0.02,\pm0.05\). The direct Floquet gaps
use \((N_k^{\rm coarse},N_t)=(81,360)\). Positive and negative detunings
agree to a maximum relative difference of \(9.84\times10^{-9}\).

At nonzero detuning, the coarse amplitude curves are gapped except near a
very narrow minimum. A multi-start search seeded by the ten smallest
coarse-grid points jointly minimises the zone-edge distance in \((A,k)\),
followed by an independent adaptive momentum minimisation. The resulting
isolated closing amplitudes at \((N_k,N_t)=(321,1440)\) are
\[
\begin{array}{c|cccc}
|\delta\phi|&0.005&0.010&0.020&0.050\\
\hline
A_c&0.47914781&0.47915977&0.47920760&0.47954265
\end{array}
\]
with residual \(\Delta_\pi(A_c)\leq1.66\times10^{-10}\). Increasing the
grid from \((161,720)\) to \((321,1440)\) shifts these amplitudes by at most
\(1.14\times10^{-6}\), while \(\Delta_0(A_c)\simeq0.238\) remains open.
Thus phase detuning converts the symmetry-stabilised extended gapless
interval into an isolated zone-edge gap closing in the symmetry-broken
class-D problem; it does not remove every closing along the amplitude path.
At \(A=0.47\) and \(\delta\phi=0.005\), the determinant conjugation relation
remains accurate to \(1.07\times10^{-15}\), but
\(\max_k|\operatorname{Im}\det d|=6.45\times10^{-4}\) and the momentum-evenness
residual is \(1.29\times10^{-3}\). The closing condition therefore becomes
two real equations, consistent with the observed collapse from an interval
to isolated points.

At the frozen lower response amplitude, the finest-grid \(\pi\) gap changes
from \(2.67\times10^{-10}\) at \(\delta\phi=0\) to
\(6.29\times10^{-5},1.26\times10^{-4},2.52\times10^{-4}\), and
\(6.36\times10^{-4}\) at the four positive detunings. At the upper response
amplitude it remains open, decreasing only from \(1.700\times10^{-3}\) to
\(1.628\times10^{-3}\). We do not evaluate BDI windings in this
symmetry-broken control. The response-crossing amplitudes are frozen at their
exact-antiphase amplitudes and are not retracked after phase detuning.

\begin{figure}[!htbp]
  \centering
  \includegraphics[width=\linewidth]{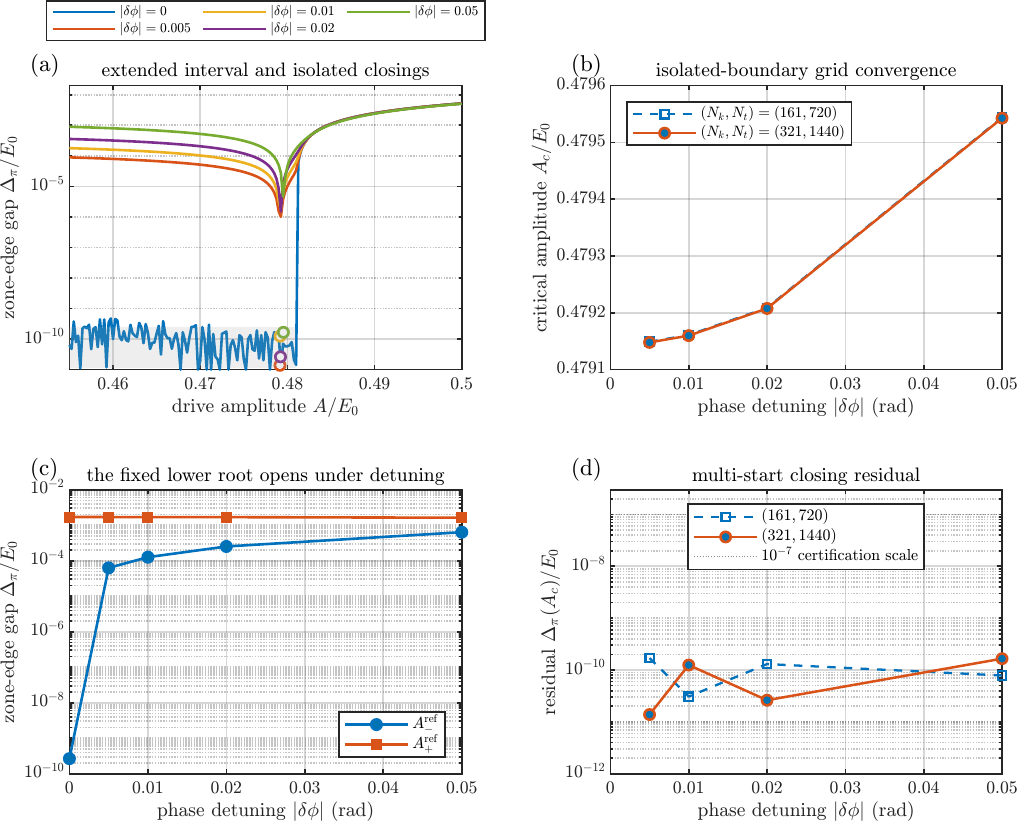}
  \caption{Phase-detuning control for the specified $r=1$ periodic extension.
  (a) Direct zone-edge gaps along the amplitude path, averaged over
  \(\pm\delta\phi\); open circles mark the independently refined isolated
  closings. The legend directly above panel (a) gives the phase-detuning
  magnitude for these curves only. At exact antiphase, the gap remains at the numerical floor over
  an extended interval. (b) Isolated closing amplitudes at two momentum--time
  resolutions. (c) Zone-edge gaps at the two frozen response amplitudes: the
  lower-crossing gap opens immediately under detuning, while the upper crossing
  remains gapped. (d) Multi-start closing residuals at the refined critical
  amplitudes. Chiral BDI labels are not assigned for
  \(\delta\phi\neq0\).}
  \label{fig:s-phase-detuning}
\end{figure}

\begin{figure}[!htbp]
  \centering
  \includegraphics[width=0.82\linewidth]{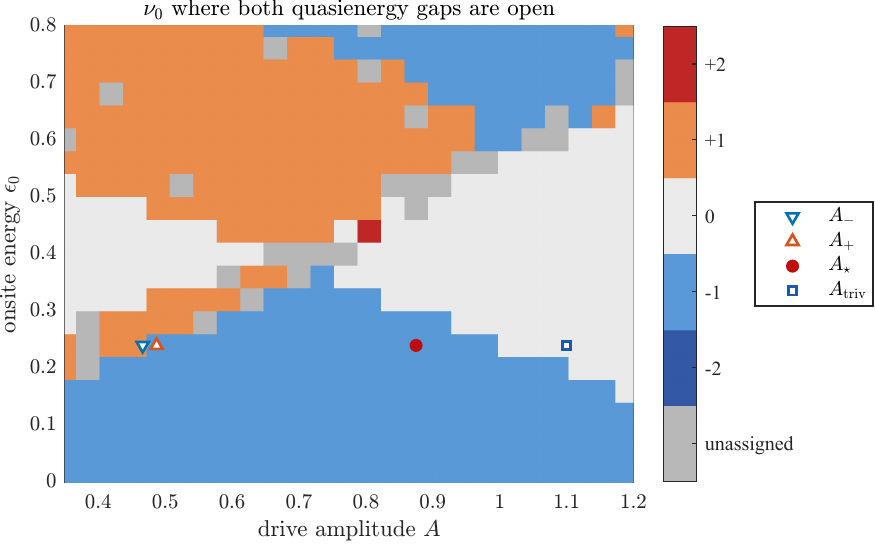}
  \caption{Map of \(\nu_0\) near the main parameter path, restricted to points
  with both quasienergy gaps open. The overview uses 41 onsite energies, 41 amplitudes,
  \(N_k=121\), and \(N_t=180\), without local refinement. Pixels for which either
  Floquet gap is below the common \(2\times10^{-4}\) labelling threshold are grey and
  unassigned. Markers locate \(A_-\), \(A_+\), the topological reference,
  and the trivial control on the same parameter path; the two nearly
  coincident gap-boundary controls are omitted to keep the marker cluster
  legible.}
\label{fig:s-local-topology}
\end{figure}

Figures~\ref{fig:s-phase-detuning} and \ref{fig:s-local-topology} display,
respectively, the symmetry-breaking control and the local two-gap
topology map.

At exact antiphase, repeating the calculation at the final response amplitudes
\(A_-=0.46642009397\) and \(A_+=0.48714455412\) gives a lower-crossing
direct gap in \([2.73\times10^{-12},6.99\times10^{-10}]\) and an independent
\(U+\mathbb I\) residual in
\([1.25\times10^{-10},5.38\times10^{-10}]\), over
\(N_t=180\)--2880 and \(N_k=81\)--321. At the upper crossing the direct gap
changes from \(1.6933\times10^{-3}\) at \(N_t=180\) to
\(1.7001\times10^{-3}\) at \(N_t=2880\), with no displayed
\(N_k\) dependence. At the resolution used for
table~\ref{tab:s-continuous-bridge},
\((N_t,N_k)=(1440,321)\), the direct gap and independent residual are
\(1.70000695\times10^{-3}\) and \(1.70000379\times10^{-3}\), respectively,
so both round to \(1.7000\times10^{-3}\). Across key points the maximum
unitarity error is
\(2.968\times10^{-14}\), maximum chiral residual
\(6.057\times10^{-15}\), and maximum integer error
\(2.220\times10^{-16}\).

\subsection{Sensitivity to the periodic-extension prescription}

The open double dot does not uniquely determine intercell couplings. To
test this modelling choice, we scale both intercell ECT and CAR bonds by a
common factor \(r\), leaving the intracell double-dot Hamiltonian and hence
the two transport crossings unchanged. The periodic extension used in the main
text corresponds to \(r=1\). Table~\ref{tab:s-extension-sensitivity} reports the bulk gaps at
the two frozen crossings. A coarse boundary search used spacing 0.002 over
\(A\in[0.42,0.54]\); when no opening was found, the search was extended
with spacing 0.004 through \(A=0.798\).

\begin{table}[htbp]
\caption{Sensitivity of the crossing-centred zone-edge status to the common
intercell-bond scale \(r\). The zero gap remains open at all listed crossing
points, and \(\nu_0=-1\) at both crossings for every \(r\).}
\label{tab:s-extension-sensitivity}
\centering
\setlength{\tabcolsep}{4pt}
\footnotesize
  \begin{tabular}{cccccc}
\hline
\(r\) & \(\Delta_\pi(A_-)\) & \(\Delta_\pi(A_+)\) &
\(\nu_0(A_-)\) & \(\nu_0(A_+)\) & opening status\\
\hline
0.8 & \(5.48\times10^{-11}\) & \(2.23\times10^{-10}\) & -1 & -1 & \(A_c\simeq0.52785>A_+\)\\
1.0 & \(2.67\times10^{-10}\) & \(1.700\times10^{-3}\) & -1 & -1 & \(A_-<A_c<A_+\)\\
1.2 & \(2.21\times10^{-10}\) & \(1.54\times10^{-9}\) & -1 & -1 & no opening through 0.798\\
\hline
\end{tabular}
\end{table}

For \(r=0.8\), the fitted zone-edge opening occurs near \(A=0.52785\),
above both crossings. For \(r=1\), the high-resolution value is
\(A_c^{(\pi)}=0.481022036\) and lies between them. For \(r=1.2\), no
zone-edge opening is found through \(A=0.798\). The placement of the opening
between the two crossings is therefore a property of the specified \(r=1\)
periodic extension, not a robust property of all periodic extensions of the
open double dot.

\begin{figure}[!htbp]
  \centering
  \includegraphics[width=0.82\linewidth]{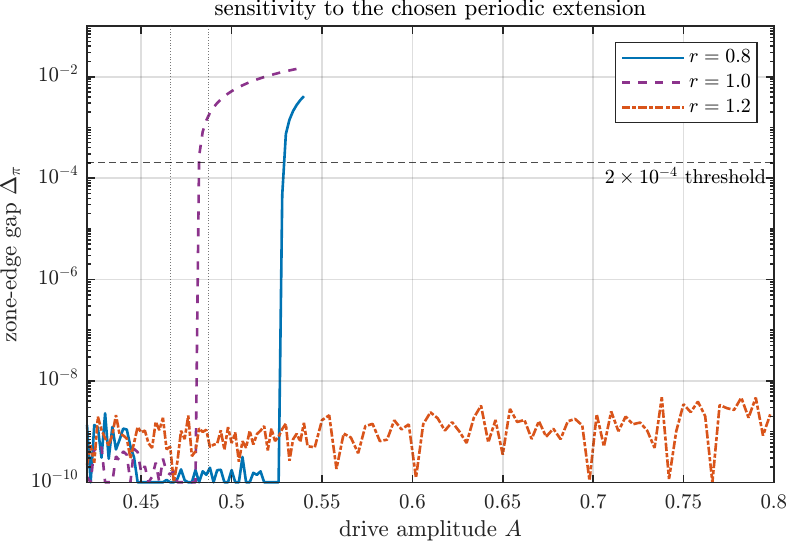}
  \caption{Zone-edge gaps for three periodic extensions. Vertical lines mark
  the two frozen response crossings and the horizontal dashed line the common
  \(2\times10^{-4}\) threshold. Only the specified \(r=1\) periodic extension has a
  gap-opening boundary between the crossings.}
\label{fig:s-extension-sensitivity}
\end{figure}
Figure~\ref{fig:s-extension-sensitivity} shows explicitly how the bulk result
depends on the choice of periodic extension.

\subsection{Finite chains at both response crossings}

\begin{table}[htbp]
\caption{Finite-chain zero-mode diagnostics at the two frozen
high-resolution response-crossing amplitudes,
using Sambe margin 16. The spread is the maximum minus minimum splitting
over margins 8, 12, and 16. Raw splittings below the conservative
\(2\times10^{-12}\) floor are retained only as reproducibility outputs and
are not interpreted as numerically distinguishable energies.}
\label{tab:s-bridge-chain}
\centering
\footnotesize
  \begin{tabular}{lrrrrrrr}
\hline
point & \(N\) & splitting & spread & isolation & outer weight & separation & residual\\
\hline
lower & 12 & \(1.97017\times10^{-5}\) & 0 & 0.2639 & 0.8689 & 0.9743 & \(1.3\times10^{-17}\)\\
lower & 16 & \(1.09186\times10^{-6}\) & 0 & 0.2551 & 0.8689 & 0.9812 & \(8.2\times10^{-18}\)\\
lower & 24 & \(2.28029\times10^{-9}\) & \(1.1\times10^{-16}\) & 0.2487 & 0.8689 & 0.9877 & \(8.9\times10^{-18}\)\\
lower & 32 & \(5.21005\times10^{-12}\) & \(2.2\times10^{-13}\) & 0.2464 & 0.8689 & 0.9909 & \(4.9\times10^{-17}\)\\
lower & 48 & \(4.4\times10^{-16}\) & \(1.34\times10^{-12}\) & 0.2448 & 0.8689 & 0.9940 & \(2.9\times10^{-15}\)\\
lower & 64 & \(2.2\times10^{-16}\) & \(1.35\times10^{-12}\) & 0.2442 & 0.8689 & 0.9955 & \(3.8\times10^{-15}\)\\
upper & 12 & \(2.91426\times10^{-5}\) & 0 & 0.2559 & 0.8633 & 0.9731 & \(1.1\times10^{-16}\)\\
upper & 16 & \(1.66035\times10^{-6}\) & 0 & 0.2468 & 0.8633 & 0.9802 & \(1.0\times10^{-16}\)\\
upper & 24 & \(4.39289\times10^{-9}\) & 0 & 0.2403 & 0.8633 & 0.9871 & \(9.9\times10^{-17}\)\\
upper & 32 & \(1.21110\times10^{-11}\) & 0 & 0.2380 & 0.8633 & 0.9904 & \(5.5\times10^{-15}\)\\
upper & 48 & \(1.1\times10^{-16}\) & \(1.1\times10^{-16}\) & 0.2363 & 0.8633 & 0.9937 & \(5.3\times10^{-18}\)\\
upper & 64 & \(1.7\times10^{-15}\) & \(1.7\times10^{-15}\) & 0.2358 & 0.8633 & 0.9953 & \(1.0\times10^{-14}\)\\
\hline
\end{tabular}
\end{table}

Table~\ref{tab:s-bridge-chain} reports the full margin-resolved finite-chain
calculation. The largest splitting spread over the three Sambe margins is
\(1.35\times10^{-12}\); together with eigenpair backward errors no larger
than \(1.01\times10^{-14}\), this motivates a common
\(2\times10^{-12}\) numerical resolution floor.
The \(N=48\) and 64 splittings at both crossings are below that floor, whereas
the isolation, outer weight, and separation remain stable. Near
\(\omega/2\), the lower point has irregular spacings consistent with the
gapless bulk continuum; those levels are not labelled as isolated edge
states.
At \(N=64\), the closest upper-crossing level to the Floquet-zone edge is
\(1.37\times10^{-3}\) from \(\omega/2\), compared with the periodic bulk gap
\(1.70\times10^{-3}\); the corresponding lower-crossing levels form the
irregular gapless continuum just described.

\section{Finite-size fit and trivial-point control}
\label{sec:s5}

At the fully gapped topological reference \(A=0.875\), the splitting is fitted over
\(N=12,16,24,32,48,64\) to
\[
\delta E(N)=C\exp(-N/\xi_{\rm eff}).
\]
Ordinary least squares in \(\log\delta E\) gives
\[
C=0.18606043,\qquad
\xi_{\rm eff}=5.0097223,\qquad
R^2_{\log}=0.9999968124.
\]
The Student-\(t\) 95\% regression-only interval is
\(\xi_{\rm eff}\in[4.9973364,5.0221697]\).  It quantifies scatter around
this selected log-linear fit and excludes model, Floquet-truncation, and
fit-window systematics. The six fitted points are listed in
table~\ref{tab:s-fit}.

\begin{table}[htbp]
  \caption{Six points entering the exponential splitting fit.}
  \label{tab:s-fit}
  \centering
  \footnotesize
  \begin{tabular}{rcc}
    \hline
    \(N\) & observed \(\delta E\) & fitted \(\delta E\) \\
    \hline
    12 & \(1.71642017\times10^{-2}\) & \(1.69578208\times10^{-2}\) \\
    16 & \(7.60370523\times10^{-3}\) & \(7.63147909\times10^{-3}\) \\
    24 & \(1.53465941\times10^{-3}\) & \(1.54556072\times10^{-3}\) \\
    32 & \(3.11418927\times10^{-4}\) & \(3.13013758\times10^{-4}\) \\
    48 & \(1.28326510\times10^{-5}\) & \(1.28386138\times10^{-5}\) \\
    64 & \(5.28806710\times10^{-7}\) & \(5.26590284\times10^{-7}\) \\
    \hline
  \end{tabular}
\end{table}

The control \(A=1.10\) on the same parameter path is fully gapped with
\((\Delta_0,\Delta_\pi)=(0.046083,0.055851)\) and
\((\nu_0,\nu_\pi)=(0,0)\). At \(N=8\), its two modes closest to zero have
\(\delta E=0.1578681\), isolation \(\Delta_{\rm iso}=0.0955954\),
outermost-site weight 0.318631, and projected-position separation 0.456503.
At \(N=12\), the corresponding splitting, weight, and separation are
0.132416, 0.186882, and 0.367489. At \(N=64\), they are 0.095244,
0.005789, and 0.100688. In contrast, the topological reference at \(N=64\) has
\(\Delta_{\rm iso}=0.062817\), outermost-site weight 0.512529, and
separation 0.955418. We therefore do not identify the two closest-to-zero
states at the trivial control as a Majorana pair.

\section{Disorder ensemble and excitation isolation}
\label{sec:s6}

Independent onsite disorder is sampled from
\(\delta\epsilon_j\sim\mathcal N(0,W_{\rm dis}^2)\). For each nonzero
\(W_{\rm dis}\), we evaluate 100 independent realisations generated from the
fixed random seed 17276; the \(W_{\rm dis}=0\) entries are deterministic clean
values.  Tables~\ref{tab:s-disorder-energy} and
\ref{tab:s-disorder-space} give the median and 16--84 percentile range for
\(N=32\).  The isolation-gap closure threshold is \(10^{-4}\), and no
realisation closes the isolation gap for any reported \(W_{\rm dis}\le0.15\).

\begin{table}[htbp]
  \caption{Disorder evolution of splitting and isolation at \(N=32\).
  Parentheses contain the 16--84 percentile interval.}
  \label{tab:s-disorder-energy}
  \centering
  \footnotesize
  \begin{tabular}{ccc}
    \hline
    \(W_{\rm dis}\) & \(\delta E\) & \(\Delta_{\rm iso}\) \\
    \hline
    0 & \(3.1142\times10^{-4}\) & 0.06953 \\
    0.01 & \(3.1172\times10^{-4}\;(2.7172,3.4816)\times10^{-4}\) &
    \(0.06930\;(0.06745,0.07118)\) \\
    0.02 & \(3.1849\times10^{-4}\;(2.4321,4.0306)\times10^{-4}\) &
    \(0.06839\;(0.06454,0.07245)\) \\
    0.035 & \(3.1198\times10^{-4}\;(1.9502,5.3681)\times10^{-4}\) &
    \(0.06605\;(0.05909,0.07324)\) \\
    0.05 & \(2.9942\times10^{-4}\;(1.3482,6.3205)\times10^{-4}\) &
    \(0.06437\;(0.05298,0.07460)\) \\
    0.075 & \(3.0668\times10^{-4}\;(0.8753,8.3443)\times10^{-4}\) &
    \(0.06088\;(0.04322,0.07588)\) \\
    0.10 & \(2.8600\times10^{-4}\;(0.3909,14.8533)\times10^{-4}\) &
    \(0.05128\;(0.03459,0.07302)\) \\
    0.15 & \(4.0484\times10^{-4}\;(0.2349,20.9212)\times10^{-4}\) &
    \(0.03514\;(0.02153,0.06423)\) \\
    \hline
  \end{tabular}
\end{table}

\begin{table}[htbp]
  \caption{Disorder evolution of outermost-site weight and
  projected-position separation at \(N=32\).}
  \label{tab:s-disorder-space}
  \centering
  \footnotesize
  \begin{tabular}{ccc}
    \hline
    \(W_{\rm dis}\) & \(W_{\rm out}\) & \(D_{\rm sep}\) \\
    \hline
    0 & 0.5125 & 0.9094 \\
    0.01 & \(0.5120\;(0.4975,0.5265)\) & \(0.9095\;(0.9039,0.9139)\) \\
    0.02 & \(0.5091\;(0.4755,0.5398)\) & \(0.9059\;(0.8986,0.9170)\) \\
    0.035 & \(0.5112\;(0.4546,0.5565)\) & \(0.9082\;(0.8833,0.9208)\) \\
    0.05 & \(0.5006\;(0.4152,0.5957)\) & \(0.9077\;(0.8672,0.9279)\) \\
    0.075 & \(0.5018\;(0.3879,0.5948)\) & \(0.8977\;(0.8391,0.9317)\) \\
    0.10 & \(0.4769\;(0.3564,0.5953)\) & \(0.8871\;(0.7961,0.9305)\) \\
    0.15 & \(0.4033\;(0.1745,0.6146)\) & \(0.8236\;(0.5966,0.9369)\) \\
    \hline
  \end{tabular}
\end{table}

\begin{figure}[!htbp]
  \centering
  \includegraphics[width=\linewidth]{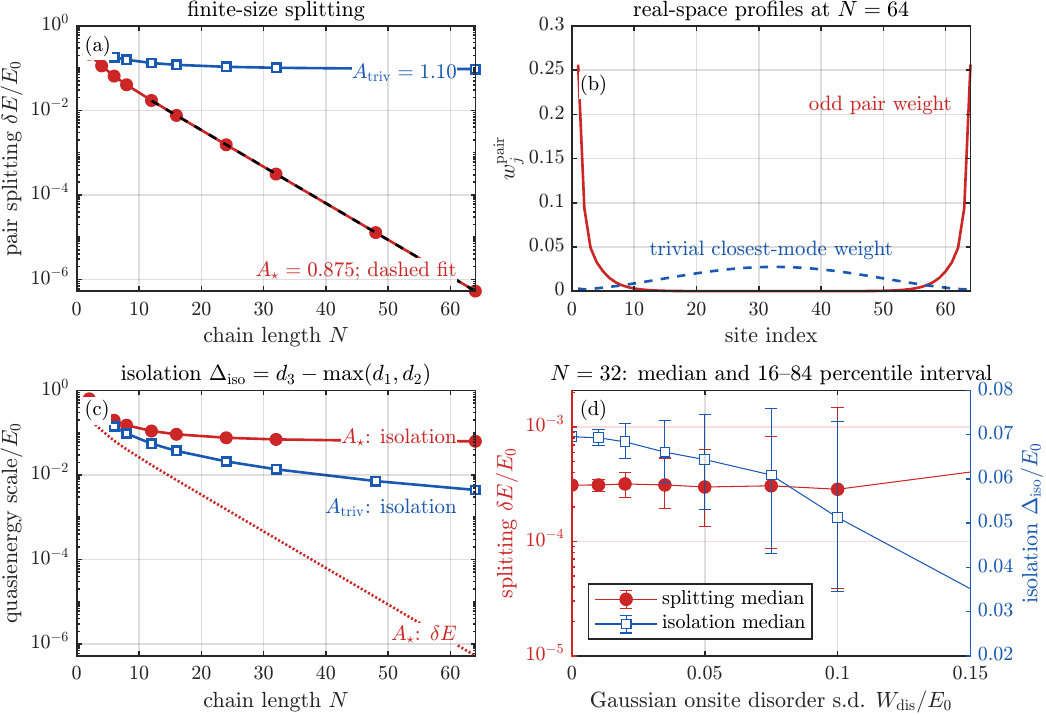}
  \caption{Topological-reference, trivial-point, and disorder controls.
  (a) Finite-size zero-pair splitting at \(A_\star=0.875\), its exponential
  fit, and the two closest-to-zero levels at \(A_{\rm triv}=1.10\).
  (b) Replica-summed \(N=64\) pair weights; the trivial curves are not
  identified as a Majorana pair. (c) Isolation and splitting on logarithmic
  scales. (d) At \(N=32\), red/left and blue/right show the splitting and
  isolation medians; bars span the 16--84 percentile interval over 100
  realisations per nonzero \(W_{\rm dis}\). The red left axis is logarithmic,
  whereas the blue right axis is linear.}
\label{fig:s-bulk-edge-controls}
\end{figure}
Figure~\ref{fig:s-bulk-edge-controls} collects the corresponding topological,
trivial, and disorder controls.

\section{Current-formula and reflection checks}
\label{sec:s7}

\subsection{Comparison with the Meir--Wingreen current}

The channel decomposition is compared with a separately evaluated
Meir--Wingreen expression in a deliberately asymmetric three-dot test:
\[
\begin{gathered}
\boldsymbol{\epsilon}=(0.5,-0.2,-0.3),\qquad
\boldsymbol A=(0.5,0.3,0.2),\\
\boldsymbol\phi=(0,2.1,\pi),\qquad
\omega=1.43,\qquad \varepsilon=0.17,\\
\boldsymbol t_c=(0.4,0.35),\qquad
\boldsymbol\gamma_S=(0.6e^{0.7i},0.5e^{-0.3i}),\\
(\Gamma_L,\Gamma_R)=(0.3,0.7),\qquad
(\mu_L,\mu_R)=(0.5,-0.5),\qquad
\beta_L=\beta_R=100,
\end{gathered}
\]
with \(N_F=32\). The comparison metric is
\[
r_{\rm MW}=
\frac{\lVert\boldsymbol I_{\rm dec}-\boldsymbol I_{\rm MW}\rVert_\infty}
{\max(\lVert\boldsymbol I_{\rm MW}\rVert_\infty,\epsilon_{\rm mach})}
=1.038190\times10^{-15}.
\]

The stored-weight implementation is tested on the same three-dot Floquet
operator for
\[
(\mu_L,\mu_R)\in\{(0.5,-0.5),(-0.3,0.9),(0,0)\}.
\]
The numerator is the largest absolute difference between the stored-weight
and direct evaluations over the total, LAR, CAR, ECT, and reflection
components and over all three chemical-potential pairs. The denominator is
the largest direct total-current magnitude over the same set. This gives
\[
r_{\rm W}=1.015343\times10^{-15}.
\]

\subsection{Static and representative reflection controls}

Setting all drive amplitudes to zero in the three-dot interface geometry
gives a reflection ratio of exactly zero. The representative driven
reflection control is instead a symmetric antiphase double dot with
\[
\begin{gathered}
\boldsymbol\epsilon=(0.5,-0.3),\qquad
\boldsymbol A=(0.5,0.5),\qquad
\boldsymbol\phi=(0,\pi),\\
\omega=1.43,\qquad t_c=0.4,\qquad \gamma_S=0.6,\qquad
N_F=32,\\
\Gamma_L=\Gamma_R=0.3,\qquad
(\mu_L,\mu_R)=(0.5,-0.5),\qquad
\beta_L=\beta_R=100,
\end{gathered}
\]
evaluated at \(\varepsilon=0.31\). The code-level ratio is
\[
r_{\rm REF}=
\frac{\max_a|I_a^{\rm REF}(\varepsilon)|}
{\max(\max_a|I_a(\varepsilon)|,\epsilon_{\rm mach})}
=6.165539\times10^{-16}.
\]

\subsection{Equal-coupling antiphase sweep}

The broader parameter sweep uses
\[
\begin{aligned}
\epsilon_0&\in\{0,0.24\},&
\omega&\in\{1.1,1.6,2.4\},\\
\Gamma_N&\in\{0.10,0.20,0.30\},&
A&\in\{0.36,0.48715,0.875,1.36\},\\
\varepsilon/\omega&\in\{-0.25,0,0.25\}.
\end{aligned}
\]
Every case has \(t_c=0.5\), \(\gamma_S=0.35\),
\(\boldsymbol\phi=(0,\pi)\), \(N_F=30\),
\((\mu_L,\mu_R)=(0.3,-0.3)\), and
\(\beta_L=\beta_R=100\). The Cartesian product contains 216 cases.

For each case, the absolute reflection diagnostic is
\(\max_a|I_a^{\rm REF}|\), while its pointwise scale is
\[
s=\max\!\left(
\max_a|I_a|,\max_a|I_{a,\rm dec}|,\epsilon_{\rm mach}
\right).
\]
The maximum absolute reflection density is
\(2.486900\times10^{-16}\). Dividing this maximum by the largest \(s\)
anywhere in the sweep gives the globally normalised value
\(2.641381\times10^{-16}\).

The largest pointwise ratio, \(1.866978\times10^{-3}\), occurs at
\[
(\epsilon_0,\omega,\Gamma_N,A,\varepsilon/\omega)
=(0.24,2.4,0.30,0.875,-0.25),
\]
where \(s=1.070394\times10^{-14}\). It is therefore a
near-zero-denominator diagnostic rather than evidence of a large reflection
current. The reflection term is retained explicitly in all calculations;
no cancellation is assumed for a generic driven geometry.

\section{Finite-parent-gap Hermitian subgap control}
\label{sec:s8}

The finite-parent-gap check replaces the constant anomalous coupling by the
energy-dependent Hermitian subgap kernel
\[
g_{\Delta}(E)=
\operatorname{Re}\frac{\Delta_{\rm SC}}
{\sqrt{\Delta_{\rm SC}^2-(E+i\eta)^2}},
\]
evaluated at every retained Floquet energy \(E=\varepsilon+n\omega\).
We use \(\eta=10^{-6}\Delta_{\rm SC}\) and the principal complex square-root
branch; the \(E+i\eta\) prescription selects the retarded continuation. This
control retains only the Hermitian real part of the kernel. At finite
\(\eta\), its above-gap real part is small rather than identically zero, but
the dissipative superconducting continuum, quasiparticle refill, and a
consistent retarded/lesser Keldysh self-energy are omitted. The construction
tests only the large-gap recovery of the retained anomalous kernel; it is not a robustness bound for complete finite-gap nonequilibrium transport.

For retained energies below the parent gap,
\[
\frac{\Delta_{\rm SC}}
{\sqrt{\Delta_{\rm SC}^2-E^2}}
=1+\frac{E^2}{2\Delta_{\rm SC}^2}
+\mathcal O(\Delta_{\rm SC}^{-4}).
\]
The asymptotic test keeps all sampled sideband energies below the smallest
tested gap.  It compares the finite-gap operator with the infinite-gap
effective operator using the maximum relative Frobenius error over three
quasienergies, and compares conductance matrices on identical interpolation
and integration grids.

Explicitly, the asymptotic test uses
\(\epsilon_1=\epsilon_2=0\), \(t_c=0.5\), \(\gamma_S=0.35\),
\(A=0.77372984\), \((\phi_1,\phi_2)=(0,\pi)\), \(\omega=1.6\),
\(N_F=12\), \(M=41\), \(\Gamma_L=\Gamma_R=0.2\), and \(\beta=40\).
This deliberately small, fixed window is a dedicated asymptotic regression
choice that keeps every sampled sideband below the smallest parent gap; it is
not selected by the automatic cutoff in
equation~\eqref{eq:s-auto-sambe}.
The operator error is
\(\max_{\varepsilon\in\{-0.31,0,0.27\}}
\|\mathcal Q_\Delta(\varepsilon)-\mathcal Q_\infty\|_F/
\|\mathcal Q_\infty\|_F\).
The transport error is the relative Frobenius norm of the conductance
matrix sampled at \(\mu=(-1,0,1)\omega\), with \(M_{\rm fine}=1601\). The
resulting asymptotic errors are listed in table~\ref{tab:s-finite-gap}.

\begin{table}[htbp]
  \caption{Large-\(\Delta_{\rm SC}\) recovery errors.}
  \label{tab:s-finite-gap}
  \centering
  \footnotesize
  \begin{tabular}{rcc}
    \hline
    \(\Delta_{\rm SC}\) & operator relative error &
    transport relative error \\
    \hline
    20 & \(3.912131\times10^{-3}\) & \(9.122816\times10^{-4}\) \\
    40 & \(8.687405\times10^{-4}\) & \(2.266042\times10^{-4}\) \\
    80 & \(2.115310\times10^{-4}\) & \(5.656040\times10^{-5}\) \\
    160 & \(5.254408\times10^{-5}\) & \(1.413445\times10^{-5}\) \\
    \hline
  \end{tabular}
\end{table}

\begin{figure}[htbp]
  \centering
  \includegraphics[width=\linewidth]{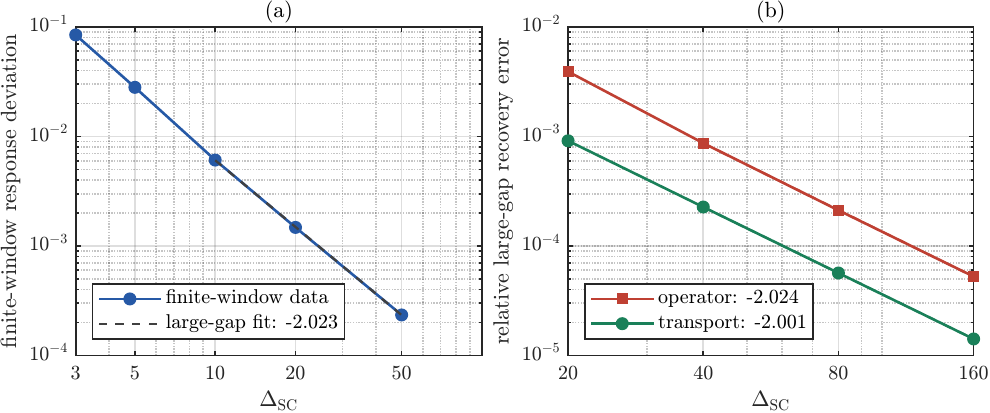}
  \caption{Finite-parent-gap recovery. (a) Finite-window response
  deviation. (b) Operator and conductance-matrix relative errors in the
  controlled subgap asymptotic test. Dashed lines are fits to the last three
  points; the legend reports their log--log slopes.}
  \label{fig:s-finite-gap}
\end{figure}

Fits to the last three points give slopes \(-2.024\) for the operator and
\(-2.001\) for transport, consistent with the
\(\Delta_{\rm SC}^{-2}\) correction.  A separate finite-window response
comparison gives deviations \(8.45341\times10^{-2}\),
\(2.80834\times10^{-2}\), \(6.08477\times10^{-3}\),
\(1.47604\times10^{-3}\), and \(2.34138\times10^{-4}\) for
\(\Delta_{\rm SC}=3,5,10,20,50\), respectively.  Both sequences are shown
in figure~\ref{fig:s-finite-gap}.

This separate finite-window comparison uses
\(A\in[0.68,0.88]\) at 25 equally spaced points,
\(\epsilon_1=\epsilon_2=0\), \(t_c=0.5\), \(\gamma_S=0.35\),
\((\phi_1,\phi_2)=(0,\pi)\), \(\omega=1.6\),
\(\Gamma_L=\Gamma_R=0.2\), \(\beta=100\), \(M=201\), sidebands
\(m=-6,\ldots,6\), and automatic Sambe truncation with margin 12. This is the
asymmetric two-terminal protocol defined in the main text: the left lead is
biased, the right lead is grounded, and the left-current derivative is
summed at zero quasienergy. The reported deviation is
\(\max_A|\pi S_{\rm asym}^{(0)}(\Delta_{\rm SC},A)-
\pi S_{\rm asym}^{(0)}(\infty,A)|\).

These tests establish recovery of the inherited low-energy approximation
as \(\Delta_{\rm SC}\) increases.  They do not promote the Hermitian
subgap control to a full nonequilibrium finite-gap lead calculation.

\section{Ideal-plateau and order-of-limits checks}
\label{sec:s9}

This section gives the numerical details behind
figure~2 of the main text.  It uses the symbol \(\eta_{\rm R}\) for the
positive retarded regulator, to distinguish it from the sector offset
\(\eta=0,1/2\) in the sector-sum definition of the main text.

\subsection{Direct zero-temperature contact-block evaluation}

At zero temperature, the derivative kernels collapse onto the folded
quasienergy \(\varepsilon=0\).  For an integer probe bias
\(\mu=m\omega\), the electron kernel selects Floquet index \(n=m\)
and the hole kernel selects \(n=-m\).  The sideband-resolved
single-terminal conductance can therefore be evaluated without an energy
quadrature.  Writing \(\mathcal Q_{\rm eff}=\mathcal Q+\Sigma^r\), only the
contacted particle and hole columns of
\[
[(i\eta_{\rm R})\mathbb I-Q_{\rm eff}]^{-1}
\]
are required.  The implementation solves these selected sparse linear
systems rather than forming the full inverse.  The lead self-energy
\(-i\Gamma/2\) acts only on the contacted particle and hole blocks, whereas
\(i\eta_{\rm R}\) shifts every retained site--Nambu--Sambe block.

For completeness, let \(G_{ee}\) and \(G_{eh}\) denote the two
\(N_F\times N_F\) contact blocks of this inverse, with row and column
Floquet indices.  The implementation forms
\begin{align}
r_n^u&=\Gamma^2\sum_j|[G_{ee}]_{nj}|^2,&
r_n^v&=\Gamma^2\sum_j|[G_{ee}]_{jn}|^2,\\
a_n^u&=\Gamma^2\sum_j|[G_{eh}]_{nj}|^2,&
a_n^v&=\Gamma^2\sum_j|[G_{eh}]_{jn}|^2.
\end{align}
For probe bias \(\mu=m\omega\), the direct zero-temperature expression is
\begin{equation}
\mathcal G_m^{(0)}=
\frac{a_m^u+r_m^u-r_m^v+a_{-m}^v}{2\pi},
\qquad
S^{(0)}=\sum_{m=-m_{\max}}^{m_{\max}}\mathcal G_m^{(0)}.
\label{eq:s-zero-temperature-direct}
\end{equation}
It is the \(T\to0\) evaluation of the derivative kernels in appendix A of
the main text, not a separate transport convention.

For two independent driven test cases, the selected-column weights agree
with the original dense inverse to relative errors
\(4.76\times10^{-16}\) and \(1.80\times10^{-15}\).  The direct
zero-temperature sideband formula agrees with a dense-weight extraction to
\(1.82\times10^{-16}\), and the complete-window reflection redistribution
sums to \(1.08\times10^{-19}\).  With the undriven parameters fixed at the
static sweet point,
\(N=8\), \(\Gamma=0.20\), and \(\eta_{\rm R}=10^{-8}\), the
normalisation check gives \(\pi S^{(0)}=1.0031893\).  The small excess is
the retained nonresonant background at finite linewidth rather than a
normalisation-factor ambiguity.

For the projected two-Majorana convention used in the main text, let
\(\lvert L\rangle,\lvert R\rangle\) be the position-resolved,
particle--hole-self-conjugate basis. The closed-system projection is
\[
H_M=\begin{pmatrix}0&-i\varepsilon_M\\
i\varepsilon_M&0\end{pmatrix}.
\]
Its poles are \(\pm\varepsilon_M\). The finite-chain quantity reported
elsewhere is instead their full separation,
\[
\delta E=d_1+d_2=2\varepsilon_M.
\]
Let \(P_c\) project onto both Nambu components and every Sambe replica at
the left endpoint. The normal-lead self-energy is
\(-i\Gamma P_c/2\), and hence
\[
w_L=\langle L\rvert P_c\lvert L\rangle,\qquad
\Gamma_M=\frac{\Gamma w_L}{2}.
\]
When the remote-mode and off-diagonal contact projections are neglected,
the zero-bias inverse is
\[
[G_M^r(0)]^{-1}=
\begin{pmatrix}
i(\eta_{\rm R}+\Gamma_M)&i\varepsilon_M\\
-i\varepsilon_M&i\eta_{\rm R}
\end{pmatrix}.
\]
Direct inversion gives the projected response
\[
\pi S_{\rm 2M}^{(0)}
\simeq
\Gamma_M^2\left|[G_M^r(0)]_{LL}\right|^2
=
\left[
\frac{\eta_{\rm R}\Gamma_M}
{\varepsilon_M^2+\eta_{\rm R}^2+\eta_{\rm R}\Gamma_M}
\right]^2.
\]
The isolated-resonance order of limits is therefore
\[
\frac{\varepsilon_M^2(N)}{\Gamma_M}\ll\eta_{\rm R}\ll\Gamma_M,
\qquad
\max(\eta_{\rm R},\Gamma_M)\ll
\Delta_0,\Delta_{\rm iso}^{(0)}.
\]
The independent \(\pi\) gap is not required for this zero-quasienergy response.

At \(N=64\) and \(A=0.875\), direct projection gives
\[
\varepsilon_M=2.64403355\times10^{-7},\quad
w_L=0.512529482,\quad
\Gamma_M=5.12529482\times10^{-3}.
\]
The remote-to-left diagonal contact-weight ratio is
\(5.224\times10^{-13}\), and the off-diagonal-to-left ratio is
\(2.351\times10^{-23}\). The projected Hamiltonian gives
\(\lvert[H_M]_{LR}\rvert=2.64403355\times10^{-7}\), agreeing with
\(\delta E/2\) to relative error \(3.50\times10^{-10}\). Thus
\[
\frac{\varepsilon_M^2}{\Gamma_M}
=\frac{\delta E^2}{2\Gamma w_L}
=1.36400220\times10^{-11}.
\]
The bare-linewidth shorthand \(\delta E^2/\Gamma=1.39818268\times10^{-11}\)
is close only because \(w_L\simeq1/2\); it is not the defining convention.
At fixed \(\eta_{\rm R}=10^{-6}\), the length sequence is given in
table~\ref{tab:s-ordered-limit}.

\begin{table}[htbp]
  \caption{Finite-length recovery at \(A=0.875\),
  \(\Gamma=0.02\), \(\eta_{\rm R}=10^{-6}\), \(N_F=38\), and
  \(|m|\leq10\).}
  \label{tab:s-ordered-limit}
  \centering
  \footnotesize
  \begin{tabular}{rccc}
    \hline
    \(N\) & \(\delta E\) & \(\varepsilon_M^2/\Gamma_M\) & \(\pi S^{(0)}\) \\
    \hline
    24 & \(1.5347\times10^{-3}\) & \(1.1480\times10^{-4}\) & 0.000500038 \\
    32 & \(3.1142\times10^{-4}\) & \(4.7304\times10^{-6}\) & 0.030773252 \\
    48 & \(1.2833\times10^{-5}\) & \(8.0326\times10^{-9}\) & 0.983756549 \\
    64 & \(5.2881\times10^{-7}\) & \(1.3640\times10^{-11}\) & 0.999601481 \\
    \hline
  \end{tabular}
\end{table}

At \(N=64\), the regulator sequence
\(\eta_{\rm R}=10^{-8},10^{-7},10^{-6},3\times10^{-6}\) gives
\[
\pi S^{(0)}=
(0.9972913,0.9997071,0.9996015,0.9988399).
\]
The extended small-regulator check gives
\(\pi S^{(0)}=(0.7742864,0.9972913,0.9996015)\) at
\(\eta_{\rm R}=(10^{-10},10^{-8},10^{-6})\). The projected two-Majorana
expression predicts \((0.7743501,0.9972737,0.9995826)\); the differences
are \((-6.37\times10^{-5},1.76\times10^{-5},1.89\times10^{-5})\).
Thus the small-\(\eta_{\rm R}\) crossover is controlled by
\(\varepsilon_M^2/\Gamma_M=1.3640\times10^{-11}\). Larger regulators also
sample the retained nonresonant background.  Over the full amplitude scan,
the maximum three-regulator spread is 0.7520 because the finite-size plateau
edge moves; restricted to \(A\leq0.8\), it is
\(8.93\times10^{-4}\).  Increasing \(N_F\) from 38 to 46 changes the
selected sum by \(2.22\times10^{-16}\); enlarging \(|m|\leq8\) to 12
changes it by \(1.71\times10^{-11}\).

\subsection{High-resolution amplitude and length scans}

The sweet-point family uses
\[
(\epsilon_0,t_c,\gamma_S,\omega)=(0,0.5,0.5,1.6),
\]
and the main parameter family uses
\[
(\epsilon_0,t_c,\gamma_S,\omega)=(0.24,0.5,0.35,1.6).
\]
Both have an alternating \((0,\pi)\) onsite drive and one normal lead on
the left endpoint.  The high-resolution calculation uses \(N_F=46\),
\(|m|\leq12\), \(\eta_{\rm R}=10^{-6}\), and \(\Gamma=0.02\).
The fixed-window convergence check evaluates every pair in the Cartesian
product \(N_F\in\{38,46,54\}\) and
\(m_{\max}\in\{8,10,12\}\); these are deliberately chosen numerical controls,
not three evaluations of the automatic cutoff formula.
The sweet-point linewidth check additionally uses
\(\Gamma=0.01\) and 0.04.  The response grid is
\(\mathcal A_{\rm grid}=\{0,0.02,\ldots,1.20\}\). For the baseline
\(\Gamma=0.02\),
\[
\max_{A\in\mathcal A_{\rm grid}}|\pi S^{(0)}-1|
=3.3290\times10^{-4}.
\]
The joint maximum over this grid and
\(\Gamma\in\{0.01,0.02,0.04\}\) is \(7.1371\times10^{-4}\), and the
largest pointwise linewidth spread is \(6.4351\times10^{-4}\).

The dense bulk calculation uses the same 61 amplitudes and the baseline gap
resolution \((N_k^{\rm coarse},N_t)=(81,360)\). The minimum sampled gaps
are
\[
\min_{A\in\mathcal A_{\rm grid}}\Delta_0=0.1463243,\qquad
\min_{A\in\mathcal A_{\rm grid}}\Delta_\pi=0.2000000,
\]
and every sampled point has \((\nu_0,\nu_\pi)=(-1,0)\). The zero-gap
minimum occurs at \(A=1.20\); the gap decreases smoothly across the grid.
Higher-resolution representative values are listed in
table~\ref{tab:s-sweet-bulk}; those entries use
\((N_k^{\rm coarse},N_t)=(321,1440)\). At \(A=1.20\), the difference between
the two \(\Delta_0\) values is \(6.78\times10^{-6}\), a resolution drift that
does not affect the four-decimal statement in the main text.

\begin{table}[htbp]
  \caption{High-resolution bulk checks on the driven sweet-point family.}
  \label{tab:s-sweet-bulk}
  \centering
  \footnotesize
  \begin{tabular}{rcccc}
    \hline
    \(A\) & \(\Delta_0\) & \(\Delta_\pi\) & \(\nu_0\) & \(\nu_\pi\) \\
    \hline
    0.0 & 0.600000000 & 0.200000000 & -1 & 0 \\
    0.6 & 0.426793661 & 0.200000000 & -1 & 0 \\
    1.2 & 0.146317524 & 0.200000000 & -1 & 0 \\
    \hline
  \end{tabular}
\end{table}

Table~\ref{tab:s-plateau-length} reports the interpolated endpoint of the
connected criterion \(\pi S^{(0)}\geq0.99\) containing \(A=0\) on the
main parameter path.  The amplitude
grid spacing is 0.005.  A linear fit against \(1/N\) for \(N\geq12\)
gives \(A_{0.99}(\infty)=1.0119617\) and
\(R^2=0.9996347\).  This fit is a finite-size scaling diagnostic; the
threshold, grid, and higher-order \(1/N\) corrections preclude using it
as a replacement for the bulk gap calculation.

\begin{table}[htbp]
  \caption{Expansion of the \(\pi S^{(0)}\geq0.99\) interval with
  chain length on the main parameter path. A dash means that no interval
  reaches 0.99.}
  \label{tab:s-plateau-length}
  \centering
  \footnotesize
  \begin{tabular}{rc}
    \hline
    \(N\) & \(A_{0.99}\) \\
    \hline
    2 & -- \\
    4 & -- \\
    6 & -- \\
    8 & -- \\
    12 & 0.445641 \\
    16 & 0.578573 \\
    24 & 0.724306 \\
    32 & 0.798081 \\
    48 & 0.871008 \\
    64 & 0.906296 \\
    \hline
  \end{tabular}
\end{table}

The threshold sensitivity uses the same connected-interval definition.
Table~\ref{tab:s-threshold-sensitivity} shows that the extrapolated endpoint
changes by only \(4.27\times10^{-3}\) across the tested thresholds.  The
\(q=0.995\) fit begins at \(N=16\) because the \(N=12\) curve does not reach
that level. Because the regressions use different finite-length windows and
retain higher-order finite-size corrections, their extrapolated endpoints
need not be order-preserving in \(q\).

For reference, the length evolution at the zone-edge boundary
\(A=0.481022\), the topological reference \(A=0.875\), and the trivial
point \(A=1.10\) on the same parameter path is given in
table~\ref{tab:s-length-points}.  The different convergence rates at the
first two amplitudes reflect their different finite-size splittings and
localisation lengths.

\clearpage
\begin{table}[h]
  \centering
  \caption{Sensitivity of the linear \(1/N\) diagnostic to the connected
  near-plateau threshold.}
  \label{tab:s-threshold-sensitivity}
  \footnotesize
  \begin{tabular}{rccc}
    \hline
    \(q\) & fit start & \(A_q(\infty)\) & \(R^2\) \\
    \hline
    0.980 & \(N=12\) & 1.013214825 & 0.99975084 \\
    0.990 & \(N=12\) & 1.011961727 & 0.99963470 \\
    0.995 & \(N=16\) & 1.016226773 & 0.99998064 \\
    \hline
  \end{tabular}
\end{table}

\begin{table}[h]
  \centering
  \caption{Pointwise length evolution of the ideal-limit sum.}
  \label{tab:s-length-points}
  \footnotesize
  \begin{tabular}{rccc}
    \hline
    \(N\) & \(A=0.481022\) & \(A=0.875\) & \(A=1.10\) \\
    \hline
    2  & 0.042999 & 0.000988 & 0.000484 \\
    4  & 0.009263 & 0.000437 & 0.000257 \\
    6  & 0.000512 & 0.000431 & 0.000246 \\
    8  & 0.151030 & 0.000430 & 0.000244 \\
    12 & 0.961809 & 0.000429 & 0.000244 \\
    16 & 0.999661 & 0.000429 & 0.000244 \\
    24 & 0.999784 & 0.000500 & 0.000244 \\
    32 & 0.999784 & 0.030773 & 0.000244 \\
    48 & 0.999784 & 0.983757 & 0.000244 \\
    64 & 0.999784 & 0.999601 & 0.000244 \\
    \hline
  \end{tabular}
\end{table}

The very short chains in table~\ref{tab:s-length-points} are outside an
isolated two-Majorana regime. Nonresonant Floquet levels and contact weights
can therefore dominate the pointwise sum, so its small-\(N\) evolution need
not be monotonic even though the asymptotic zero-pair splitting decreases.
The slight change between \(N=16\) and 24 at \(A=0.875\) precedes the later
crossover to the edge-mode-dominated response. The different onset lengths
at \(A=0.481022\) and 0.875 reflect their different localisation and
finite-size splitting scales.

Across the high-resolution data, the maximum sparse-solve residual is
\(2.78\times10^{-13}\).  At seven representative amplitudes, increasing
the Sambe dimension from 38 to 54 and the bias window from
\(|m|\leq8\) to 12 changes \(\pi S^{(0)}\) by at most
\(2.25\times10^{-11}\).

\section{Onset of two roots with increasing linewidth}
\label{sec:s10}

To resolve the linewidth interval between the zero-root and two-root cells
of figure~4, we fix \(\epsilon_0=0\), \(\omega=1.1\), \(\beta=100\), the
single-terminal protocol, and \(A\in[0.34,0.46]\). Define
\[
g(\Gamma_N)=\max_A\{\pi S_{\rm 1t}^{(0)}(A;\Gamma_N)-1\}.
\]
The onset of two crossings is the tangency \(g(\Gamma_N^\star)=0\). A
baseline calculation with \((N_F,M,M_{\rm fine})=(30,201,4001)\) gives
\((\Gamma_N^\star,A^\star)=(0.0513489,0.3995848)\), with residual
\(4.45\times10^{-6}\). Enlarging to \((38,401,8001)\) gives
\((0.0519379,0.3999310)\), with residual \(1.93\times10^{-5}\). The resulting
drifts are \(5.89\times10^{-4}\) in linewidth and \(3.46\times10^{-4}\) in
amplitude. At the enlarged-grid point,
\(\partial_A(\pi S_{\rm 1t}^{(0)}-1)=7.22\times10^{-7}\) and
\(\partial_A^2(\pi S_{\rm 1t}^{(0)}-1)=-5.36\times10^2\), confirming a
tangential maximum. Thus the response has zero crossings below the onset, a
double root at the onset, and two crossings above it. This is a level-set
bifurcation of the open-device response, not a quasienergy-gap closing or a
bulk topological transition.

\begin{figure}[htbp]
  \centering
  \includegraphics[width=\linewidth]{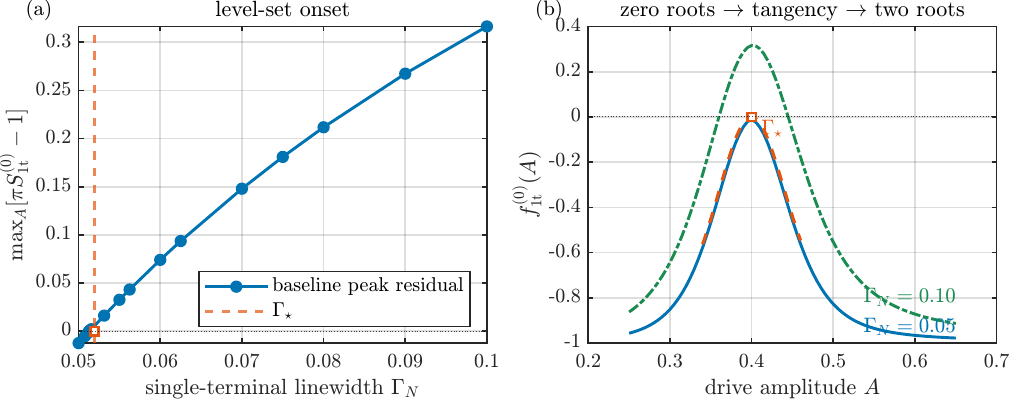}
  \caption{Targeted linewidth control at \(\omega=1.1\). (a) The optimised
  response excess \(g(\Gamma_N)\); its zero locates the tangential onset.
  (b) Full amplitude traces below, at, and above the onset, showing the
  zero-root, tangent, and two-root cases. The sampled controls and blue points
  use the baseline map, while the orange tangency and vertical marker use the
  enlarged numerical settings.}
  \label{fig:s-gamma-bifurcation}
\end{figure}

\clearpage
\section{Closed-double-dot splitting minimum and the upper-crossing in-gap state}
\label{sec:s11}

This section resolves two interpretation questions that are distinct from
the root and bulk-gap convergence tests above. First, it compares the
closed-double-dot quasienergy-splitting minimum with the maximum of the open
single-terminal response. Second, it determines whether the closest
zone-edge level at the upper crossing is an extended bulk
quantisation level or a boundary-localised state.

\subsection{\texorpdfstring{Closed \(N=2\) splitting versus the open response maximum}{Closed N=2 splitting versus the open response maximum}}

For the closed double dot with \(\epsilon_0=0\), the one-period evolution is
computed directly in the four-dimensional Nambu space by midpoint
propagation. We define the splitting as the sum of the absolute
quasienergies of the particle--hole pair closest to zero and minimise it over
the first response lobe. Table~\ref{tab:s-n2-splitting} shows convergence
with the number \(N_t\) of time slices. The limiting amplitudes reproduce the
closed-system setpoints near 0.39871 and 1.28083 independently of the Sambe
transport solver.

\begin{table}[htbp]
  \centering
  \caption{Direct-propagator convergence of the closed-double-dot splitting
  minimum. The residual splitting at the numerical minimiser is quoted in
  the last column.}
  \label{tab:s-n2-splitting}
  \footnotesize
  \begin{tabular}{rrrr}
    \hline
    \(\omega\) & \(N_t\) & \(A_{\rm split}\) & minimum splitting \\
    \hline
    1.1 & 1000 & 0.3987061696 & \(7.92\times10^{-10}\) \\
    1.1 & 2000 & 0.3987056782 & \(1.29\times10^{-9}\) \\
    1.1 & 4000 & 0.3987055554 & \(1.42\times10^{-9}\) \\
    1.1 & 8000 & 0.3987055247 & \(1.45\times10^{-9}\) \\
    2.4 & 1000 & 1.2808350396 & \(4.10\times10^{-11}\) \\
    2.4 & 2000 & 1.2808334558 & \(1.52\times10^{-9}\) \\
    2.4 & 4000 & 1.2808330569 & \(3.13\times10^{-9}\) \\
    2.4 & 8000 & 1.2808329569 & \(3.63\times10^{-9}\) \\
    \hline
  \end{tabular}
\end{table}

The open response maximum is obtained by bounded minimisation of
\(-\pi S_{\rm 1t}^{(0)}\), using \(m=-10,\ldots,10\), \(N_F=38\), and
\(M_{\rm fine}=4001\). The integration grid has 401 points at \(\omega=1.1\)
and 601 at \(\omega=2.4\). Table~\ref{tab:s-response-peaks} shows that the
maximum approaches the closed-system minimum at weak contact and moves to
larger amplitude as \(\Gamma_N\) increases. In particular, the two root pairs
reported in the main text are flank crossings around this maximum, but one
flank value alone does not determine on which side of the maximum the device
lies.

\begin{table}[htbp]
  \centering
  \caption{Single-terminal response maxima and their offsets from the
  converged closed-system splitting minima.}
  \label{tab:s-response-peaks}
  \footnotesize
  \begin{tabular}{rrrrr}
    \hline
    \(\omega\) & \(\Gamma_N\) & \(A_{\rm peak}\) & \(\pi S_{\rm peak}^{(0)}\) &
    \(A_{\rm peak}-A_{\rm split}\) \\
    \hline
    1.1 & 0.05 & 0.3998703960 & 0.9812690 & \(1.16\times10^{-3}\) \\
    1.1 & 0.10 & 0.4016557581 & 1.3163217 & \(2.95\times10^{-3}\) \\
    1.1 & 0.20 & 0.4067935804 & 1.6083412 & \(8.09\times10^{-3}\) \\
    1.1 & 0.30 & 0.4139306625 & 1.7437434 & \(1.52\times10^{-2}\) \\
    2.4 & 0.05 & 1.2809357214 & 0.8675154 & \(1.03\times10^{-4}\) \\
    2.4 & 0.10 & 1.2814271835 & 1.0241807 & \(5.94\times10^{-4}\) \\
    2.4 & 0.20 & 1.2848194466 & 1.1390185 & \(3.99\times10^{-3}\) \\
    2.4 & 0.30 & 1.2910985329 & 1.2139359 & \(1.03\times10^{-2}\) \\
    \hline
  \end{tabular}
\end{table}

\begin{figure}[htbp]
  \centering
  \includegraphics[width=\linewidth]{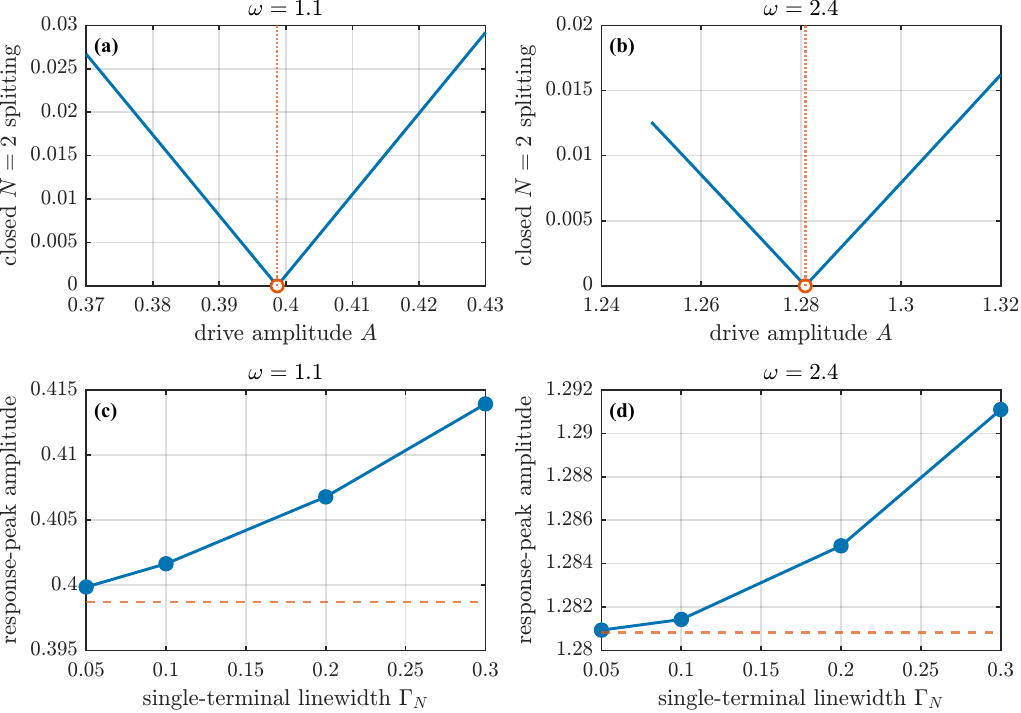}
  \caption{Closed-double-dot spectral setpoints and open-response maxima.
  (a),(b) Direct \(N=2\) quasienergy splitting near its minimum for the two
  representative frequencies. (c),(d) The open single-terminal response-peak
  amplitude versus normal-lead linewidth; dashed lines mark the corresponding
  closed-system minima. The peak is obtained from a complete sweep,
  not the inversion of one measured flank value.}
  \label{fig:s-n2-peak-splitting}
\end{figure}

\subsection{\texorpdfstring{Finite-quasienergy boundary pair inside the upper \(\pi\) gap}{Finite-quasienergy boundary pair inside the upper pi gap}}

At \(A_+=0.487144554124\), the periodic extension has
\(\Delta_\pi=1.70000379\times10^{-3}\) and \(\nu_\pi=0\). For a finite
lead-free chain, let
\(d_\pi=||\varepsilon|-\omega/2|\) be the distance of the closest
particle--hole pair from the Floquet-zone edge. Table~\ref{tab:s-pi-level}
extends the chain from \(N=12\) to 256 and records the outermost-site weight
and inverse participation ratio (IPR) of one member of this particle--hole-related pair. The
largest eigenpair backward error is \(1.35\times10^{-14}\).

\clearpage
\begin{table}[htbp]
  \centering
  \caption{Length scaling and localisation diagnostics for the closest
  zone-edge pair at \(A_+\). All rows use Sambe dimension \(N_F=38\).}
  \label{tab:s-pi-level}
  \footnotesize
  \begin{tabular}{rrrr}
    \hline
    \(N\) & \(d_\pi\) & outermost-site weight & IPR \\
    \hline
    12  & \(2.330972\times10^{-3}\) & 0.12470 & 0.09108 \\
    16  & \(5.262575\times10^{-4}\) & 0.11747 & 0.07242 \\
    24  & \(1.045507\times10^{-3}\) & 0.08144 & 0.05023 \\
    32  & \(1.335577\times10^{-3}\) & 0.06593 & 0.03943 \\
    48  & \(1.415879\times10^{-3}\) & 0.06732 & 0.02907 \\
    64  & \(1.366911\times10^{-3}\) & 0.05428 & 0.02312 \\
    80  & \(1.416320\times10^{-3}\) & 0.05221 & 0.02158 \\
    96  & \(1.442787\times10^{-3}\) & 0.05556 & 0.02170 \\
    128 & \(1.441987\times10^{-3}\) & 0.05305 & 0.02056 \\
    160 & \(1.446909\times10^{-3}\) & 0.05403 & 0.02092 \\
    192 & \(1.450426\times10^{-3}\) & 0.05532 & 0.02180 \\
    256 & \(1.450319\times10^{-3}\) & 0.05521 & 0.02174 \\
    \hline
  \end{tabular}
\end{table}

For \(N\geq128\), the median \(d_\pi\) is
\(1.4486\times10^{-3}\), about \(2.51\times10^{-4}\) inside the periodic
gap. Simultaneously, the outermost-site weight and IPR approach nonzero
values instead of the \(1/N\) scaling expected for an extended state. The
replica-summed \(N=256\) profile confirms localisation at both boundaries.
Changing the Sambe margin from 12 to 20 changes neither \(d_\pi\) nor the
quoted edge weight at the displayed precision for \(N=64\) and 96. The pair
is therefore a finite-quasienergy, boundary-localised state. Because it does
not approach \(\omega/2\) and the bulk index is \(\nu_\pi=0\), it is an
unprotected in-gap boundary pair rather than a \(\pi\)-Majorana.

\begin{figure}[htbp]
  \centering
  \includegraphics[width=\linewidth]{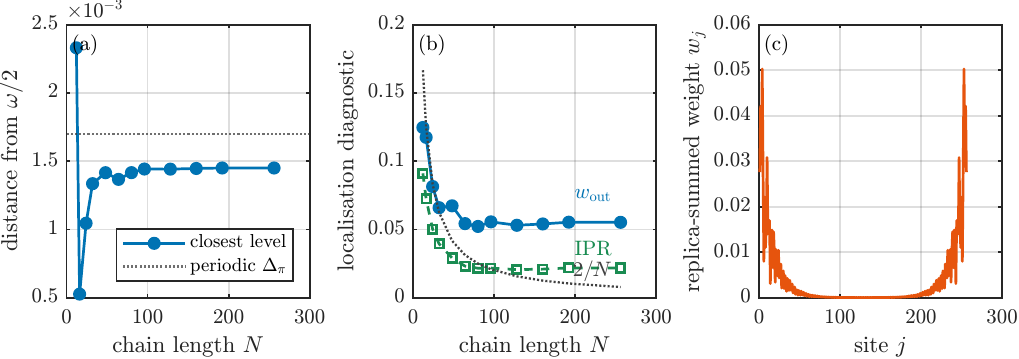}
  \caption{Upper-crossing zone-edge-level check. (a) Distance of the closest
  finite-chain pair from \(\omega/2\), compared with the periodic
  \(\Delta_\pi\). (b) The outermost-site weight and IPR saturate rather than
  following the \(2/N\) extended-state guide. (c) Replica-summed spatial
  profile at \(N=256\), showing localisation at both boundaries. These
  diagnostics identify an unprotected finite-quasienergy boundary pair, not
  a protected \(\pi\)-Majorana.}
  \label{fig:s-pi-level-scaling}
\end{figure}

\end{document}